\documentclass[%
    aps, 
    prx,
    reprint,
    superscriptaddress,
    floatfix,
]{revtex4-2}

\usepackage{silence}
\usepackage{amsmath}
\usepackage{amssymb}
\usepackage{braket}
\usepackage{graphicx}
\usepackage[shortlabels]{enumitem}

\usepackage[dvipsnames, svgnames, table]{xcolor}
\usepackage{tabularray} 
\usepackage{makecell} 
\usepackage[mode=buildnew]{standalone}
\usepackage[caption=false]{subfig}

\usepackage{multirow}

\usepackage{mathtools}

\usepackage[colorlinks=true, allcolors=blue]{hyperref}
\usepackage[capitalise]{cleveref}

\newcommand{\inp}{_\mathrm{in}}
\newcommand{\outp}{_\mathrm{out}}
\newcommand{\intt}{^\mathrm{int}}
\newcommand{\extt}{^\mathrm{ext}}
\newcommand{\eff}{_\mathrm{eff}}
\newcommand{\bs}{_\mathrm{t}}
\newcommand{\bp}{_\mathrm{s}}
\newcommand{\rot}{_\mathrm{rot}}

\newcommand{\vect}[1]{\boldsymbol{{#1}}}
\newcommand{\inv}{^{-1}}
\newcommand{\dg}{^\dagger}
\newcommand{\hc}{\mathrm{H.c.}}

\newcommand{\ham}{\hat H}
\newcommand{\hbare}{\hat H_0}
\newcommand{\U}{\hat U}
\newcommand{\sop}{\hat S}
\newcommand{\aop}{\hat a}
\newcommand{\adag}{\hat a \dg}
\newcommand{\bop}{\hat b}
\newcommand{\bdag}{\hat b \dg}
\newcommand{\sig}{\hat \sigma}
\newcommand{\Heff}{\hat{H}_\textrm{eff}}

\newcommand{\amplas}{{\cal E}}
\newcommand{\omsiglev}{E}

\DeclareMathOperator{\Tr}{Tr}
\newcommand{\Pproj}{\hat{\mathcal{P}}}
\newcommand{\Qproj}{\hat{\mathcal{Q}}}
\newcommand{\fid}{\mathcal{F}}
\newcommand{\condtag}[1]{\hypertarget{cond#1}{\mathcal{C}_{#1}}}
\newcommand{\condref}[1]{\hyperlink{cond#1}{\mathcal{C}_{#1}}}

\newcommand\MQ{
    School of Mathematical and Physical Sciences, 
    Macquarie University, 
    Sydney, NSW 2109, Australia.
    }
    
\newcommand\USYD{
    School of Physics,
    University of Sydney, 
    Sydney, NSW 2006, Australia.
    }

\newcommand\SN{
    University of Sydney Nano Institute, 
    Sydney, NSW 2006, Australia
    }
    
\newcommand\Yale{
    Department of Applied Physics, 
    Yale University, 
    New Haven, CT 06520, USA.
    }
    
\newcommand\YQI{
    Yale Quantum Institute, 
    Yale University, 
    New Haven, CT 06511, USA.
    }

\newcommand\QPI{
    ARC Centre of Excellence for Quantum Computer Performance and Integration (QPI)
}
    
\begin{document}

\title{Competing nonlinearities in atom-based quantum transduction}

\date{\today}

\author{James~C.~Bainbridge}
\affiliation{\MQ}

\author{Thomas~B.~Smith}
\affiliation{\USYD}
\affiliation{\Yale}
\affiliation{\YQI}

\author{Gargi~Tyagi}
\affiliation{\USYD}

\author{\\ John~G.~Bartholomew}
\affiliation{\USYD}
\affiliation{\QPI}
\affiliation{\SN}

\author{Andrew~C.~Doherty}
\affiliation{\USYD}
\affiliation{\QPI}
\affiliation{\SN}

\author{Michael~J.~Steel}
\affiliation{\MQ}

\author{Miko\l{}aj~K.~Schmidt}
\affiliation{\MQ}

\begin{abstract}
    Efficient and high-fidelity transduction of quantum information between microwave and optical frequencies would enable novel architectures for large-scale quantum computing and networking. 
    Quantum transducers that employ atomic ensembles in solids (e.g. Er$^{3+}$ or Yb$^{3+}$) require a strong optical drive to bridge the large spectral gap between the two frequency regimes. 
    However, this drive can induce unwanted parasitic processes that limit the quality of transduction.
    Here we present a compact, generalized framework, based on a multi-parameter Schrieffer-Wolff method, that allows us to characterize the effective microwave-optical interaction terms of an atom-based transducer to arbitrary order.
    We focus on the impact of off-resonant two-mode squeezing, and a family of Kerr-like nonlinearities.
    We investigate their impact on the efficiency and fidelity of transduction of number states, coherent states, and Gottesman-Kitaev-Preskill states, identifying parameter regimes where these effects may be mitigated.
    Our work provides deeper insights into the challenges to be faced in realizing atom-based transducers, as well as future opportunities for sharing large-scale photonic resource states across widely-separated frequency regimes.
\end{abstract}

\maketitle

\section{Introduction}\label{sec:intro}

Scalability is a major challenge to overcome in the pursuit of a fault-tolerant quantum computer.
This is particularly true for architectures that rely on large-scale devices for refrigeration or trapping, as this limits the number of physical qubits that can be supported in a single system.
\textit{Quantum networking} has been proposed as a solution to this problem, wherein multiple devices are connected via high-fidelity quantum links~\cite{kimbleQuantumInternet2008}.

Optical links are particularly attractive for their robustness against thermal noise at room temperature.
They possess extremely low loss rates (recently reported at 0.1~dB/km in the telecom C-band~\cite{petrovichBroadbandOpticalFibre2025}) and are compatible with existing classical networks.
However, several leading quantum computing architectures such as superconducting circuits~\cite{schusterResolvingPhotonNumber2007,gyenisMovingTransmonNoiseProtected2021} operate at microwave frequencies.
Networking such devices via optical links therefore necessitates the development of \textit{quantum transducers} that are capable of coherent conversion of signals between the microwave ($\sim 5$ GHz) and optical ($\sim 200$ THz) domains~\cite{changColloquiumQuantumMatter2018}.
Potential platforms for engineering such an interaction include electro-optic~\cite{arnoldAllopticalSuperconductingQubit2025,warnerCoherentControlSuperconducting2025} and magneto-optic~\cite{hisatomiBidirectionalConversionMicrowave2016,sekineMicrowavetoopticalQuantumTransduction2025}, or optomechanical systems~\cite{navarathnaContinuousOpticaltoMechanicalQuantum2023,jiangOpticallyHeraldedMicrowave2023}.
A comprehensive review of the various leading transduction platforms can be found in Ref.~\cite{sekineMicrowavetoOpticalQuantumTransduction2026}.

Rare-earth ions embedded in a crystal host present a promising solution.
They possess both microwave transitions with frequencies similar to the leading qubit designs (e.g. transmons) and optical transitions in the near-infrared regime.
Furthermore, they have narrow inhomogeneous and homogeneous linewidths, thereby enabling strong collective coupling with microwave and optical cavities at millikelvin temperatures~\cite{williamsonMagnetoOpticModulatorUnit2014,obrienInterfacingSuperconductingQubits2014,fernandez-gonzalvoCoherentFrequencyUpconversion2015,fernandez-gonzalvoCavityenhancedRamanHeterodyne2019,evertsMicrowaveOpticalPhoton2019,kimiaeeasadiProposalTransductionMicrowave2022,Ma2023,rochmanMicrowavetoopticalTransductionErbium2023,xieScalableMicrowavetoopticalTransducers2025a}.

\begin{figure}
    \subfloat{\label{fig:transducer}}%
    \subfloat{\label{fig:transduction}}%
    \subfloat{\label{fig:biphoton-emission}}%
    \includegraphics[page=1, width=\columnwidth]{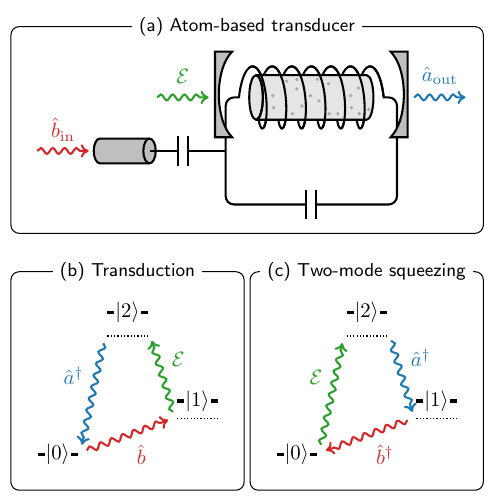}
    \caption{
        \textbf{Microwave-optical transduction.}
        (a) Illustration of the experimental setup: an ensemble of atoms embedded in a crystal host (light gray) is coupled to both optical and microwave cavities.
        An optical drive (green) activates an interaction between optical (blue) and microwave (red) fields.
        (b) Microwave-optical transduction proceeds through a three-wave-mixing process.
        (c) The drive also induces an off-resonant two-mode squeezing effect that may contaminate transduction.
        }
\end{figure}

A simplified setup for rare-earth ion transduction is shown in~\cref{fig:transducer}.
The ions (typically Er$^{3+}$~\cite{fernandez-gonzalvoCavityenhancedRamanHeterodyne2019, Ma2023,rochmanMicrowavetoopticalTransductionErbium2023} or Yb$^{3+}$~\cite{bartholomewOnchipCoherentMicrowavetooptical2020,xieScalableMicrowavetoopticalTransducers2025a}) are simultaneously coupled to a microwave cavity and an optical cavity.
Under a strong optical driving field (green), the atomic ensemble mediates an effective Hamiltonian between an optical mode $\hat a$ (blue) and microwave mode $\hat b$ (red).
The desired effective interaction is that of a microwave-optical beam-splitter: $\ham\bs / \hbar = g\bs ( \adag \bop + \bdag \aop )$~\cite{coveyMicrowavetoopticalConversionFourwave2019,evertsMicrowaveOpticalPhoton2019,williamsonMagnetoOpticModulatorUnit2014}.
The three-wave mixing process mediated by the atomic medium is shown in~\cref{fig:transduction}.
As materials and cavity designs have improved over the past decade, the efficiency of transduction using this approach has increased dramatically: from $10^{-12}$~\cite{fernandez-gonzalvoCoherentFrequencyUpconversion2015} to $10^{-2}$~\cite{xieScalableMicrowavetoopticalTransducers2025a}.

These technological improvements motivate revisiting the existing theoretical frameworks --- in particular, the treatment of the effective Hamiltonian, which typically neglects higher-order terms beyond the desired quadratic process.
This can include self- and cross-Kerr effects, or undesirable off-resonant processes.
For example, the optical drive off-resonantly activates a two-mode squeezing term $\ham \bp / \hbar = g \bp ( \adag \bdag  + \aop \bop )$, shown in~\cref{fig:biphoton-emission}.
Approximations that restrict the Hamiltonian to the quadratic beam-splitter process are usually justified by a perturbative approximation.
The perturbation expansion, and hence the validity of the approximations, depends on the transduced state.
In particular, states with large photon numbers will be more sensitive to higher-order perturbations.
Therefore, as we begin to explore the transduction of more complex states, such as large-amplitude coherent states or Gottesman-Kitaev-Preskill (GKP) states~\cite{gottesmanEncodingQubitOscillator2001}, it is worthwhile to revise these approximations in pursuit of a more complete model.

In this work, we present a systematic perturbation approach to derive a higher-order effective Hamiltonian for the system shown in~\cref{fig:transducer}, expressed in terms of the bosonic field modes only.
We then assess the impact of higher-order terms on the transduction of quantum states.
Our framework is an extension of the Schrieffer-Wolff formalism~\cite{schriefferRelationAndersonKondo1966}, and can be applied to any $\Lambda$-type system.
This approach allows us to identify an effective Hamiltonian to arbitrary order.

The remainder of this paper is structured as follows.
In~\cref{sec:atomic-transducer}, we introduce the system of interest: a rare-earth ion coupled both to an optical and microwave cavity.
We also describe two experimental settings for transduction: \textit{extracavity} in which the travelling wave microwave signals are transduced to travelling wave optical signals and \textit{intracavity}, in which an intracavity microwave field is transduced to an intracavity optical field.
In~\cref{sec:SW}, we describe the Schrieffer-Wolff framework, and apply it to develop effective Hamiltonians in the two regimes of interest.
In~\cref{sec:extracavity}, we study the extracavity setting and characterise the impact of off-resonant two-mode squeezing with input-output theory.
In this section we also briefly discuss an alternative mode of operation of this kind of device to use the two-mode squeezing effect for microwave-optical entanglement generation.
Such a device also allows for coupling modules of a quantum computer and may have technical advantages over transduction in practice.
In~\cref{sec:beyond_quad}, we study the intracavity setting and characterise the impact of higher-order nonlinearities on transduction through the use of numerical simulations.
We conclude in~\cref{sec:future}.

\section{Atom-based transduction}\label{sec:atomic-transducer}

\subsection{Hamiltonian}\label{subsec:atomic-transducer-hamiltonian}

A schematic of the transduction scheme under consideration is shown in~\cref{fig:transducer}.
Here, an ensemble of atoms is used to mediate an interaction between a microwave cavity and optical cavity.

For simplicity, we treat each atom as a three-level system~\cite{barnettTheoryMicrowaveopticalConversion2020}.
A typical ion used for transduction is Er$^{3+}$.
In this case, the ground state $\ket{0}$ and first excited state $\ket{1}$ generally correspond to electron spin states of the lowest lying electronic state of the $^{4}I_{15/2}$ manifold that are split in the presence of an external magnetic field by a few gigahertz.
The second excited state $\ket{2}$ generally corresponds to the lowest electron spin state of the lowest lying electronic state of the $^{4}I_{13/2}$ manifold, which lies approximately 200~THz above $\ket{0}$ and $\ket{1}$~\cite{fernandez-gonzalvoCavityenhancedRamanHeterodyne2019}.
The atom can thus couple to both the microwave and optical fields, absorbing microwave photons close in frequency to the $\ket{0} \leftrightarrow \ket{1}$ transition, and optical photons near the $\ket{0} \leftrightarrow \ket{2}$ and $\ket{1} \leftrightarrow \ket{2}$ transitions.

\begin{figure*}
    \centering
    \subfloat{\label{fig:lab_frame}}%
    \subfloat{\label{fig:rot_frame}}%
    \subfloat{\label{fig:transduction_res}}
    \subfloat{\label{fig:biphoton_res}}
    \includegraphics[page=7]{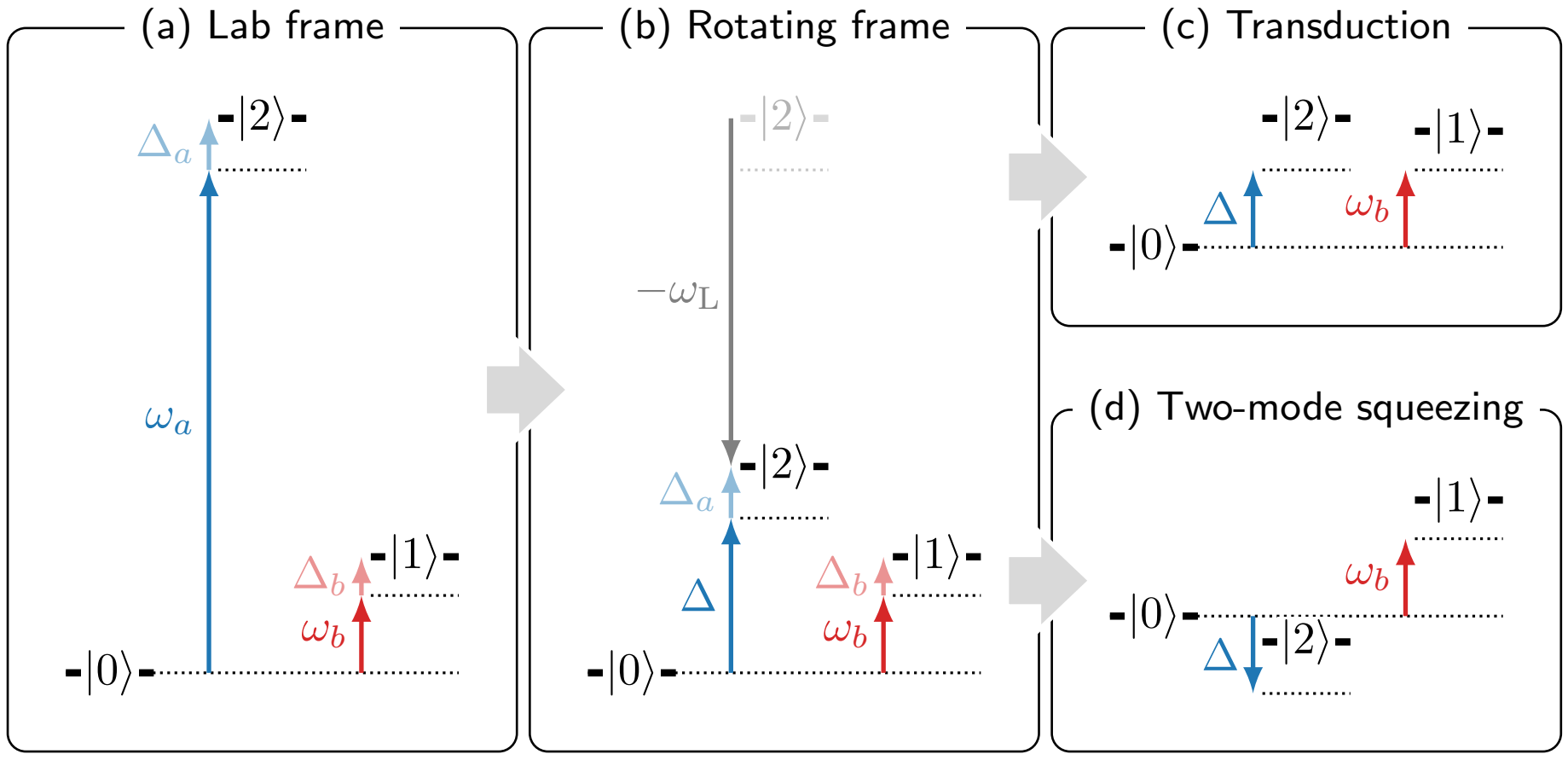}
    \caption{\label{fig:rotating}
        \textbf{Energy levels in the lab and rotating frames.}
        (a) Lab frame; dotted lines mark the optical and microwave cavity mode frequencies.
        (b) Rotating frame; $\ket{2}$ and the optical mode shift down by $\omega_\mathrm{L}$ from their lab-frame positions (gray).
        Laser tuning for (c) resonant transduction, $\Delta=\omega_b$, and (d) resonant two-mode squeezing, $\Delta=-\omega_b$.
        }
\end{figure*}

To bridge the energy gap between the optical and microwave photons, optical transitions in the atoms are driven by a laser.
The full Hamiltonian describing the coupling of a single atom to the two cavities and the classical laser field has the form
\begin{equation}\label{eqn:Hskel}
    \hat H
    =
    \hat H_\mathrm{atom}
    +
    \hat H_\mathrm{cav}
    +
    \hat H_\mathrm{int}
    +
    \hat H_\mathrm{drive}
    ,
\end{equation}
where $\hat H_\mathrm{atom}$ describes the atom, $\hat H_\mathrm{cav}$ the cavities, $\hat H_\mathrm{int}$ the atom-cavity interactions, and $\hat H_\mathrm{drive}$ the optical driving field.
Assuming a rotating-wave approximation, they have the following forms (see~\cref{app-sec:frame-transformations}):
\begin{subequations}
    \label{eqn:H}
    \begin{align}
        \label{eqn:Hcav}
        &\hat H_\mathrm{cav} / \hbar
        =
        \omega_a \aop\dg \aop
        +
        \omega_b \bop\dg \bop
        ,
        \\
        \label{eqn:Hatom}
        &\hat H_\mathrm{atom} / \hbar
        =
        \omsiglev_1 \sig_{11}
        +
        \omsiglev_2 \sig_{22}
        ,
        \\
        \label{eqn:Hint}
        &\hat H_\mathrm{int} / \hbar
        =
        \left( g_a \sig_{20} + g_c \sig_{21} \right) \aop
        + g_b \sig_{10} \bop
        + \hc
        ,
        \\
        \label{eqn:Hdrive}
        &\hat H_\mathrm{drive} / \hbar
        =
        \amplas e^{i \omega_\mathrm{L} t} \aop
        +
        \hc
    \end{align}
\end{subequations}
Here, $\hat a$ and $\hat b$ are the bosonic annihilation operators for the optical and microwave cavities, respectively, and $\sig_{kk'} = \ket{k}\!\bra{k'}$ is the atomic transition operator.
The frequencies of the optical and microwave cavity modes are $\omega_{a}$ and $\omega_{b}$, respectively.
The transition frequency of the atomic state $\ket{k}$ relative to the ground state $\ket{0}$ is $\omsiglev_k$.
The atom-cavity coupling rates are $g_a$ for the $\ket{0} \leftrightarrow \ket{2}$ atomic transition, $g_b$ for the $\ket{0} \leftrightarrow \ket{1}$ atomic transition, and $g_c$ for the $\ket{1} \leftrightarrow \ket{2}$ atomic transition.
These will all depend on the matrix elements of the respective atomic transitions, as well as cavity parameters such as mode volumes.
The classical laser field frequency $\omega_\mathrm{L}$  drives the optical cavity with amplitude $\amplas$.
For simplicity, we have assumed that all coefficients in~\cref{eqn:H} are real.

We label the total loss rate of the optical cavity $\kappa_a$ and distinguish between the loss rate due to external propagating fields $\kappa_a\extt$, and the loss rate due to internal scattering and absorption losses $\kappa_a\intt$, such that $\kappa_a=\kappa_a\extt+\kappa_a\intt$.
If the laser drive is perfectly mode matched to the optical cavity then $\amplas=\sqrt{\kappa_a\extt P/(\hbar \omega_\mathrm{L})}$, where $P$ is the laser drive power.
In this model we treat the drive amplitude $\amplas$ as an independent parameter.
In practice, the heating of the system will depend directly on the laser power $P$.
Varying the output coupling loss $\kappa_a\extt$ at fixed drive amplitude $\amplas$ requires changing the power $P$ and therefore the heat load of the experiment.
We do not address such concerns in this paper, but they are important to consider in experiment.

For simplicity, in this work we restrict our analysis to the single-atom Hamiltonian.
\Cref{eqn:Hatom,eqn:Hint} may be extended to the ensemble case by summing over multiple atoms.
In this case, one has to account for variations in the atomic frequencies and their coupling strengths to both cavities.
These variations arise due to inhomogeneous broadening and the spatial variation of the cavity field, respectively~\cite{barnettTheoryMicrowaveopticalConversion2020}.
In the limit of an ensemble of $N$ identical atoms coupled homogeneously to the two cavities,~\cref{eqn:Hatom,eqn:Hint} are good approximations with the coupling strengths $g_i = g_i^\prime\sqrt{N}$, for single ion coupling strengths $g_i^\prime$.
Our work considers the homogeneous limit; an analysis that treats the various inhomogeneities is deferred to a future work.

Microwave-optical transduction proceeds through the virtual process depicted schematically in~\cref{fig:transduction}.
The laser is tuned to be close in frequency (though not resonant) with the $\ket{1} \leftrightarrow \ket{2}$ transition.
Driving this transition activates a three-wave mixing process involving the absorption of a microwave photon from a microwave resonator mode closely resonant with the $\ket{0} \leftrightarrow \ket{1}$ transition, and the emission of an optical photon into the optical cavity mode closely resonant with the $\ket{0} \leftrightarrow \ket{2}$ transition.
This is an effective microwave-optical beam-splitter interaction.

However, the system has a second three-wave mixing process that is activated when the laser is tuned closest to the $\ket{0}\leftrightarrow\ket{2}$ transition.
The virtual process is shown in~\cref{fig:biphoton-emission}.
It facilitates the correlated generation or absorption of a pair of photons: one optical and one microwave.
This is an effective microwave-optical two-mode squeezing process, which will compete with transduction.
While the two-mode squeezing is off-resonant when the system is operated as a transducer, its contaminating effects may be non-negligible depending on the system parameters.
We study this in detail in this work.
We also show that other higher order terms compete with transduction, including self- and cross-Kerr effects.

For the remainder of the text, we work with~\cref{eqn:H} in a displaced, rotating frame.
We remove the time-dependence of the drive by entering a rotating frame defined by the unitary $\U = \exp{[i \omega_\mathrm{L} (\adag \aop + \sig_{22}) t]}$, and cancel the bare-cavity drive term by moving to a displaced frame defined by the operator $\hat{D}(\alpha) = \exp {(\alpha \adag - \alpha^* \aop)}$ with the choice $\alpha = -\amplas/(\omega_a-\omega_\mathrm{L})$.
See~\cref{app-subsec:framechanges} for more details.
This generates the following terms:
\begin{subequations}\label{eqn:Hstart}
    \begin{align}
        \label{eqn:Hcav-start}
        &\hat H_\mathrm{cav} / \hbar
        =
        \Delta \aop\dg \aop
        +
        \omega_b \bop\dg \bop
        ,
        \\
        \label{eqn:Hatom-start}
        &\hat H_\mathrm{atom} / \hbar
        =
        (\omega_b + \Delta_b) \sig_{11}
        +
        (\Delta + \Delta_a) \sig_{22}
        ,
        \\
        \label{eqn:Hint-start}
        &\hat H_\mathrm{int} / \hbar
        =
        \left( g_a \sig_{20} + g_c \sig_{21} \right) \aop
        + g_b \sig_{10} \bop
        + \hc
        ,
        \\
        \label{eqn:Hdrive-start}
        &\hat H_\mathrm{drive} / \hbar
        =
        \alpha \left( g_a \sig_{20} + g_c \sig_{21} \right)
        +
        \hc,
    \end{align}
\end{subequations}
where $\Delta = \omega_a - \omega_\mathrm{L}$,  $\Delta_a = \omsiglev_2 - \omega_a$, and $\Delta_b = \omsiglev_1 - \omega_b$.

The lab and rotating frames are depicted in~\cref{fig:lab_frame,fig:rot_frame}.
The rotating frame shifts $\ket{2}$ and the optical mode down by $\omega_\mathrm{L}$, so the optical mode sits at $\Delta$, on the scale of the microwave frequency $\omega_b$.
A process is resonant in this frame when it conserves energy.
Transduction exchanges a microwave photon for an optical photon, so it is resonant when the two modes are degenerate, $\Delta=\omega_b$, see~\cref{fig:transduction_res}.
Two-mode squeezing creates or annihilates a microwave--optical photon pair, so it is resonant when the mode energies are equal in magnitude and opposite in sign, $\Delta=-\omega_b$, see~\cref{fig:biphoton_res}.

\subsection{Effective interactions}

\begin{figure}
    \subfloat{\label{fig:transduction_pathway}}%
    \subfloat{\label{fig:biphoton_pathway}}%
    \centering
    \includegraphics[page=2, width=\columnwidth]{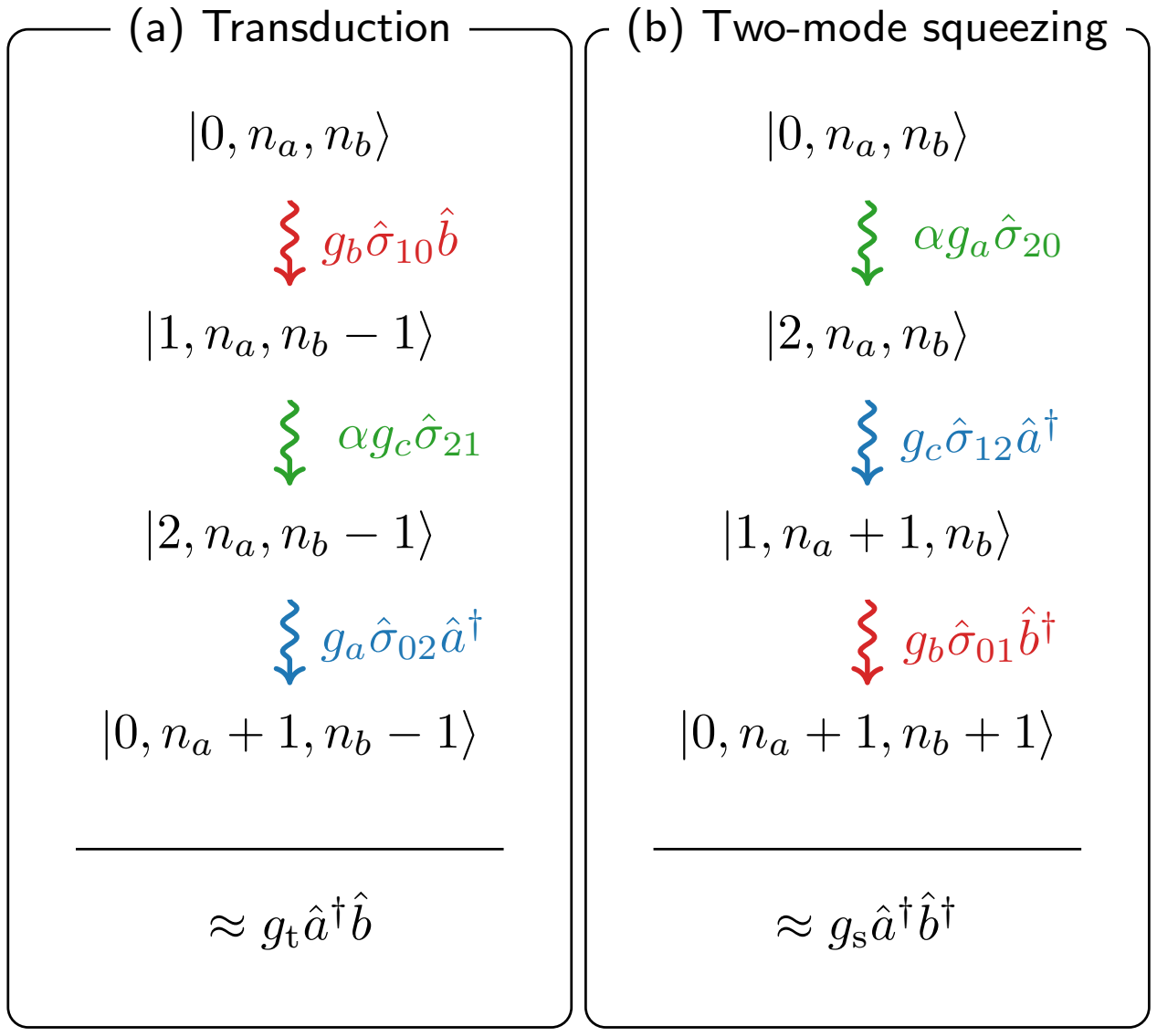}

    \caption{
        \textbf{Virtual processes for three-wave mixing.}
        A sequence of transitions gives rise to effective microwave-optical interactions: (a) transduction and (b) two-mode squeezing.
        }
\end{figure}

We seek a model in which the three-wave mixing processes shown in~\cref{fig:transduction,fig:biphoton-emission} are captured as effective microwave-optical interactions, with the atomic operators eliminated.
This offers a more intuitive picture of the overall interaction focusing on the input and output channels, but comes at the expense of introducing more complex coupling terms between the microwave and optical modes.

Consider the transitions shown in~\cref{fig:transduction_pathway,fig:biphoton_pathway}.
We use the notation
\begin{equation}
    \label{eqn:state-notation}
    \ket{k}_\mathrm{atom} \otimes\ket{n_a}_\mathrm{opt} \otimes \ket{n_b}_\mathrm{mic} = \ket{k, n_a, n_b},
\end{equation}
for the tensor product of the $k$-th level of the atom, and Fock states with photon numbers of $n_a$ and $n_b$ in the optical and microwave modes, respectively.
Microwave-to-optical transduction in~\cref{fig:transduction} proceeds from the initial state $\ket{0, n_a, n_b}$ to the final state $\ket{0, n_a+1, n_b-1}$ through the set of transitions shown in~\cref{fig:transduction_pathway}.
The full process involves three transitions.
In the parameter regime where these transitions occur virtually, to lowest order the process can be viewed as an effective microwave-optical beam-splitter interaction of the form $\ham\bs / \hbar = g\bs ( \adag \bop + \bdag \aop )$.
The coupling strength $g\bs$ depends on the apparent drive strength $\alpha$, the coupling strengths $g_{a,b,c}$, and the difference in energy between the intermediate states and the initial/final states.

We can construct a similar argument for the two-mode squeezing process depicted in~\cref{fig:biphoton-emission}.
The initial state $\ket{0, n_a, n_b}$ and final state $\ket{0, n_a+1, n_b+1}$ are connected by a sequence of three transitions as shown in~\cref{fig:biphoton_pathway}.
To lowest order, the effective interaction corresponds to a two-mode squeezing $\ham \bp / \hbar = g \bp ( \adag \bdag  + \aop \bop )$.

In the following sections, a more careful analysis reveals that additional terms emerge in the effective model for an atom-based transducer.
There are corrections to the optical and microwave mode frequencies due to AC Stark shifts that arise from effective transitions
\begin{equation}
    \ket{0, n_a, n_b}
    \xrightarrow{\aop \dg \aop, ~\bop \dg \bop}
    \ket{0, n_a, n_b}
    ,
\end{equation}
and self- and cross-Kerr nonlinearities from transitions
\begin{equation}
    \ket{0, n_a, n_b}
    \xrightarrow{{\aop \dg}{}^2 \aop^2, ~{\bop \dg}{}^2 \bop^2, ~\aop \dg \aop \bop \dg \bop}
    \ket{0, n_a, n_b}
    .
\end{equation}
We will demonstrate that the latter are particularly significant with increasing atom-cavity coupling strengths, or input states with large photon numbers.

The lowest-order effective description of the three-wave mixing processes is conventionally derived by adiabatically eliminating the atomic excited states~\cite{brionAdiabaticEliminationLambda2007,reiterEffectiveOperatorFormalism2012,navarrete-benllochIntroductionQuantumOptics2022}, whereas perturbation theory~\cite{bravyiSchriefferWolffTransformation2011,kesslerGeneralizedSchriefferWolffFormalism2012,jacobsQuantumTheorySinglephoton2023a} enables accessing the effective description of higher-order processes.
In this work, we pursue a perturbation treatment in the form of a suitable Schrieffer-Wolff transformation.

\subsection{Experimental settings}\label{sec:experiments}

In the remainder of this work, we characterise the quality of transduction in two regimes.
In the \emph{extracavity} setting a travelling-wave microwave signal incident on the transducer is converted to a travelling-wave optical signal emitted by the transducer.
This setting corresponds to the theoretical proposal of Ref.~\cite{williamsonMagnetoOpticModulatorUnit2014} and experiments such as Refs.~\cite{fernandez-gonzalvoCoherentFrequencyUpconversion2015,xieScalableMicrowavetoopticalTransducers2025a}.
In the \emph{intracavity} setting we consider the limit of very high-Q cavities and study the transduction of an intracavity microwave field into an optical field in a co-located optical cavity.
Both settings are of potential relevance to future demonstrations of high efficiency microwave to optical transduction.
Both settings involve parasitic effects that may corrupt transduction, but differ in their effective Hamiltonians and the theoretical tools best suited for their analysis.
Our discussion of the extracavity setting addresses the impact of the off-resonant two-mode squeezing; while in the intracavity setting we mainly consider competing higher-order nonlinear effects, such as the Kerr effect.
However, all of these competing nonlinear effects have the potential to limit the performance of either kind of experiment.
We now briefly describe our methods of analysis of the two experimental settings.

\textit{Extracavity setting---}
This experiment describes the transduction of an incoming microwave signal to an outgoing optical signal.
The incoming and outgoing modes (typically fiber or on-chip waveguide modes) are coupled to the cavity modes, which are themselves coupled to the atomic system that mediates the frequency conversion.
This setting is ideally suited to analysis with input-output theory~\cite{gardinerInputOutputDamped1985}.
We therefore use this setting to study a quadratic effective Hamiltonian with competing transduction and two-mode squeezing terms.

\textit{Intracavity setting---}
This experiment is concerned with the conversion efficiency between the intracavity fields.
Although most experiments focus on the extracavity case, the intracavity experiment reveals the fundamental limitations of the transduction device owing to the intrinsic nonlinear atomic medium.
To this end, we derive an effective Hamiltonian that goes beyond the basic quadratic analysis.
Due to the presence of higher-order terms, the relevant Heisenberg equations are nonlinear and not explicitly soluble; the study of intracavity dynamics is thus more tractable with a closed-quantum systems analysis.

We are now ready to proceed to the construction of a flexible Schrieffer-Wolff method that allows us to obtain an effective Hamiltonian for both settings.
Readers who are mainly interested in the physical consequences may wish to skip ahead to~\cref{sec:extracavity,sec:beyond_quad} for the discussion of transduction performance in the extracavity and intracavity regimes, respectively.

\section{Schrieffer-Wolff method}\label{sec:SW}

To characterise transduction in the two settings identified above, we require effective microwave–optical Hamiltonians that capture their respective parasitic processes.
We obtain these using a Schrieffer-Wolff transformation, whose general framework we develop before specialising to the two regimes of interest.

\subsection{General framework}\label{subsec:framework}

Recent developments in finding the Schrieffer-Wolff transformation of a system include using eigenoperator decompositions~\cite{landiEigenoperatorApproachSchriefferWolff2024}, variational approaches~\cite{wurtzVariationalSchriefferWolffTransformations2020}, and other analytical techniques~\cite{kimMethodComputeSchrieffer2021,reascosUniversalSolutionSchriefferWolff2025}.
The Schrieffer-Wolff approach addresses a Hamiltonian of the following form:
\begin{equation}
    \label{eqn:H-SW}
    \hat H
    =
    \hat H_0
    +
    \sum_\mu \lambda_\mu \hat H^{(\mu)}
    ,
\end{equation}
where $\hat H_0$ is the unperturbed Hamiltonian subject to one or more perturbative terms $\hat H^{(\mu)}$.
The bookkeeping parameters $\lambda_\mu$ are used to track the orders of a power expansion, and are set to $1$ at the end of the calculation.
An effective Hamiltonian is obtained by constructing a unitary transformation
\begin{equation}
    \label{eqn:H_transform}
    \ham\eff = e^{-\sop} \ham e^{\sop},
\end{equation}
where the generator of the transformation $\sop$ is an anti-Hermitian operator expressed as a power series:
\begin{equation}
    \label{eqn:S-SW}
    \sop
    =
    \sum_{i = 0}^\infty \sum_{j = 0}^\infty \cdots \sum_{k = 0}^\infty
    {\lambda_a^{i}} {\lambda_b^{j}} \cdots {\lambda_\mu^{k}}
    \sop^{{\lambda_a^{i}} {\lambda_b^{j}} \cdots {\lambda_\mu^{k}}}
    .
\end{equation}
This operator is determined by requiring that the transformed Hamiltonian decouples two selected subspaces up to a designated set of orders $\{\lambda_{a}^{l},\lambda_{b}^{m},\dots,\lambda_{\mu}^{n}\}$~\cite{bravyiSchriefferWolffTransformation2011,kesslerGeneralizedSchriefferWolffFormalism2012}.

In~\cref{eqn:S-SW}, the factor ${\lambda_a^{i}} {\lambda_b^{j}} \cdots {\lambda_\mu^{k}} $ multiplying each term is an ordinary product, while the same factor in the superscript of $\hat{S}$ is used only as a \emph{label}.
Since the bookkeeping parameters $\lambda_\mu$ are set to $1$, the actual ``smallness'' parameters of the expansion are ratios of coupling strengths to detunings (e.g. $g_a/\Delta_a$) that emerge from each generator term.
This means that the treatment is valid in the off-resonant driving regime.

\subsubsection{Selecting the subspace for effective dynamics}
The Schrieffer-Wolff transformation gives a prescription to identify the effective dynamics of a desired subspace that is sufficiently separated in energy from states comprising the remaining Hilbert space of the system.
The procedure can be taken to arbitrary order albeit that any perturbative formulation is likely to become inaccurate for parameters where the required energy level separations do not hold.

Here, we choose to require the effective dynamics to be confined to the subspace defined by the ground state of the atom.
This is a natural choice because, in the absence of pumping and at sufficiently low temperatures, the atom is expected to occupy its ground state prior to its interaction with the optical and microwave fields.
In the presence of pumping, we require the laser tuning to be such that the ground state is \emph{off-resonantly} coupled to the excited states, ensuring the atom is predominantly found in the ground state during transduction.
Since the effective Hamiltonian we generate is made up of a series of higher order terms that only couple the optical and microwave photons, but do not change the state of the atom, the atomic degree of freedom becomes redundant and can be eliminated, leaving a reduced Hamiltonian involving only the optical and microwave modes.

The subspace confined to the atomic ground state $\ket{0}$ is defined by the projector
\begin{equation}
    \Pproj
    =
    \ket{0} \bra{0} \otimes \hat {\mathcal I}_a \otimes \hat {\mathcal I}_b
    ,
\end{equation}
where $\hat {\mathcal I}_a$ and $\hat {\mathcal I}_b$ are the identity operators for the optical and microwave modes, respectively.
The subspace defined by $\Pproj$ is to be decoupled from the rest of the Hilbert space, which is defined by the complementary projector $\Qproj = \hat {\mathcal I}  - \Pproj$, where $\hat {\mathcal I}$ is the identity operator on the full tensor product space.
Throughout this work we refer to the projectors and the subspaces that they generate interchangeably; the intended meaning should be clear from context.

The decoupling of the two subspaces, or blocks, can be expressed as the condition
\begin{align}\label{eqn:decouple}
\Pproj \ham\eff\Qproj = \Qproj \ham\eff\Pproj = 0.
\end{align}
This can be imposed up to selected powers of the expansion parameters by enforcing the vanishing of the \textit{block-off-diagonal} elements of the effective Hamiltonian.

We remark that this procedure, as with any unitary transformation, only preserves the eigenvalues of the original Hamiltonian, and generally not the eigenstates.
We will return to this point in~\cref{sec:beyond_quad}.

\subsubsection{Construction of the effective Hamiltonian}

The effective Hamiltonian is obtained by substituting~\cref{eqn:H-SW,eqn:S-SW} into~\cref{eqn:H_transform}, and then applying a corollary of the Baker-Campbell-Hausdorff formula:
\begin{equation}
    e^{-\sop} \ham e^{\sop}
    =
    \ham + [\ham, \sop] + \frac{1}{2!} [[\ham,\sop],\sop] + \cdots
\end{equation}
This yields the general expression
\begin{widetext}
\begin{equation}
    \begin{aligned}
        \label{eq:heffbch}
        \ham\eff
        ={}& \hbare
        + \sum_\mu \lambda_\mu \left([\hbare, \sop^{\lambda_\mu}] + \ham^{(\mu)}\right)
        + \sum_\mu \lambda_\mu^2 \left([\hbare, \sop^{\lambda_\mu^2}] + [\ham^{(\mu)}, \sop^{\lambda_\mu}] + \frac{1}{2}[[\hbare, \sop^{\lambda_\mu}], \sop^{\lambda_\mu}] \right)
        \\
        &+ \sum_{\mu < \nu} \lambda_\mu\lambda_\nu\Big([\hbare, \sop^{\lambda_\mu\lambda_\nu}] + [\ham^{(\mu)}, \sop^{\lambda_\nu}] + [\ham^{(\nu)}, \sop^{\lambda_\mu}]
        + \frac{1}{2}[[\hbare, \sop^{\lambda_\mu}], \sop^{\lambda_\nu}] + \frac{1}{2}[[\hbare, \sop^{\lambda_\nu}], \sop^{\lambda_\mu}]\Big) + \cdots,
    \end{aligned}
\end{equation}
\end{widetext}
grouped by powers of $\lambda_{\mu}$.
The term in the second line runs over each unordered pair $\{\mu, \nu\}$ once.
For brevity, we have truncated this expression to second-order.
Later, we take the expansion to higher orders to uncover the parasitic effects.
This complicates the bookkeeping, but not the general strategy.

We proceed by enforcing the requirement that the block-off-diagonal terms in~\cref{eq:heffbch} must vanish in order to satisfy~\cref{eqn:decouple}.
This produces an iterative set of consistency conditions for the generator terms in~\cref{eqn:S-SW}, such that the transformation correctly decouples the $\Pproj$ and $\Qproj$ subspaces to any desired order.
These conditions depend on the structure of the original Hamiltonian.
In the following section, we describe two regimes of the full Hamiltonian in~\cref{eqn:Hstart} to which we can apply the method described above.

\begin{table*}
\caption{\label{tab:SW_conditions}
    \textbf{Block-off-diagonal terms in~\cref{eq:heffbch}.}
    The consistency conditions serve to enforce~\cref{eqn:decouple}.}

    $\begin{tblr}{|c|c|c|c|}
        \hline
        \text{Order} & \text{Block-off-diagonal term} & \text{Consistency condition} & \text{Label} \\
        \hline
        \lambda_a & [\hbare,\sop^{\lambda_a}]+\ham^{(a)} & [\hbare,\sop^{\lambda_a}]+\ham^{(a)}=0 & \condtag1 \\
        \hline[dotted]
        \lambda_b & [\hbare,\sop^{\lambda_b}]+\ham^{(b)} & [\hbare,\sop^{\lambda_b}]+\ham^{(b)}=0 & \condtag2 \\
        \hline[dotted]
        \lambda_c & [\hbare,\sop^{\lambda_c}] & \sop^{\lambda_c}=0 & \condtag3 \\
        \hline
        \lambda_a^2 & [\hbare,\sop^{\lambda_a^2}] & \sop^{\lambda_a^2}=0 & \condtag4 \\
        \hline[dotted]
        \lambda_b^2 & [\hbare,\sop^{\lambda_b^2}] & \sop^{\lambda_b^2}=0 & \condtag5 \\
        \hline[dotted]
        \lambda_c^2 & [\hbare,\sop^{\lambda_c^2}]+[\ham^{(c)},\sop^{\lambda_c}] & \sop^{\lambda_c^2}=0~[\text{using}~\condref3] & \condtag6 \\
        \hline
        \lambda_a\lambda_b & [\hbare,\sop^{\lambda_a\lambda_b}] & \sop^{\lambda_a\lambda_b}=0 & \condtag7 \\
        \hline[dotted]
        \lambda_a\lambda_c & [\hbare,\sop^{\lambda_a\lambda_c}]+[\ham^{(c)},\sop^{\lambda_a}] & [\hbare,\sop^{\lambda_a\lambda_c}]+[\ham^{(c)},\sop^{\lambda_a}]=0 & \condtag8 \\
        \hline[dotted]
        \lambda_b\lambda_c & [\hbare,\sop^{\lambda_b\lambda_c}]+[\ham^{(c)},\sop^{\lambda_b}] & [\hbare,\sop^{\lambda_b\lambda_c}]+[\ham^{(c)},\sop^{\lambda_b}]=0 & \condtag9 \\
        \hline
    \end{tblr}$
\end{table*}

\subsection{Regimes of interest}\label{sec:regimes}

Using this framework we can obtain effective Hamiltonians for the two experimental settings described in~\cref{sec:experiments}.
For the purpose of this section, they differ in the order to which we compute their effective Hamiltonians.
For the extracavity setting we seek a quadratic model where two-mode squeezing is the primary source of contamination to transduction, as the optical drive is not sufficiently detuned from the $\ket{0} \leftrightarrow \ket{2}$ transition to suppress it.
In the intracavity setting, we assume that this effect has been suppressed, and the transduction is instead vulnerable to higher-order nonlinearities.

The two experimental settings thus correspond to two different regimes, with different starting Hamiltonians.

\subsubsection{Extracavity}
\label{sec:extracavregime}

For the extracavity problem, we rewrite the full system Hamiltonian in~\cref{eqn:Hstart} in the form of~\cref{eqn:H-SW}:
\begin{subequations}
    \label{eqn:H_full_bp}
    \begin{align}
        \label{eqn:H0}
        &\hat H_0 = \hat H_\mathrm{cav} + \hat H_\mathrm{atom},
        \\
        \label{eqn:Hnu}
        &\ham^{(a)}/\hbar = g_{a} (\aop+\alpha) \sig_{20} + \hc
        ,
        \\
        \label{eqn:Hxi}
        &\ham^{(b)}/\hbar = g_{b} \bop\sig_{10} + \hc
        ,
        \\
        \label{eqn:Hzeta}
        &\ham^{(c)}/\hbar = g_{c} (\aop+\alpha)\sig_{21}  + \hc,
    \end{align}
\end{subequations}
where the two terms in~\cref{eqn:H0} are given by~\cref{eqn:Hcav-start,eqn:Hatom-start}.
The first two perturbative terms $\ham^{(a)}$ and $\ham^{(b)}$ couple the $\Pproj$ and $\Qproj$ subspaces, as they involve an atomic transition from the ground state $\ket{0}$ to an excited state.
These terms must be eliminated to obtain an effective Hamiltonian in the $\Pproj$ subspace.
This is a straightforward application of the Schrieffer-Wolff method, as these terms are akin to Jaynes-Cummings interaction terms~\cite{boissonneaultDispersiveRegimeCircuit2009,barnettDiagonalizingJaynesCummingsHamiltonian2024}.
The third perturbative term $\ham^{(c)}$ does not couple the $\Pproj$ and $\Qproj$ subspaces, as it induces transitions between the atomic excited states $\ket 1$ and $\ket 2$.
Nonetheless, we still treat it perturbatively, since otherwise, finding a solution for the generator of the Schrieffer-Wolff transformation becomes difficult, even at first order.

\subsubsection{Intracavity}
\label{sec:intracavregime}

In the intracavity regime, the two-mode squeezing effects are assumed to be negligible.
We tune the laser close to the $\ket{1}\leftrightarrow\ket{2}$ atomic transition by setting $\Delta = \omega_b$.
We may then make use of an additional rotating-wave approximation described in~\cref{sec:app_rwa_transduction}.
By moving into the rotating frame defined by
\begin{equation}
    \U = \exp{\left[ i \omega_b (\adag \aop + \bdag \bop + \sig_{11} + \sig_{22}) t \right]}
    ,
\end{equation}
and discarding any rotating terms, we obtain
\begin{subequations}
    \label{eqn:Hrwa-again}
    \begin{align}
        &\hat H_\mathrm{cav} / \hbar
        =
        0,
        \\
        \label{eqn:Hatom-II}
        &\hat H_\mathrm{atom} / \hbar
        =
        \Delta_{b} \sig_{11}
        +
        \Delta_{a} \sig_{22}
        ,
        \\
        &\hat H_\mathrm{int} / \hbar
        =
        g_a \sig_{20} \aop
        + g_b \sig_{10} \bop
        + \hc
        ,
        \\
        \label{eqn:Hdrive-II}
        &\hat H_\mathrm{drive} / \hbar
        =
        \alpha g_{c} \sig_{21}
        +
        \hc
    \end{align}
\end{subequations}
Then we may rewrite~\cref{eqn:Hrwa-again} in the form of~\cref{eqn:H-SW}:
\begin{subequations}
    \label{eqn:Hrwa_again1}
    \begin{align}
        \label{eqn:H0-II}
        &\hat H_0 = \hat H_\mathrm{atom} + \hat H_\mathrm{drive},
        \\
        &\ham^{(a)}/\hbar = g_{a} \aop \sig_{20} + \hc
        ,
        \\
        &\ham^{(b)}/\hbar = g_{b} \bop \sig_{10} + \hc
        ,
        \\
        &\ham^{(c)}/\hbar = 0
        .
    \end{align}
\end{subequations}
In this case, we have eliminated a third perturbative term $\hat H^{(c)}$ and absorbed the drive into the unperturbed Hamiltonian.
This makes it easier to push the perturbative analysis to higher orders in $\alpha$.

In both models, we have opted to use multiple perturbation parameters $\lambda_\mu$.
This is to acknowledge the different timescales of each perturbation term.
One can consider a scenario where the optical coupling rate is much stronger than the microwave coupling rate, $g_a \gg g_b$.
In such cases, we might expect terms that are proportional to $g_a^4$ to be much more relevant to the short timescale dynamics than terms proportional to $g_b^4$.
In such cases, having multiple perturbation parameters allows us to solely extract relevant higher-order terms.
For the purpose of this paper however, we derive every term of the effective Hamiltonians to the stated order.

\subsection{Block structure}

We now follow the general scheme described in~\cref{subsec:framework}.
Our starting point is the general form of the effective Hamiltonian in~\cref{eq:heffbch}.
For the two regimes of interest, we take the sum over the three perturbation indices: $\mu, \nu \in \{a, b, c\}$.

The two regimes have the same block structure:
$\hat H_0$ and $\hat H^{(c)}$ are block-diagonal with respect to $\Pproj$ and $\Qproj$, while $\hat H^{(a)}$ and $\hat H^{(b)}$ are block-off-diagonal.
Furthermore, the generator of the Schrieffer-Wolff transformation $\hat S$ is block-off-diagonal by construction.
This is a natural choice, since its role is to cancel block-off-diagonal terms in the full Hamiltonian.

This allows us to classify all terms in the effective Hamiltonian as either block-diagonal or block-off-diagonal.
The block structure of each commutator is determined using the following observations:
\begin{itemize}
\item The commutator between two operators with the same block structure is block-diagonal.
\item The commutator between two operators with opposite block structure is block-off-diagonal.
\end{itemize}

\begin{table*}
\caption{\label{tab:SW_Heff_terms}
    \textbf{Block-diagonal terms in~\cref{eq:heffbch}.}
    The final column shows equivalent expressions to those in the second column after applying the indicated consistency conditions from~\cref{tab:SW_conditions}.
    }

    $\begin{tblr}{|c|c|c|c|}
        \hline
        \text{Order} & \text{Block-diagonal term} & \text{Apply} & \text{Simplified term} \\
        \hline
        \lambda_c & \ham^{(c)} & \text{---} & \ham^{(c)} \\
        \hline
        \lambda_a^2 & [\ham^{(a)},\sop^{\lambda_a}]+\tfrac12[[\hbare,\sop^{\lambda_a}],\sop^{\lambda_a}] & \condref1 & \tfrac12[\ham^{(a)},\sop^{\lambda_a}] \\
        \hline[dotted]
        \lambda_b^2 & [\ham^{(b)},\sop^{\lambda_b}]+\tfrac12[[\hbare,\sop^{\lambda_b}],\sop^{\lambda_b}] & \condref2 & \tfrac12[\ham^{(b)},\sop^{\lambda_b}] \\
        \hline[dotted]
        \lambda_c^2 & \tfrac12[[\hbare,\sop^{\lambda_c}],\sop^{\lambda_c}] & \condref3 & 0 \\
        \hline
        \lambda_a\lambda_b & [\ham^{(a)},\sop^{\lambda_b}]+[\ham^{(b)},\sop^{\lambda_a}]+\tfrac12[[\hbare,\sop^{\lambda_a}],\sop^{\lambda_b}]+\tfrac12[[\hbare,\sop^{\lambda_b}],\sop^{\lambda_a}] & \condref1,\condref2 & \tfrac12[\ham^{(a)},\sop^{\lambda_b}]+\tfrac12[\ham^{(b)},\sop^{\lambda_a}] \\
        \hline[dotted]
        \lambda_a\lambda_c & [\ham^{(a)},\sop^{\lambda_c}]+\tfrac12[[\hbare,\sop^{\lambda_a}],\sop^{\lambda_c}]+\tfrac12[[\hbare,\sop^{\lambda_c}],\sop^{\lambda_a}] & \condref3 & 0 \\
        \hline[dotted]
        \lambda_b\lambda_c & [\ham^{(b)},\sop^{\lambda_c}]+\tfrac12[[\hbare,\sop^{\lambda_b}],\sop^{\lambda_c}]+\tfrac12[[\hbare,\sop^{\lambda_c}],\sop^{\lambda_b}] & \condref3 & 0 \\
        \hline
    \end{tblr}$
\end{table*}

In~\cref{tab:SW_conditions} we identify the block-off-diagonal terms of the effective Hamiltonian in~\cref{eq:heffbch} up to second-order.
The vanishing of these expressions yields a set of consistency conditions to enforce the decoupling requirement in~\cref{eqn:decouple}.
The conditions at each order build on those at lower order.
For example, condition~$\condref6$ at order $\lambda_c^2$ simplifies to $\sop^{\lambda_c^2} = 0$ once condition~$\condref3$ from order $\lambda_c$ is substituted.

In~\cref{tab:SW_Heff_terms}, we identify the block-diagonal terms in~\cref{eq:heffbch} which generate the corrections in the effective Hamiltonian.
These terms may then be simplified using the consistency conditions obtained in~\cref{tab:SW_conditions}.

Substituting the simplified expressions for the diagonal terms into~\cref{eq:heffbch} yields the following general expression for the second-order effective Hamiltonian,
\begin{equation}
    \begin{aligned}\label{eqn:Heff_simplified}
        \ham\eff
        ={}&
        \hbare + {\lambda_{c}}\ham^{(c)}
        + \frac{{\lambda_{a}}^2}{2}[\ham^{(a)}, \sop^{\lambda_{a}}]
        + \frac{{\lambda_{b}}^2}{2}[\ham^{(b)}, \sop^{\lambda_{b}}]
        \\
        &+  \frac{{\lambda_{a}}{\lambda_{b}}}{2} \left([\ham^{(a)}, \sop^{\lambda_{b}}] + [\ham^{(b)}, \sop^{\lambda_{a}}]\right) + \cdots
    \end{aligned}
\end{equation}
This expression holds for both regimes, since it uses only the shared block structure of~\cref{eqn:H_full_bp,eqn:Hrwa_again1}.
The specific form of the $\sop^{\lambda_\mu\ldots}$ operators is still undetermined.

Extending this procedure to higher-order is straightforward if lengthy.
In~\cref{app:SW_full} we present the consistency conditions required to obtain an effective Hamiltonian up to fourth-order.

\subsection{Constructing the generator}\label{subsubsec:iterative_S}

To find the explicit transformation to derive the effective Hamiltonian in each regime, we need to identify a suitable generator $\hat S$ with the form of~\cref{eqn:S-SW}.
Given the Hamiltonian in~\cref{eqn:Hstart}, we recognise that each individual term of the full generator must consist of a sum of expressions each composed from powers of $\aop$, $\bop$, $\sig_{ij}$ and their adjoints:
\begin{equation}
    \begin{aligned}
        \label{eqn:SW_ansatz}
        \sop^{\lambda_{a}^i \lambda_{b}^j \lambda_{c}^k}
        ={}&
        \sum_{p,q,r,s}
        \aop^{\dagger p} \aop^q \bop^{\dagger r} \bop^s
        \Big(
            c_{pqrs} \sig_{01} + d_{pqrs} \sig_{02} - \hc
        \Big)
        ,
    \end{aligned}
\end{equation}
where $p,q,r,s\geq 0$.
Setting $0\leq p + q + r + s\leq 3$ is sufficient to characterise each term up to third order, where the unknowns are the coefficients $c_{pqrs}$ and $d_{pqrs}$.
To find the expressions for each individual term of the full generator, we adopt a systematic and automated method whereby the ansatz in~\cref{eqn:SW_ansatz} is substituted into each consistency condition.
This generates closed sets of coupled linear equations, whose solution reveals the correct form of the generators.
From this, we find the effective Hamiltonians.
See~\cref{sec:app_SW_method} for more details.

In~\cref{tab:SWsols} we provide the solutions for the generator for both models up to second order.
All other terms of the generator up to this order are zero.
Here we have used the higher-order consistency conditions from~\cref{app:SW_full}.

\begin{table*}
\caption{\label{tab:SWsols}
    \textbf{Nonzero terms of the generator in~\cref{eqn:S-SW}.}
    Up to second-order, for~\cref{eqn:H_full_bp,eqn:Hrwa_again1}.}

    $\begin{tblr}{|c|c|c|}
        \hline
        \makecell{\text{Generator term(s)}} & \makecell{\text{Transduction with two-mode squeezing}} & \makecell{\text{Transduction with Kerr nonlinearities}} \\
        \hline
        \sop^{\lambda_{a}} & \frac{g_a}{\Delta_{a}}\adag\sig_{02} + \frac{\alpha g_a}{\Delta+\Delta_{a}}\sig_{02}-\hc & \frac{\alpha g_ag_c}{\alpha^2g_c^2-\Delta_{a}\Delta_{b}}\adag\sig_{01} -\frac{\Delta_{b} g_a}{\alpha^2g_c^2-\Delta_{a}\Delta_{b}}\adag\sig_{02}-\hc\\
        \hline[dotted]
        \sop^{\lambda_{b}} & \frac{g_b}{\Delta_{b}}\bdag\sig_{01}-\hc & \frac{\alpha g_bg_c}{\alpha^2g_c^2-\Delta_{a}\Delta_{b}}\bdag\sig_{02} -\frac{\Delta_{a} g_b}{\alpha^2g_c^2-\Delta_{a}\Delta_{b}}\bdag\sig_{01}-\hc \\
        \hline[dotted]
        \SetCell[r=2]{m}{ \sop^{{\lambda_{a}}{\lambda_{c}}}} & -\frac{\alpha^2g_a g_c}{(\Delta+\Delta_{a})(\Delta_{b}+\omega_b)}\sig_{01} - \frac{\alpha g_a g_c}{(\Delta + \Delta_{a})(\Delta+\Delta_{b} + \omega_b)}\aop\sig_{01}  & \SetCell[r=2]{m}0 \\
        & - \frac{\alpha g_a g_c}{\Delta_{a}(-\Delta + \Delta_{b} + \omega_b)}\adag\sig_{01} - \frac{g_a g_c}{\Delta_{a}(\Delta_{b} + \omega_b)}\adag\aop\sig_{01} - \hc & \\
        \hline[dotted]
        \sop^{{\lambda_{b}}{\lambda_{c}}} & -\frac{\alpha g_b g_c}{\Delta_{b}(\Delta+\Delta_{a}-\omega_b)}\bdag\sig_{02} - \frac{g_b g_c}{\Delta_{b}(\Delta_{a}-\omega_b)}\adag\bdag\sig_{02} - \hc & 0 \\
        \hline
    \end{tblr}$
\end{table*}

\subsection{Effective Hamiltonians}\label{subsubsec:construct_Heff}

We can now construct the effective Hamiltonians for the two regimes of interest.
In each case, this is taken to the order that reveals the dominant parasitic effect, using the generators in~\cref{tab:SWsols} and the higher-order terms in~\cref{app:SW_full}.

\subsubsection{Extracavity}\label{subsub:case1res}

In the extracavity regime, two-mode squeezing first appears at third order:
\begin{equation}
    \begin{aligned}
        \ham_\mathrm{eff}^{\Pproj} / \hbar
        ={}&
        \chi_\alpha \alpha^2
        +(\Delta + \chi_a )\adag \aop
        +(\omega_b + \chi_b )\bdag \bop
        \\
        &+ \big( \Omega_a \adag + \Omega_b \bdag + \hc \big)
        \\
        &+ \big( g\bs \adag \bop + g\bp \adag \bdag + \hc \big)
        \\
        &+ \big( \zeta \adag\aop \bdag + \hc \big),
        \label{eqn:Heff}
    \end{aligned}
\end{equation}
where the superscript $\Pproj$ denotes effective dynamics restricted to the ground subspace.
The second-order corrections have coefficients
\begin{subequations}
\begin{align}
    \label{eqn:chi-alpha}
    &\chi_\alpha = -\frac{g_a^2}{\Delta+\Delta_a},
    \\
    \label{eqn:chi-a}
    &\chi_a = -\frac{g_a^2}{\Delta_a},
    \\
    \label{eqn:chi-b}
    &\chi_b = -\frac{g_b^2}{\Delta_b},
    \\
    \label{eqn:Omega-a}
    &\Omega_a = \frac{\alpha}{2}(\chi_\alpha + \chi_a),
\end{align}
\end{subequations}
and third-order corrections have coefficients
\begin{subequations}
    \begin{align}
    \label{eqn:Omega-b}
    &\Omega_b
    =
    \frac{\alpha^2 g_a g_b g_c}{2 (\Delta + \Delta_a) \Delta_b}
    \left(
        \frac{1}{1 + \frac{\omega_b}{\Delta_b}}
        +
        \frac{1}{1 - \frac{\omega_b}{\Delta + \Delta_a}}
    \right)
    ,
    \\
    \label{eqn:g-t}
    &g\bs
    =
    \frac{\alpha g_a g_b g_c}{2 \Delta_a \Delta_b}
    \left(
        \frac{1}{1 + \frac{\omega_b - \Delta}{\Delta_b}}
        +
        \frac{1}{1 - \frac{\omega_b - \Delta}{\Delta_a}}
    \right)
    ,
    \\
    \label{eqn:g-s}
    &g\bp
    =
    \frac{\alpha g_a g_b g_c}{2 (\Delta + \Delta_a) \Delta_b}
    \left(
        \frac{1}{1 + \frac{\omega_b + \Delta}{\Delta_b}}
        +
        \frac{1}{1 - \frac{\omega_b + \Delta}{\Delta + \Delta_a}}
    \right)
    ,
    \\
    \label{eqn:zeta}
    &\zeta
    =
    \frac{g_a g_b g_c}{2 \Delta_a \Delta_b}
    \left(
        \frac{1}{1 + \frac{\omega_b}{\Delta_b}}
        +
        \frac{1}{1 - \frac{\omega_b}{\Delta_a}}
    \right)
    .
\end{align}
\end{subequations}
The first line of~\cref{eqn:Heff} contains dispersive frequency shifts of the atomic ground state due to the optical drive $\chi_\alpha$, optical cavity $\chi_a$, and microwave resonator $\chi_b$.
In the second line, the terms proportional to $\Omega_a$ and $\Omega_b$ describe how the optical drive (with apparent amplitude $\alpha$) scatters on the atomic transitions, feeding light into the cavities.
This manifests as additional coherent driving of the optical cavity ($\Omega_a \propto \alpha$), and self-induced scattering into the microwave resonator ($\Omega_b \propto \alpha^2$).
On the third line are the transduction and two-mode squeezing terms proportional to $g\bs$ and $g\bp$, respectively.
The fourth line contains a cubic effect proportional to $\zeta$.

Singularities in these corrections mark the boundary of their validity.
For example, consider the transduction coefficient in~\cref{eqn:g-t}: if either of the cavities are resonant with the atomic transitions ($\Delta_{a} = 0$ or $\Delta_{b} = 0$) then the expression blows up.
The remaining two singularities are less transparent: $\Delta - \omega_b = \Delta_{b}$ rearranges to $\omega_a - \omega_\mathrm{L} = \omsiglev_1$, so the drive resonantly populates $\ket{1}$, while $\Delta - \omega_b = -\Delta_{a}$ becomes $\omega_\mathrm{L} + \omega_b = \omsiglev_2$, populating $\ket{2}$.
The singularities of the remaining coefficients admit similar interpretations.

With the AC Stark shifts, the transduction and two-mode squeezing resonances become $\Delta+\chi_a = \omega_b+\chi_b$ and $\Delta+\chi_a = -(\omega_b+\chi_b)$.
We operate the system as a transducer and set the former.
In this setting, and for $\omega_b \gg |\Delta_b|$, the two-mode squeezing has the following strength relative to transduction:
\begin{equation}
    \label{eqn:z}
    \left| \frac{g\bp}{g\bs} \right|
    \approx
    \left|
        \frac{1}{2(1 - {\omega_b}/{\Delta_a})}
    \right|
    .
\end{equation}
Transduction is dominant for $\omega_b \gg |\Delta_a|$.
However, when $\Delta_a$ is comparable to or larger than $\omega_b$, there is competition from the two-mode squeezing.
In~\cref{sec:extracavity} we analyse the quality of transduction in this setting.

\subsubsection{Intracavity}\label{subsub:case2res}

In the intracavity regime, nonlinearities such as the Kerr effect first appear at fourth order:
\begin{equation}
    \begin{aligned}
        \ham_\mathrm{eff}^{\Pproj} / \hbar
        ={}&
        \big( \tilde{\Lambda}_a + \xi_{2,2} \big) \adag \aop
        +
        \big( \tilde{\Lambda}_b + \xi_{2,2} \big) \bdag \bop
        \\
        &+ \big( \tilde{g}\bs + \tfrac{1}{2}\xi_{3,1} + \tfrac{1}{2}\xi_{1,3} \big) \big( \adag \bop + \hc \big)
        \\
        &+ \xi_a \big( \adag \aop \big)^2 + \xi_b \big( \bdag \bop \big)^2 + \xi_\text{cross} \, \adag \aop \bdag \bop
        \\
        &+ \big( \xi_{1,3} \adag \aop^2 \bdag + \xi_{3,1} \bdag \bop^2 \adag + \hc \big)
        \\
        &+ \xi_{2,2} \big( \hat{a}^{\dagger 2} \bop^2 + \hc \big).
        \label{eqn:Hdiag1}
    \end{aligned}
\end{equation}
The second-order corrections have coefficients
\begin{subequations}
    \begin{align}
        \label{eqn:Lambda-a}
        &\tilde{\Lambda}_a = \frac{\Delta_b g_a^2}{\alpha^2 g_c^2 - \Delta_a \Delta_b},
        \\
        \label{eqn:Lambda-b}
        &\tilde{\Lambda}_b = \frac{\Delta_a g_b^2}{\alpha^2 g_c^2 - \Delta_a \Delta_b},
        \\
        \label{eqn:g-t-tilde}
        &\tilde{g}\bs = -\frac{\alpha g_a g_b g_c}{\alpha^2 g_c^2 - \Delta_a \Delta_b},
    \end{align}
\end{subequations}
and the fourth-order corrections have coefficients
{\allowdisplaybreaks
\begin{subequations}
    \begin{align}
        \label{eqn:xi-a}
        &\xi_a = -\frac{\Delta_b g_a^4 (\alpha^2 g_c^2 + \Delta_b^2)}{(\alpha^2 g_c^2 - \Delta_a \Delta_b)^3},
        \\
        \label{eqn:xi-b}
        &\xi_b = -\frac{\Delta_a g_b^4 (\alpha^2 g_c^2 + \Delta_a^2)}{(\alpha^2 g_c^2 - \Delta_a \Delta_b)^3},
        \\
        \label{eqn:xi-cross}
        &\xi_\text{cross} = -\frac{g_a^2 g_b^2 (3\alpha^2 g_c^2 + \Delta_a \Delta_b)(\Delta_a + \Delta_b)}{(\alpha^2 g_c^2 - \Delta_a \Delta_b)^3},
        \\
        \label{eqn:xi-13}
        &\xi_{1,3} = \frac{\alpha g_a^3 g_b g_c (\alpha^2 g_c^2 + 2\Delta_b^2 + \Delta_a \Delta_b)}{(\alpha^2 g_c^2 - \Delta_a \Delta_b)^3},
        \\
        \label{eqn:xi-31}
        &\xi_{3,1} = \frac{\alpha g_a g_b^3 g_c (\alpha^2 g_c^2 + 2\Delta_a^2 + \Delta_a \Delta_b)}{(\alpha^2 g_c^2 - \Delta_a \Delta_b)^3},
        \\
        \label{eqn:xi-22}
        &\xi_{2,2} = -\frac{\alpha^2 g_a^2 g_b^2 g_c^2 (\Delta_a + \Delta_b)}{(\alpha^2 g_c^2 - \Delta_a \Delta_b)^3}.
    \end{align}
\end{subequations}
}

\Cref{eqn:Hdiag1} contains processes and corrections beyond the standard beam-splitter process.
The emerging nonlinear terms are microwave-, optical- and cross-Kerr processes in the third line.
In the fourth line, we have higher-order beam-splitter terms that are dependent on the optical cavity photon number and microwave cavity photon number respectively.
In the fifth line, we find a higher-order beam-splitter process of the form $(\aop^{\dagger}\bop)^2 + (\aop\bop^{\dagger})^2$.
At fourth order there are also corrections to the microwave detunings, optical detunings, and linear beam-splitter term (contained in the first two lines).
In~\cref{sec:beyond_quad} we study the effect that the emerging nonlinearities have on the quality of transduction.

\subsubsection{Comparison}

Since we performed an additional rotating-frame transformation to completely remove the optical and microwave cavity energy terms in~\cref{eqn:Hrwa_again1}, the coefficients in front of the cavity energy terms of~\cref{eqn:Hdiag1} are small compared to those in~\cref{eqn:Heff}.
The AC Stark shifts $\tilde{\Lambda}_a$ and $\tilde{\Lambda}_b$, and beam-splitter coefficient $\tilde{g}\bs$ also have a different form.
However, under the condition $\alpha g_c\ll |\Delta_{a}|,|\Delta_{b}|$, we recover the rates $\tilde{\Lambda}_a \rightarrow \chi_a$, $\tilde{\Lambda}_b \rightarrow \chi_b$, and $\tilde{g}\bs \rightarrow g\bs$.
We did not treat the optical driving as a perturbation in the intracavity regime, and so $\alpha g_c$ need not be small.
However, the excited states, which are dressed by the drive, must remain far detuned from the ground state; this fails where the coefficients above diverge.
In contrast, our model for uncovering two-mode squeezing did treat the optical driving as a perturbation, and is thus constrained by $\alpha g_c\ll |\Delta_{a}|,|\Delta_{b}|$.

\section{Extracavity setting}\label{sec:extracavity}
We now turn to exploring the physical consequences of the effective Hamiltonians just derived.
In this section, we analyse the relationship between the microwave and optical fields \textit{external} to the transduction device associated with~\cref{eqn:Heff}.
This models a mode of operation of the device in which travelling wave microwave modes incident on the microwave cavity are transduced to travelling wave optical modes emitted by the optical cavity.
In this sense, the work presented here builds on Ref.~\cite{williamsonMagnetoOpticModulatorUnit2014}, with the primary addition to the model being the parasitic two-mode squeezing which can limit the transduction performance even if the device is perfectly impedance matched.

In~\cref{sec:beyond_quad} we will discuss an alternative mode of operation in which an intracavity microwave field is transduced to an intracavity optical field.
There we focus primarily on the effect of the nonlinear interactions due to higher order contributions.

\subsection{Input-output theory}\label{subsec:extracavity-io}

The effective Hamiltonian in~\cref{eqn:Heff} describes the intracavity dynamics of the transduction device.
To relate the intracavity fields to the external fields we turn to input-output theory~\cite{Gardiner1985}.
This is easiest to apply to Hamiltonians that are quadratic in the mode operators, which generate linear Heisenberg--Langevin equations.

However,~\cref{eqn:Heff} is not of this form, owing to its residual cubic term.
In~\cref{app-sec:linearisation} we linearize the dynamics about the driven steady state of the optical cavity by applying a displacement transformation that also cancels the linear drives proportional to $\Omega_a$ and $\Omega_b$.
In this frame the cubic term is suppressed by a factor of $1/|\alpha|$ relative to the remaining interaction terms, where $\alpha$ is the amplitude of the coherent optical field generated in the cavity by the incident laser, and is assumed to be large.
We therefore neglect the cubic term to obtain a quadratic Hamiltonian:
\begin{equation}
    \label{eqn:Heff-approx}
    \ham \eff / \hbar
    \approx
    \Delta' \adag \aop
    +
    \omega_b' \bdag \bop
    +
    \left(
        g' \bs \adag \bop
        +
        g' \bp \adag \bdag
        +
        \hc
    \right)
    .
\end{equation}
Formulae for the corrected frequencies $\Delta'$ and $\omega_b'$, and coupling strengths $g\bs'$ and $g\bp'$, are given in~\cref{app-sec:linearisation}.
The corrections arise from the AC Stark shifts $\chi_a,\chi_b$ of the cavity resonances, as well as the term proportional to $\zeta$, which modifies $\Delta'$ and the beam-splitter and photon-pair couplings in~\cref{eqn:Heff}.

With the Hamiltonian simplified to a quadratic form, we can apply the machinery of input-output theory.
The details of the calculation are provided in~\cref{app-sec:input-output}.
We arrive at an input-output relation of the form
\begin{equation}
    \label{eqn:io}
    \vect x \outp (\omega)
    =
    \vect S (\omega)
    \vect x \inp (\omega)
    +
    \vect v (\omega)
    ,
\end{equation}
where we have defined a vector of creation/annihilation operators for the optical and microwave modes:
\begin{equation}
    \label{eqn:x}
    \vect x (\omega)
    =
    \begin{pmatrix}
        \aop (\omega)
        \\
        \bop (\omega)
        \\
        \adag (\omega)
        \\
        \bdag (\omega)
    \end{pmatrix}
    .
\end{equation}
The subscripts `in' and `out' refer to the input and output fields for each mode.
There are two contributions to the output modes in~\cref{eqn:io}: \textit{external} input modes that are mixed by the scattering matrix $\vect S (\omega)$, and \textit{internal} input modes that couple to the intracavity modes via internal losses.
The latter is contained in the vector $\vect v (\omega)$, each element of which is a linear combination of internal modes.
Expressions for both $\vect S (\omega)$ and $\vect v (\omega)$ are given in~\cref{app-sec:input-output}, and depend on the effective Hamiltonian and the cavity loss rates.

\subsection{Microwave-to-optical transduction}\label{subsec:extracavity-transduction}

Now we restrict ourselves to the case of microwave-to-optical transduction.
The first row of~\cref{eqn:io} gives us the output optical field:
\begin{equation}
    \label{eqn:aout}
    \aop \outp
    =
    \vect S_{12} \bop \inp
    +
    \vect S_{14} \bop \inp \dg
    +
    \hat N
    ,
\end{equation}
where the first and second terms contain the transduced microwave signal, and the final term represents the remaining noise, collected into a single operator:
\begin{equation}
    \begin{aligned}
        \label{eqn:N}
        \hat N
        ={}&
        \vect S_{11} \aop \inp
        +
        \vect S_{13} \aop \inp \dg
        +
        \vect v_1
        .
    \end{aligned}
\end{equation}
All terms are frequency-dependent; we have dropped $\omega$ in the notation for clarity.
The scattering matrix elements determine the relative strength of the following processes:
$\vect S_{11}$ optical reflection,
$\vect S_{12}$ microwave-to-optical transduction,
$\vect S_{13}$ optical self-squeezing, and
$\vect S_{14}$ microwave-optical two-mode squeezing.

Formulae for these scattering matrix elements are provided in~\cref{app-sec:scattering-coefficients}.
The general expressions are unwieldy, so for simplicity we restrict ourselves to the resonance condition for transduction $\Delta' = \omega_b'$.
For further clarity, we provide expressions to leading order in an expansion where the microwave frequency $\omega_b'$ is much larger than the coupling strengths $g\bs'$ and $g\bp'$, and the cavity loss rates $\kappa_a$ and $\kappa_b$.

The coefficient for transduction is then
\begin{equation}
    \label{eqn:S12}
    \vect S_{12}
    \approx
    \frac{
        -4 i g\bs' \sqrt{\kappa_a\extt \kappa_b \extt}
        }{
        4 |g\bs'|^2 + (\kappa_a - 2i \omega') (\kappa_b - 2i \omega')
        }
    ,
\end{equation}
where $\omega'=\omega-\omega_b'$ is the detuning from the central frequency of transduction $\omega_b'$, and $\kappa_{a}\extt$ and $\kappa_{b}\extt$ denote the loss rate of cavity excitations into the \textit{external} modes.
In an experiment, these external modes correspond to the optical fibre and microwave transmission line that carry excitations into or out of the cavity.
We explicitly differentiate these channels from absorption and scattering into uncollected radiation.
The latter are described by the internal loss rates $\kappa_{a,b}\intt$.
Together, the two rates yield the total loss rates $\kappa_{a,b} = \kappa_{a,b}\extt + \kappa_{a,b}\intt$.

The two relative squeezing coefficients (normalised to the transduction rate) are
\begin{align}
    \label{eqn:S13}
    &\frac{\vect S_{13}}{\vect S_{12}}
    \approx
    \frac{g\bp'}{2\omega_b'}
    \sqrt{\frac{\kappa_a\extt}{\kappa_b\extt}}
    ,
    \\
    \label{eqn:S14}
    &\frac{\vect S_{14}}{\vect S_{12}}
    \approx
    -
    \frac{g\bp'}{g\bs'}
    \frac{(\kappa_b - 2i \omega')}{4i \omega_b'}
    .
\end{align}
The transduction coefficient in~\cref{eqn:S12} reproduces the result of Ref.~\cite{williamsonMagnetoOpticModulatorUnit2014}.
Its modulus approaches unity at the impedance-matching condition $|g\bs'| = \sqrt{\kappa_a\kappa_b}/2$ when all cavity loss is external, $\kappa_{a,b}\extt = \kappa_{a,b}$.

\subsubsection{Efficiency}\label{subsec:extracavity-efficiency}

In the following sections, we use the expression for the output optical field in~\cref{eqn:aout} to characterise the quality of microwave-to-optical transduction.

Transduction is typically characterised by the photon-number conversion efficiency: the ratio of mean output optical photons to mean input microwave photons.
As we will see, this can be a problematic definition.
For the following calculation we assume that the external input microwave field is in an arbitrary state and that all other input fields (including the internal modes that enter through $\vect v_1$) are in vacuum.
We also use the commutation relations of the input modes and the noise contribution obtained in~\cref{app-sec:input-output}.

It follows from~\cref{eqn:aout,eqn:N} that the \textit{measured efficiency} decomposes in the following way:
\begin{equation}
    \label{eqn:eta-meas}
    \eta_\mathrm{meas}
    =
    \frac{\langle \aop \outp\dg \aop \outp\rangle}{\langle \bop \inp\dg \bop \inp\rangle}
    =
    \eta
    +
    G_0
    +
    G_\phi
    .
\end{equation}
The three terms are given by
\begin{subequations}
    \begin{align}
        \label{eqn:eta}
        &\eta
        =
        | \vect S_{12} |^2
        ,
        \\
        \label{eqn:G-0}
        &G_0
        =
        | \vect S_{14} |^2
        +
        \frac{1}{\bar n\inp}
        \Big(
            | \vect S_{13} |^2
            +
            | \vect S_{14} |^2
        \Big)
        ,
        \\
        \label{eqn:G-phi}
        &G_\phi
        =
        \frac{2}{\bar n\inp}
        {
            \mathrm{Re}\! \left(
                \vect S_{12} \vect S_{14}^* \langle \bop \inp^2 \rangle
            \right)
        }
        ,
    \end{align}
\end{subequations}
where $\bar n\inp = \langle \bop \inp\dg \bop \inp\rangle$ is the average photon number of the microwave input state.
Only the first of these three terms corresponds to transduction.
The second two terms are phase-insensitive and phase-sensitive contributions from the two-mode squeezing term in the Hamiltonian.
We will see that these contributions reduce the fidelity of the transduction even though they increase the energy of the optical output of the transducer.

Now consider two input states: a number state $\ket n$ and a coherent state $\ket \beta$, where $\beta = |\beta| e^{i\phi}$.
If these states have identical average photon number $n = |\beta|^2 = \bar n\inp$, then they have the same coherent conversion efficiency $\eta$ and $G_0$.
They differ in their phase-sensitive contribution:
\begin{equation}
    \label{eqn:Gphi-cases}
    G_\phi
    =
    \begin{cases}
        0
        , &\ket{n}
        ,
        \\
        2\,\mathrm{Re} \Big(
            \vect S_{12} \vect S_{14}^* e^{2i\phi}
        \Big)
        , &\ket{\beta}
        .
    \end{cases}
\end{equation}
This highlights two flaws with the use of efficiency as a metric for transduction.
First, the photon number measured at the transducer output can be contaminated with noise photons in the presence of non-negligible two-mode squeezing $g\bp'$.
Second, the effect is \textit{input-state-dependent}, so a single number cannot characterise the transduction quantum channel.

These concerns become important as transducers improve in quality and are used to share resource states between quantum modules.
In this regime it is more appropriate to assess the transducer on a state-by-state basis, for which fidelity is a better metric.
This is analogous to the case of quantum memories where noise processes in the memory mean that the energy extracted from the memory is not a useful metric for its usefulness in storing quantum states, and fidelity is the preferred metric~\cite{Hedges2010}.

\subsubsection{State fidelity}\label{subsec:extracavity-fidelity}

\begin{figure}
    \includegraphics[width=\linewidth]{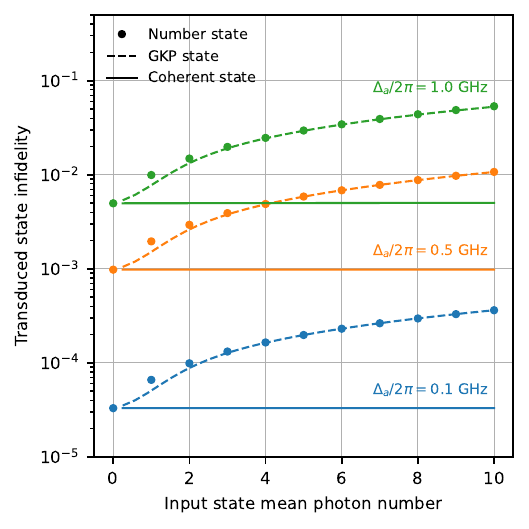}
    \caption{
        \textbf{Microwave-optical transduction.}
        State infidelity as a function of the mean photon number of the input state, for number states (circles), coherent states (solid lines), and GKP states (dashed lines).
        Parameters given in~\cref{tab:rochman-parameters}.
        }
    \label{fig:extracavity-transduction}
\end{figure}

As a case study, we compute the transduction fidelity for a variety of states: number states, coherent states, and Gottesman-Kitaev-Preskill (GKP) states~\cite{gottesmanEncodingQubitOscillator2001,Grimsmo_review}.
Current transduction experiments focus on number states and coherent states, while GKP states are of longer-term interest.
A particularly compelling use case for quantum transduction is to up-convert non-Gaussian resource states that can be made deterministically in the microwave regime.
GKP state preparation has been demonstrated in superconducting microwave cavities utilising the nonlinearity of Josephson junctions~\cite{campagne-ibarcqQuantumErrorCorrection2020,lachance-quirionAutonomousQuantumError2024}.
Up-converting these states would provide an alternative to experiments that seek to produce GKP states directly in the optical regime~\cite{konnoLogicalStatesFaulttolerant2024,Larsen2025} where nonlinearities are usually accompanied by both linear and nonlinear loss mechanisms and it is often necessary to postselect on low probability events detected by number-resolving photodetectors.
GKP states are attractive resource states for this purpose, as they also offer a layer of error correction, affording us a strategy to mitigate the noise of an imperfect transducer~\cite{gottesmanEncodingQubitOscillator2001,Grimsmo_review}.

We characterise each state family as a function of the input mean photon number $\bar n$.
For number states and coherent states, $\bar n$ is simply a property of the state, as in the previous section.
In contrast, an ideal GKP state is a superposition of infinitely-squeezed coherent states that form an infinite grid in phase space~\cite{gottesmanEncodingQubitOscillator2001}.
Such a state is unphysical as it requires infinite mean photon number.
However, one can construct approximate GKP states with a finite photon number and finite squeezing.
Thus, a finite-energy GKP state may also be characterised by its mean photon number~\cite{albertPerformanceStructureSinglemode2018}:
\begin{equation}
    \bar{n}_\text{GKP}(\Delta_\text{env})
    = \frac{1}{2\Delta_\text{env}^2}-\frac12
    ,
\end{equation}
where $\Delta_\text{env}$ is a Gaussian envelope parameter that sets the extent of the physical GKP state in phase space.
Note that smaller-$\bar{n}_\text{GKP}$ states are easier to realise, but this comes at the cost of correctability.
Using this, we can parametrise all three state families.

For the following analysis, we assume that the bandwidth of the pulse containing the state is small compared to the transduction response.
In this way, we can evaluate expressions using the scattering matrix at the central frequency for transduction.

For pure initial states $\hat \rho\inp$, the state fidelity of the transduced output state $\hat \rho\outp$ is~\cite{Jozsa1994}
\begin{align}
    \mathcal F
    =
    \Tr[\hat \rho\inp \hat \rho\outp ]
    .
\end{align}
This can be expressed in terms of the input and output \emph{characteristic functions} as
\begin{equation}
    \mathcal F
    =
    \frac{1}{\pi}
    \int\ \! d^2z \:
    \Phi \inp (z) \Phi \outp (-z)
    ,
\end{equation}
where $\Phi (z)$ denotes the characteristic function of the quantum state $\rho$.
The two characteristic functions are those of the input microwave state and the output optical state:
\begin{subequations}
    \begin{align}
        \label{eqn:Phi-in}
        &\Phi \inp (z)
        =
        \Big\langle\!
            \exp{\Big( z \bop \inp \dg - z^* \bop \inp \Big)}
        \Big\rangle
        ,
        \\
        \label{eqn:Phi-out}
        &\Phi \outp (z)
        =
        \Big\langle\!
            \exp{\Big( z \aop \outp \dg - z^* \aop \outp \Big)}
        \Big\rangle
        ,
    \end{align}
\end{subequations}
respectively.
In~\cref{app-sec:extracavity-transduction}, we show that the characteristic function of the output state has the form
\begin{equation}
    \label{eqn:Phi-out-final}
    \Phi \outp (z)
    =
    \mathcal K (z)
    \Phi \inp (\tilde z)
    ,
\end{equation}
where $\mathcal K(z)$ depends on the moments of the noise operator in~\cref{eqn:N}, and $\tilde z = z \vect S_{12}^* - z^* \vect S_{14}$ is a rescaled complex argument that depends on the scattering matrix elements.
\Cref{eqn:Phi-out-final} follows from the expression for the output optical mode in~\cref{eqn:aout}, together with the commutation relations of the input modes.
We have assumed that all input modes except the external microwave mode carrying the initial state are in vacuum.

Combining these results, the fidelity reduces to
\begin{equation}
    \mathcal F
    =
    \frac{1}{\pi}
    \int\ \! d^2z \:
    \mathcal K (z) \Phi \inp (z) \Phi \inp (-\tilde z)
    .
\end{equation}
This lets us compute the transduced state fidelity from the characteristic function of the input state and the moments of the noise operator.

\begin{table}
\caption{\label{tab:rochman-parameters}
    \textbf{Extracavity experimental device parameters.}
    The first three are taken from Ref.~\cite{rochmanMicrowavetoopticalTransductionErbium2023}; the final three isolate the effects of off-resonant two-mode squeezing.}

    $\begin{tblr}{|c|c|c|}
        \hline
        \text{Parameter} & \text{Symbol} & \text{Value} \\
        \hline
        \text{Optical cavity loss rate} & \kappa_a/2\pi & 13.2~\text{GHz} \\
        \hline[dotted]
        \text{Microwave cavity loss rate} & \kappa_b/2\pi & 2.0~\text{MHz} \\
        \hline[dotted]
        \text{Microwave resonator frequency} & \omega_b/2\pi & 4.94~\text{GHz} \\
        \hline
        \text{Effective beam-splitter coupling} & |g\bs'| & \sqrt{\kappa_a \kappa_b} /2 \\
        \hline[dotted]
        \text{External optical loss rate} & \kappa_a\extt & \kappa_a \\
        \hline[dotted]
        \text{External microwave loss rate} & \kappa_b\extt & \kappa_b \\
        \hline
    \end{tblr}$
\end{table}

\Cref{fig:extracavity-transduction} shows the transduced state infidelity $1-\mathcal F$ for each state family as a function of the mean photon number of the input state, using the parameters of the device in Ref.~\cite{rochmanMicrowavetoopticalTransductionErbium2023}, given in~\cref{tab:rochman-parameters}.
To isolate the degradation due to the off-resonant two-mode squeezing, we adopt the following strategy.
First, we operate at the impedance-matching condition $|g\bs'| = \sqrt{\kappa_a \kappa_b} /2$ identified in Ref.~\cite{williamsonMagnetoOpticModulatorUnit2014}, which gives unit coherent conversion efficiency $\eta$.
Second, we set the external loss rate of each cavity equal to its measured total loss rate, $\kappa_{a,b}\extt = \kappa_{a,b}$, thereby removing internal loss from the comparison.
We then sweep the optical detuning parameter $\Delta_a$; recall from~\cref{eqn:z} that the ratio $\Delta_a/\omega_b$ controls the strength of two-mode squeezing $g\bp'$ relative to transduction $g\bs'$.
We plot $\Delta_a/2\pi = 0.1$, $0.5$, and $1$ GHz.

Increasing $\Delta_a$ (orange and green) raises the floor of the transduced state infidelity for all three state families.
For $\Delta_a/2\pi = 100$ MHz (blue line) the contribution of two-mode squeezing is real but ultimately negligible.
In a real device the transduction quality is expected to be dominated by internal loss.
We have verified numerically that including the inferred internal loss rates has far more impact on the transduction fidelity than the effects of squeezing that we have isolated here.
We note from~\cref{fig:extracavity-transduction} that an order-of-magnitude increase in $\Delta_a$ does lift the infidelity floor above $10^{-3}$.
Therefore, as long as future devices are operated in the regime $\omega_b \gg |\Delta_a|$, the effects of two-mode squeezing remain negligible.

The state families also differ in how their infidelity grows with mean photon number: it rises steadily for number and GKP states, while coherent states are relatively unperturbed.
Even for simple number states, the infidelity varies by an order of magnitude over the range of $\bar n$ considered.
This behaviour arises because the characteristic functions of number states and GKP states have support at increasingly large values of $|z|$ as $\bar n$ increases, while this is not true of coherent states.
The output characteristic functions given by~\cref{eqn:Phi-out-final} are multiplied by the function $\mathcal{K}(z)$ which has a fixed Gaussian envelope that has a more dramatic effect on states with support at large $|z|$.

In terms of the more familiar Wigner function, the noisy transduction performs a Gaussian convolution on the Wigner function of the input state.
This has a larger effect on states with rapid oscillations in their Wigner function, like the number states and GKP states as $\bar n$ increases.
On the other hand, the shape of the coherent state Wigner function is the same for all $\bar n$, thus leading to the essentially constant fidelities seen in~\cref{fig:extracavity-transduction}.

In summary we have seen that due to the parasitic photon pair creation process the fidelity of transduction is reduced.
This means that we would like to operate in a regime where $|g\bs'| \gg |g\bp'|$ to suppress this process.
As discussed in~\cref{app-sec:linearisation}, the ratio $|g\bp'/g\bs'|$ is approximately the same as $|g\bp/g\bs|$ given by~\cref{eqn:z} and is small when $\omega_b \gg |\Delta_a|$.
Thus the atomic response typically ensures that this process is suppressed.
In alternative approaches to transduction a broadband nonlinearity like the Pockels effect is used to generate the transduction.
For such materials we would have $|g\bp'|\simeq |g\bs'|$ and in this case it is necessary that $\kappa_a\ll \omega_b$ to suppress the photon pair production.
This can be hard to achieve and there exist alternative approaches to suppressing the pair creation that involve an additional optical cavity mode~\cite{Rueda:16,sahuEntanglingMicrowavesOptical2023,wernerElectroopticConversionItinerant2026}.
An advantage of the set-up we are considering is that this additional complexity is not required to get good transduction.

Up to now we have used state fidelity to characterize the performance of the transducer.
For a GKP state, however, the state fidelity is not the most relevant figure of merit.
Since the information encoded in a GKP state can be recovered through error-correction, we should instead consider the \textit{logical fidelity} of the encoded information passing through the transduction channel.

\subsubsection{Logical fidelity}

We can imagine a quantum computer using GKP states to encode qubits that are produced by microwave sources, such as circuit QED systems.
These are transduced to the optical regime where logical operations on the GKP qubits can be performed at room temperature using Gaussian operations and high efficiency optical homodyne detection.
Error correction of the GKP state in the optical can partially recover from loss and noise generated during transduction.
The logical gate fidelity quantifies the encoded information that is recoverable after transduction.
Ref.~\cite{shawLogicalGatesReadOut2024} provides a description for how to compute the average gate fidelity of a GKP qubit subject to a Gaussian channel.
In~\cref{app-sec:extracavity-transduction} we follow this procedure and obtain the following expression for the average gate fidelity:
\begin{equation}
    1 - \bar {\mathcal F}_\mathrm{gate}
    \approx
    \frac23
    \operatorname{erfc} {\left( \sqrt\frac{\pi}{8 \sigma_-^2} \right)}
    +
    \frac23
    \operatorname{erfc} {\left( \sqrt\frac{\pi}{8 \sigma_+^2} \right)}
    ,
\end{equation}
where $\sigma_\pm^2$ describe the effect of the finite $\bar n$ of the GKP states as well as the loss and noise experienced by the two quadratures at the output of the transducer.
These two noise variances act orthogonally on the encoded qubit; they manifest as logical-Z and logical-X errors, respectively.
Their strengths are approximately given by
\begin{equation}
    \label{eqn:sigma-pm}
    \sigma_\pm^2
    \approx
    \frac{\Delta_{\rm env}^2}{2}
    +
    \frac{\gamma_{\rm eff,\pm}}{2}
    +
    \frac{\gamma_{\rm eff,\pm}^2}{8 \Delta_{\rm env}^2}
    +
    \sigma_{G,\pm}^2
    ,
\end{equation}
where each quadrature has an associated effective loss $\gamma_{\rm eff,\pm}$ and Gaussian noise $\sigma_{G,\pm}$.
Formulae for these two terms are provided in~\cref{app-sec:extracavity-transduction}.
As in the previous section, we consider the impedance-matched setting and neglect internal loss.
In so doing, we isolate the noise imparted on the GKP state due to off-resonant squeezing.
We obtain the following expressions
\begin{align}
    &\gamma_{\rm eff,\pm}
    =
    \mp \frac{\kappa_b^2}{16 \omega_b'^2} \left| \frac{g\bp}{g\bs} \right|^2
    ,
    \\
    &\sigma_{G,\pm}^2
    =
    \frac{2\kappa_a^2 + \kappa_b^2}{32 \omega_b'^2}
    \left| \frac{g\bp}{g\bs} \right|^2
    .
\end{align}
Both of these terms grow with the squeezing strength that sets the floor of the state infidelities in the previous section.
However,~\cref{eqn:sigma-pm} shows that they compete against the GKP envelope parameter $\Delta_{\rm env}$, which is a property of the encoded state.
For the device parameters of Ref.~\cite{rochmanMicrowavetoopticalTransductionErbium2023}, we find that the infidelity is determined entirely by the envelope parameter $\Delta_{\rm env}$, up to an error floor that occurs only at extremely large mean photon number $\bar n_{\rm GKP}$.
In contrast to the state fidelities, increasing $\Delta_a$ yields a far smaller change in the logical fidelity.

Put simply, the off-resonant squeezing noise added during transduction can be effectively mitigated with error-correction.
This feature persists well into the domain where individual state fidelities become compromised.
It is for this reason that we are interested in resource states like GKP states that afford us the opportunity to correct the noise added as a result of imperfect transduction.
This concern is particularly relevant given the deleterious effects that higher-order nonlinearities have on transduction.
We explore this further in~\cref{sec:beyond_quad}.

Before we do so, we briefly comment on an alternative use case for the device studied in this paper: microwave-optical entangled photon pair generation.

\subsection{Microwave-optical entanglement}\label{subsec:extracavity-hybrid-entanglement}

While in the above scenario the two-mode squeezing is detrimental to the transduction process, we now discuss harnessing this process for generating microwave-optical entanglement, as depicted schematically in~\cref{fig:biphoton-emission}.

Entanglement between the microwave and optical domains is a resource for state transfer by teleportation~\cite{bennett1993teleporting}.
This means the entanglement generation process can be used for the same applications as we have in mind for high quantum efficiency transduction and may potentially have some advantages in experimental implementation.
Here we restrict ourselves to quantifying entanglement generation in this mode of operation.
For simplicity, we treat a pure two-mode squeezing interaction, setting $g\bs'=0$ in~\cref{eqn:Heff-approx}, and quantify the entanglement rate for the rare-earth-ion device~\cite{rochmanMicrowavetoopticalTransductionErbium2023}.

We work with the quadratic effective Hamiltonian in~\cref{eqn:Heff-approx} at the resonance condition for two-mode squeezing $\Delta' = -\omega_b'$.
We assume that all input modes are in vacuum, such that the map in~\cref{eqn:io} outputs a zero-mean Gaussian state fully described by its covariance matrix.
In~\cref{app-sec:extracavity-entanglement} we provide a formula for the covariance matrix in terms of the frequency-dependent scattering matrix $\vect S(\omega)$.
From the covariance matrix we may then quantify two-mode entanglement in terms of the logarithmic negativity $E_N$.
For this calculation, we must specify a temporal mode shape for the output fields; we choose a Gaussian of temporal width $\tau$, such that its spectral width is matched to the bandwidth of the two-mode squeezing resonance.

\begin{figure}
    \includegraphics[width=\linewidth]{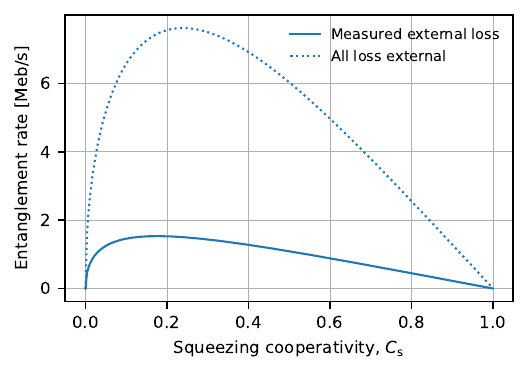}
    \caption{
        \textbf{Microwave-optical entanglement.} 
        Entanglement generation rate as a function of the squeezing cooperativity $C\bp$, for the measured external loss rates $\kappa_a\extt/2\pi = 2.9$ GHz and $\kappa_b\extt/2\pi = 0.85$ MHz of Ref.~\cite{rochmanMicrowavetoopticalTransductionErbium2023} (solid line), and with all loss external (dotted line).
        Parameters in~\cref{tab:rochman-parameters}.
        }
    \label{fig:hybrid-entanglement}
\end{figure}

\cref{fig:hybrid-entanglement} shows the entanglement generation rate $E_N/\tau$ as a function of the cooperativity for the two-mode squeezing: $C\bp = 4|g\bp'|^2/(\kappa_a \kappa_b)$.
As cooperativity increases the microwave and optical modes become more strongly correlated, so the quality of the generated entanglement improves. 
However, this stronger interaction also narrows the spectral window of the emitted photons, and so the bandwidth of the pair generation resonance decreases, and goes to zero as $C\bp \rightarrow 1$.

This results in a trade-off between the strength of entanglement and the bandwidth over which that entanglement is emitted. 
The useful entanglement rate is governed by a balance between these two effects: weak coupling gives broad but weak correlations, while very strong coupling gives strong but spectrally narrow correlations. 
The maximum useful rate occurs between these limits, where the entanglement is sufficiently strong while the emission bandwidth has not become too narrow.

For the device in Ref.~\cite{rochmanMicrowavetoopticalTransductionErbium2023} the computed optimum occurs at low-cooperativity: $C\bp \approx 0.2$.
Interestingly, we find this to be true for both a calculation that uses the inferred internal losses (solid), and one that considers a scenario where all loss is external (dotted).

The observation that the optimal rate of entanglement generation is at moderate cooperativity suggests a potential advantage of this sort of device over transduction. 
As we have seen optimal transduction requires $C=1$, while the optimal entanglement generation rate can be achieved with $C\approx0.2$ in our example parameters. 
It is not required to achieve cooperativity close to one.

\section{Intracavity setting}\label{sec:beyond_quad}

So far our analysis has focused on the impact two-mode squeezing plays in the transduction of states of interest. By adopting an input-output framework, we were able to characterise the transduction efficiency of an output optical signal from an input microwave signal, and by extension quantify the contamination due to the presence of two-mode squeezing. In this section, we suppress the two-mode squeezing in favour of studying parasitic effects beyond the quadratic model that was investigated in~\cref{sec:extracavity}. 
As atom-cavity coupling rates increase, these higher-order processes become non-negligible, necessitating a study of their impact on the transduction of states of interest.

Since the focus of this study is nonlinearities, the input-output framework motivated in~\cref{subsec:extracavity-io,subsec:extracavity-transduction} is less helpful because the resulting Heisenberg-Langevin equations cannot be solved. Therefore we switch to a Schr\"odinger picture to analyse the transfer of quantum states between microwave and optical fields that are \textit{internal} to the transduction device. 
This closed system formulation is justified if we assume that the dynamics induced by nonlinearities are much faster than dissipation from the two cavities. 
Cavity loss is known to limit the performance of transduction protocols. 
Here, we attempt to understand whether the nonlinear response of atoms
sets another limit.

We study the quality of microwave-to-optical transduction for number states, coherent states and GKP states.
We show that performance degrades as we increase the average photon number of the input state.

\subsection{Internal fidelity}\label{subsec:FOM_beyond}

\begin{figure}
    \centering
    \includegraphics[page=3, width=\columnwidth]{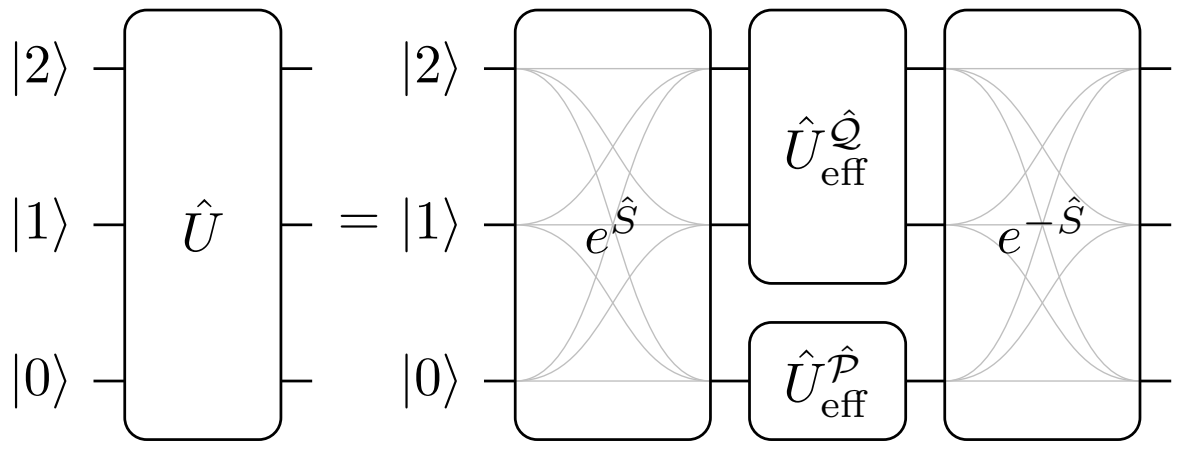}
    \caption{\label{fig:SW_evolution} 
    \textbf{Unitary evolution of the atom during transduction.} 
    In the Schrieffer-Wolff frame, the effective evolution of the low-energy subspace $\Pproj$ and the excited subspace $\Qproj$ are decoupled. 
    However, the frame transformation that relates the full evolution to the effective evolution reintroduces mixing between $\Pproj$ and $\Qproj$.
    }
\end{figure}

As in~\cref{sec:extracavity}, we characterise the quality of transduction via fidelity. We write the time evolution of the initial state in the microwave cavity
\begin{equation}
    \ket{\psi(t)} = \hat U (t) 
        \left(
        \ket{0}_\text{atom}\otimes\ket{0}_\text{opt}\otimes\ket{\phi}_\text{mic}
        \right)
        ,
\end{equation}
where $\hat U (t)$ denotes unitary evolution under the full Hamiltonian for a time $t$.
Here we have used the same tensor product notation as in~\cref{eqn:state-notation}.
We restrict our attention to a closed system setting. Ultimately, we only care about the evolution of the optical state and so we trace over the microwave and atomic degrees of freedom 
\begin{equation}\label{eqn:opt_trace}
    \hat \rho_\text{opt} (t) 
    = 
    \Tr_{\text{atom},\text{mic}}
    [\ket{\psi(t)}\bra{\psi(t)}]
.
\end{equation}
Comparing this evolved optical state to the target optical state $\ket{\phi}:=\ket{\phi}_\text{opt}$, we obtain the \textit{internal fidelity}
\begin{equation}
    \label{eqn:fid_CQS_eqn1}
    \fid_{\rm int}(t) 
    = 
    \braket{
        \phi| 
        \hat \rho_\text{opt} (t) 
        |\phi
        }
    .
\end{equation} 
In this scenario, the fidelity of transduction is reduced only by the parasitic nonlinearities, not by cavity loss.
We can rewrite the expression for the internal fidelity in~\cref{eqn:fid_CQS_eqn1} using the Schrieffer-Wolff transformation:
\begin{equation}
    \label{eqn:fid2}
    \fid_{\rm int}(t) 
    = 
        \prescript{}{S}{\braket{\phi |
        \hat \rho_{\text{opt},S}(t) 
        | \phi}}_S
    ,
\end{equation} 
where $\ket{\cdot}_S = e^{-\sop}\ket{\cdot}$ denotes a state in the Schrieffer-Wolff frame and $\hat \rho _{\text{opt},S}(t)$ is the evolved optical state in the Schrieffer-Wolff frame
\begin{equation}
    \hat \rho _{\text{opt},S}(t) = \Tr_{\text{atom},\text{mic}}[\ket{\psi_S(t)}\bra{\psi_S(t)}]
    ,
\end{equation}
with $\ket{\psi_S(t)} = \U\eff(t)\ket{0, 0, \phi}_S$. In this representation, the unitary evolution under the effective Hamiltonian has the decomposition:
\begin{equation}
    \hat U\eff 
    = 
    \hat U\eff^{\Pproj}
    \otimes
    \hat U\eff^{\Qproj}
    ,
\end{equation}
where $\hat U\eff^{\Pproj} = \Pproj \hat U\eff \Pproj$ and $\hat U\eff^{\Qproj} = \Qproj \hat U\eff \Qproj$. 
The full unitary evolution is related to this effective unitary evolution by the circuit shown in~\cref{fig:SW_evolution}. Crucially, the transformation into and out of the Schrieffer-Wolff frame reintroduces coupling between the $\Pproj$ and $\Qproj$ subspaces. Consequently, the atomic excited space evolution impacts the fidelity of transduction.

\subsection{Numerical simulations}
\label{subsec:simulations}

In this section we test how accurately different effective models describe the exact dynamics of an atom-based transducer.
We consider the following four numerical models, which differ in the Hamiltonian used to generate the evolution.

\begin{enumerate}[(a)]
    \item \textit{Exact} 
    uses $\hat H$ the full Hamiltonian at the transduction resonance condition; see~\cref{eqn:Hrwa-again}.
    
    \item \textit{Beam-splitter} 
    uses $\ham_\text{eff}^{\Pproj,(2)}$ the effective Hamiltonian in the atomic ground subspace truncated to second-order; see~\cref{eqn:Hdiag1}.
    This model contains the AC Stark shifts and transduction beam-splitter term. 
    It is equivalent to the model studied in Ref.~\cite{williamsonMagnetoOpticModulatorUnit2014}.
    
    \item \textit{Ground-space nonlinear} 
    uses $\ham_\text{eff}^{\Pproj}$ in full, which includes fourth-order terms; see~\cref{eqn:Hdiag1}. 
    This model includes the nonlinear terms that are the main focus of this section.
    
    \item \textit{Full nonlinear}
    uses $\ham_\text{eff}$.
    Here we include the full effective evolution in both the ground and excited subspaces.
\end{enumerate} 

We simulate the time evolution under each Hamiltonian and find the time $t = T_\text{max}$ that maximises the internal fidelity according to~\cref{eqn:fid_CQS_eqn1}.
In the case of the beam-splitter model, we can identify the time of transfer $T_\text{max}$ analytically (see~\cref{subsec:Ttransfer}).
\begin{equation}\label{eqn:time.bs}
    T_\text{max} 
    = 
    \frac{\pi}{\sqrt{4 \widetilde{g}\bs^2 + (\tilde{\Lambda}_{b}-\tilde{\Lambda}_{a})^2}}
    .
\end{equation}
For a resonant setup where $\tilde{\Lambda}_b=\tilde{\Lambda}_a$, the internal fidelity should approach 1. 
Conversely, any mismatch $\tilde{\Lambda}_b \neq \tilde{\Lambda}_a$ will introduce a rapid dephasing of the two modes, resulting in more rapid --- albeit significantly less faithful --- transduction.
For all other models we simply determine $T_{\max{}}$ numerically.

Naturally, the difference between models will be dictated by the specific parameters of the system (coupling rates and detunings). 
We always set the resonance condition for transduction and compensate for the AC Stark shifts with the condition $\tilde{\Lambda}_a = \tilde{\Lambda}_b$ which requires $g_b = g_a\sqrt{\Delta_{b}/\Delta_{a}}$ (see~\cref{subsec:Ttransfer}). 
Since the driving term is not treated as a perturbation in this section, we can consider a stronger optical drive strength such that $|\Delta_{b}|<|\alpha g_c|<|\Delta_{a}|$ is away from the drive strength at which the coefficients diverge.
This aids in reducing the time of transfer as the beam-splitter rate is proportional to the amplitude of the coherent driving field. 

\subsection{Design considerations and parameters}

In order to achieve transduction rates that exceed optical cavity loss (the dominant dissipation), atom-based transducers rely on ensembles.
An ensemble of $N$ atoms boosts the effective beam-splitter and Kerr terms by a factor $N$.
The downside is the inhomogeneous broadening.
Atom-to-atom variations in transition frequencies dephase the collective behaviour of the ensemble.
This, in turn, tarnishes the quality of transduction.
This is the essential trade-off for atomic ensembles: more atoms boost the atom-cavity coupling and \textit{increase} the beam-splitter strength, but more atoms increase inhomogeneous effects that \textit{reduce} the beam-splitter strength. 

One strategy is to enhance individual atom-cavity couplings $g_{a,b}$, such that we can reduce the overall number of atoms needed to achieve a given transduction rate.
However, decreasing $N$ and increasing $g_{a,b}$ strengthens the Kerr terms [which scale as $g_{a,b}^4$; \cref{eqn:xi-a,eqn:xi-b}] relative to the beam-splitter [which scales as $g_{a,b}^2$; \cref{eqn:g-t-tilde}].
Similar considerations apply to analogous systems like electro-optomechanical transducers, where increasing the coupling rates will also enhance nonlinear effects.

Another issue is the sensitivity of nonlinear effects to the average photon number $\bar n$ of an input state.
The Kerr effect scales as $\bar n^2$, in comparison to the beam-splitter that scales as $\bar n$.
Consequently, larger quantum states are generally more vulnerable to parasitic nonlinear effects.

The design of an atom-based transducer must strike a balance between these competing effects.
Therefore, in our numerical simulations we primarily investigate the transduction fidelity in a parameter regime relevant to experiments and vary the average photon number $\bar n$ of the input state.

For the remainder of this work we use the parameters in~\cref{tab:TofValues}. We include experimental values from Refs.~\cite{fernandez-gonzalvoCavityenhancedRamanHeterodyne2019,rochmanMicrowavetoopticalTransductionErbium2023}, and calculate their effective rates from~\cref{eqn:Hdiag1}. The values chosen in this paper are enhanced to investigate nonlinear effects in the few photon regime. The optical atom-cavity coupling rate $g_a$ is within one order of magnitude of Ref.~\cite{rochmanMicrowavetoopticalTransductionErbium2023}. 
To make a clean study of the nonlinear effects, we enhance the microwave atom-cavity coupling $g_b$ to satisfy the resonant condition of transduction.
Optical and microwave frequency detunings $\Delta_a$ and $\Delta_b$ are taken from Ref.~\cite{fernandez-gonzalvoCavityenhancedRamanHeterodyne2019}. 
We scale the optical driving rate $\alpha g_c$ to achieve microsecond-scale transduction time of transfer.
We anticipate variations in these coupling rates and detunings, which will heavily depend on the experimental setup. 
Regardless, the values chosen here are sufficient to explore the impact of nonlinear effects for a variety of input states.

\begin{table*}
\caption{\label{tab:TofValues}
    \textbf{Numerical values of system parameters.}}

    $\begin{tblr}{|c|c|c|c|c|}
        \hline
        \SetCell[r=2]{m} \text{Parameter} & \SetCell[r=2]{m} \text{Symbol} & \SetCell[c=3]{c} \text{Value (MHz)} & & \\
        \hline[dotted]
         & & \text{Ref.~\cite{fernandez-gonzalvoCavityenhancedRamanHeterodyne2019}} & \text{Ref.~\cite{rochmanMicrowavetoopticalTransductionErbium2023}} & \text{\Cref{sec:beyond_quad}} \\
        \hline
        \text{Optical detuning} & \Delta_{a}/2\pi & 170 & 300 & 170 \\
        \hline[dotted]
        \text{Microwave detuning} & \Delta_{b}/2\pi & 25 & 65 & 25 \\
        \hline[dotted]
        \text{Optical coupling rate} & g_a/2\pi & 5.2\times 10^{-5} & 0.783 & 5 \\
        \hline[dotted]
        \text{Microwave coupling rate} & g_b/2\pi & 0.757~(P_\text{mic} = 1~\text{mW}) & 2.55\times 10^{-4} & 1.917 \\
        \hline[dotted]
        \text{Optical driving rate} & |\alpha g_c|/2\pi & 0.415~(P_\text{opt} = 12~\text{mW}) & 11.5 & 100 \\
        \hline
        \text{Transduction rate} & |\tilde{g}\bs|/2\pi & 3.84\times 10^{-9} & 1.19\times 10^{-7} & 0.167 \\
        \hline[dotted]
        \text{Optical Kerr rate} & |\xi_a|/2\pi & 1.49\times 10^{-24} & 1.47\times 10^{-8} & 8.73\times 10^{-4} \\
        \hline[dotted]
        \text{Microwave Kerr rate} & |\xi_b|/2\pi & 2.10\times 10^{-5} & 1.57\times 10^{-20} & 4.70\times 10^{-4} \\
        \hline[dotted]
        \text{Cross Kerr rate} & |\xi_\text{cross}|/2\pi & 1.67\times 10^{-14} & 3.99\times 10^{-14} & 3.23\times 10^{-3} \\
        \hline[dotted]
        \text{Higher-order transduction} & |\xi_{2,2}|/2\pi & 6.78\times 10^{-19} & 2.65\times 10^{-16} & 9.42\times 10^{-4} \\
        \hline
    \end{tblr}$
\end{table*}

\subsection{Microwave-to-optical transduction}

\subsubsection{Number states}\label{subsec:number.states}

While number states are not leading candidates for encoding quantum information due to their sensitivity to photon loss,
they provide a convenient insight into the way that nonlinearities degrade transduction. 

\begin{figure}
    \includegraphics[]{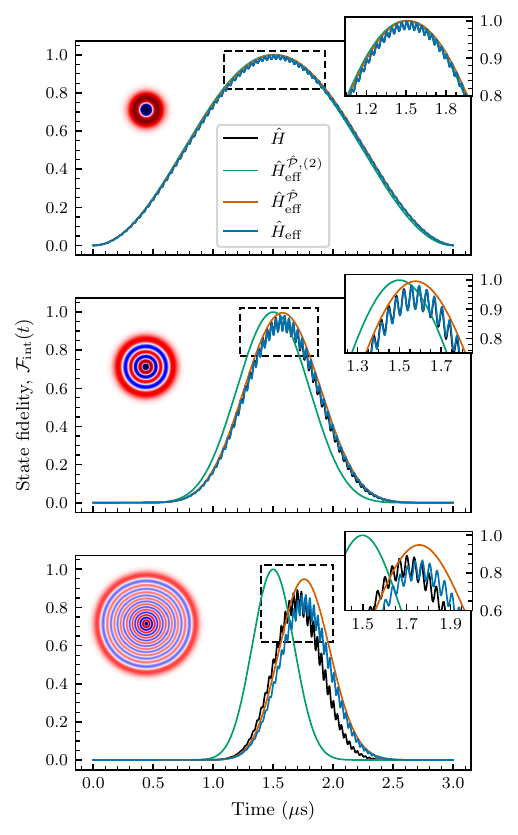}
    \put(-209,373){(a)}
    \put(-209,249){(b)}
    \put(-209,125){(c)}
    \subfloat{\label{fig:fid_npho_a}}%
    \subfloat{\label{fig:fid_npho_b}}%
    \subfloat{\label{fig:fid_npho_c}}
    \caption{\label{fig:fidelity_time_npho} 
    \textbf{Number state transduction.}
    Internal fidelity of transduction as a function of time,
    simulated for an input microwave number state with (a) $n = 1$, (b) $n = 5$ and (c) $n = 15$ photons.
    Coloured curves show the evolution under the four models: exact (black), beam-splitter (green), ground-state nonlinearities (orange), and full nonlinearities (blue).
    Each plot has two insets: (left) Wigner function of the transduced state in the optical cavity and (right) zoomed-in traces of the fidelity around its maximum value.
    }
\end{figure}

In~\cref{fig:fidelity_time_npho} we plot the fidelity of transduction for a microwave number state $\ket{0, 0, n}$ as a function of time.
We do so for three different number states $n = 1, 5, 15$, and for each of the four models described in~\cref{subsec:simulations}.

We observe a relative lag in the transduction time-of-transfer as we increase the photon number $n$.
There are two effects that contribute to the lag between the beam-splitter model (green), and the nonlinear models (orange and blue).
They are: fourth-order corrections to the beam-splitter term, and a fourth-order photon number-dependent beam-splitter term [see~\cref{eqn:Hdiag1}].
These are proportional to $\xi_{1,3}$ and $\xi_{3,1}$ [see~\cref{eqn:xi-13,eqn:xi-31}] and their net effect is to \textit{reduce} the total beam-splitter rate.
The second correction is amplified for larger photon number states.

Including higher-order effects also reduces the maximum fidelity.
This reduction grows with the input photon number $n$. 
The oscillations that emerge in the exact model (black) are associated with population in the atomic excited states, as this feature is captured by the model that includes excited state evolution (blue).
From this we can see that nonlinearities conspire to degrade transduction, and excited-state participation lowers it further still.

In~\cref{fig:fid_npho_a,fig:fid_npho_b}, the nonlinear effective models (orange/blue) are in close agreement with the exact model (black). 
By not accounting for the atomic excited state, the ground-space nonlinear model (orange) only captures the fidelity envelope, 
but begins to deviate in~\cref{fig:fid_npho_b}. 
The nonlinearity builds with the number of photons, which is reflected in the breakdown of the effective model that includes the atomic excited states (blue) in~\cref{fig:fid_npho_c}. 
Although we still capture the oscillations, there is 
an additional lag that is not accounted for in the effective model.
We associate this feature with the next level of corrections in the perturbation theory. 

In~\cref{fig:fid_num_states} we plot the maximum fidelity of transduction as a function of the photon number $n$, for each of the four models.
This plot shows the divergence of the simple beam-splitter model (green) for higher photon-number input states.
In order to better approximate the true system evolution (black), we must incorporate higher-order nonlinearities (orange/blue) and the excited state participation (blue).

\subsubsection{Coherent states}\label{subsec:coherent.states}

\begin{figure}
    \includegraphics[]{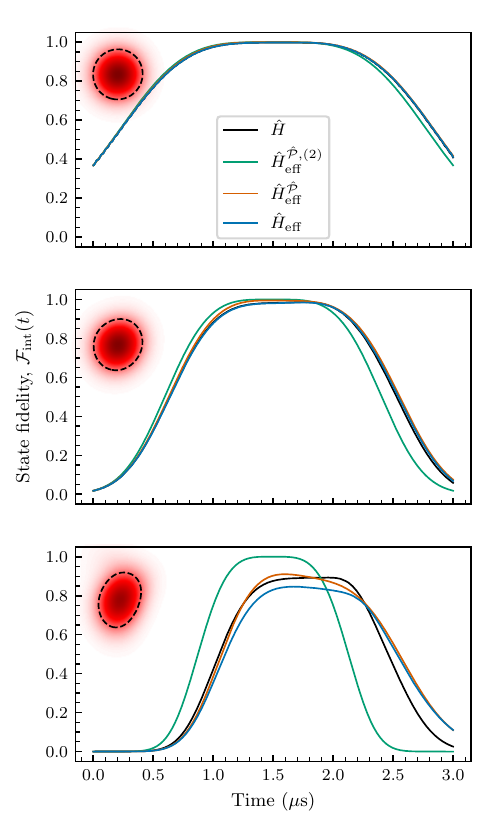}
    \put(-21,373){(a)}
    \put(-21,249){(b)}
    \put(-21,125){(c)}
    \subfloat{\label{fig:fid_coh_a}}%
    \subfloat{\label{fig:fid_coh_b}}%
    \subfloat{\label{fig:fid_coh_c}}
    \caption{\label{fig:fidelity_time_coh} 
    \textbf{Coherent state transduction.}
    Internal fidelity of transduction as a function of time,
    simulated for an input microwave coherent state with mean photon number (a) $|\beta|^2 = 1$, (b) $|\beta|^2 = 4$ and (c) $|\beta|^2 = 16$.
    Coloured curves show the evolution under the four models: exact (black), beam-splitter (green), ground-state nonlinearities (orange), and full nonlinearities (blue).
    Each plot has an inset showing the Wigner function of the transduced state.
    }
\end{figure}

Transduction is often discussed in the context of mapping coherent states from the microwave to optical domains~\cite{arnoldConvertingMicrowaveTelecom2020}.
These states should be particularly sensitive to Kerr effects.
They will shear
under the action of the Kerr nonlinearities, and the photon-number-dependent frequency shifts will detune the optical and microwave modes, ultimately reducing the fidelity of transduction.

To verify these intuitions, we consider the dynamics of a system prepared in a coherent state $\ket{0, 0, \beta}$ (here we assume $\beta$ is real). 
As before, we simulate evolution and calculate the fidelity of transduction.
However, in this case we compensate for the global phase acquired during transduction, see~\cref{subsec:phase_correction} for more details.

In~\cref{fig:fidelity_time_coh} we plot the fidelity of transduction for input microwave coherent states with different mean photon numbers $|\beta|^2 = 1, 4, 16$, for each of the four models.
We observe the same trend as before, where the effective models capture the dynamics qualitatively for the lower-amplitude states in~\cref{fig:fid_coh_a,fig:fid_coh_b}, but break down at the larger amplitudes in~\cref{fig:fid_coh_c}. 

As with number states, we find that the beam-splitter model (green) predicts perfect transduction with no lag, while models that include nonlinearities (blue/orange) more accurately reflect the true evolution (black).
In the coherent state case however, the full nonlinear model (blue) and true evolution (black) no longer produce oscillations. In the Fock state case, the target optical state can only be achieved when the microwave state is in vacuum and the atomic state is in the ground state as the four models are excitation-conserving. Thus, all of the excitations from the initial microwave state are moved completely to the optical state for perfect transduction. This is not the case for coherent states, however, as coherent states are made up of a series of number-state components. Thus, higher number states of the initial microwave coherent state can generate lower optical number states whilst having the atom in an excited state as well as the microwave state being in a non-vacuum state. Instead, if we insisted that the microwave state must return to the vacuum and the atom to the ground state, we would see these oscillations emerge for the coherent state case, albeit reduced in amplitude due to dephasing between the number-state components of the coherent state.

In~\cref{fig:fid_coh_c}, the full nonlinear model (blue) no longer captures the reduction in the fidelity of the exact model (black).
As before, this is because higher-order corrections become non-negligible for larger mean photon numbers.

\begin{figure}
    \includegraphics[]{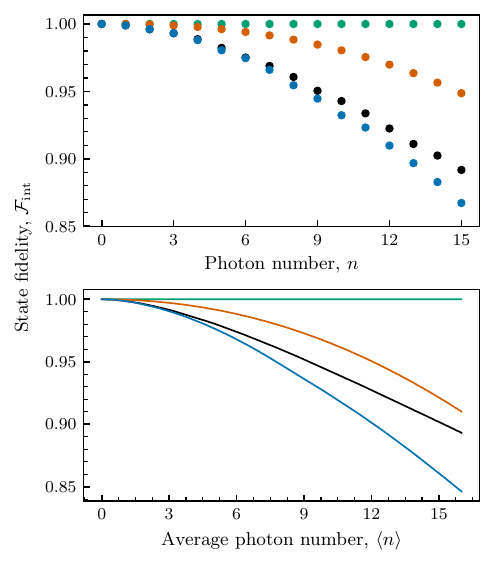}
    \put(-190,210){(a) Number states}
    \put(-190,77){(b) Coherent states}
    \subfloat{\label{fig:fid_num_states}}%
    \subfloat{\label{fig:fid_coh_states}}
    \caption{\label{fig:maxfidelity_both} 
    \textbf{Varying input state photon number.}
    Maximum fidelity of transduction for input microwave (a) number states and (b) coherent states, as a function of their (mean) photon number.
    Coloured curves show the evolution under the four models: exact (black), beam-splitter (green), ground-state nonlinearities (orange), and full nonlinearities (blue).
    }
\end{figure}

In~\cref{fig:fid_coh_states} we plot the maximum fidelity of coherent state transduction as a function of the mean photon number. 
Much like for the number states, we find that the nonlinear terms and the excited state dynamics are critical for accurately describing the transduction. 
The resulting fidelities are significantly lower, confirming our expectations that coherent states are more sensitive to nonlinearities in the atomic medium.

\subsubsection{Gottesman-Kitaev-Preskill states}\label{subsec:gkp.states}

Having explored number states and coherent states,
we now
investigate the transduction of GKP states.
To compute this numerically, we make use of the stabilizer subsystem decomposition described in Ref.~\cite{shawStabilizerSubsystemDecompositions2024}.
The optical Hilbert space can be decomposed in the following way: $\mathcal H = \mathcal H_{\rm c} \otimes \mathcal H_{\rm s}$, where $\mathcal H_{\rm c}$ is the codespace (i.e. a two-level subspace for a qubit code), and $\mathcal H_{\rm s}$ is the so-called syndrome space.
A general bosonic state $\hat{\rho}$ can be mapped to a logical qubit state via
\begin{align}
    \label{eqn:D}
    \hat {\mathcal D} (\hat{\rho}) 
    = 
    \frac{1}{2}
    \left(
        \bar I
        + \langle\hat{X}_\text{m}\rangle \bar X
        + \langle\hat{Y}_\text{m}\rangle \bar Y
        + \langle\hat{Z}_\text{m}\rangle \bar Z
    \right)
    ,
\end{align}
where $\{\bar I, \bar X, \bar Y, \bar Z\}$ are the set of logical Pauli operators that live in the codespace $\mathcal H_{\rm c}$, and $\{\hat{X}_\text{m}, \hat{Y}_\text{m}, \hat{Z}_\text{m}\}$ are a set of measurement operators that live in the full space $\mathcal H$. 
The expressions for these measurement operators can be found in Ref.~\cite{matsosRobustDeterministicPreparation2024a}. 

\begin{figure}
    \includegraphics[]{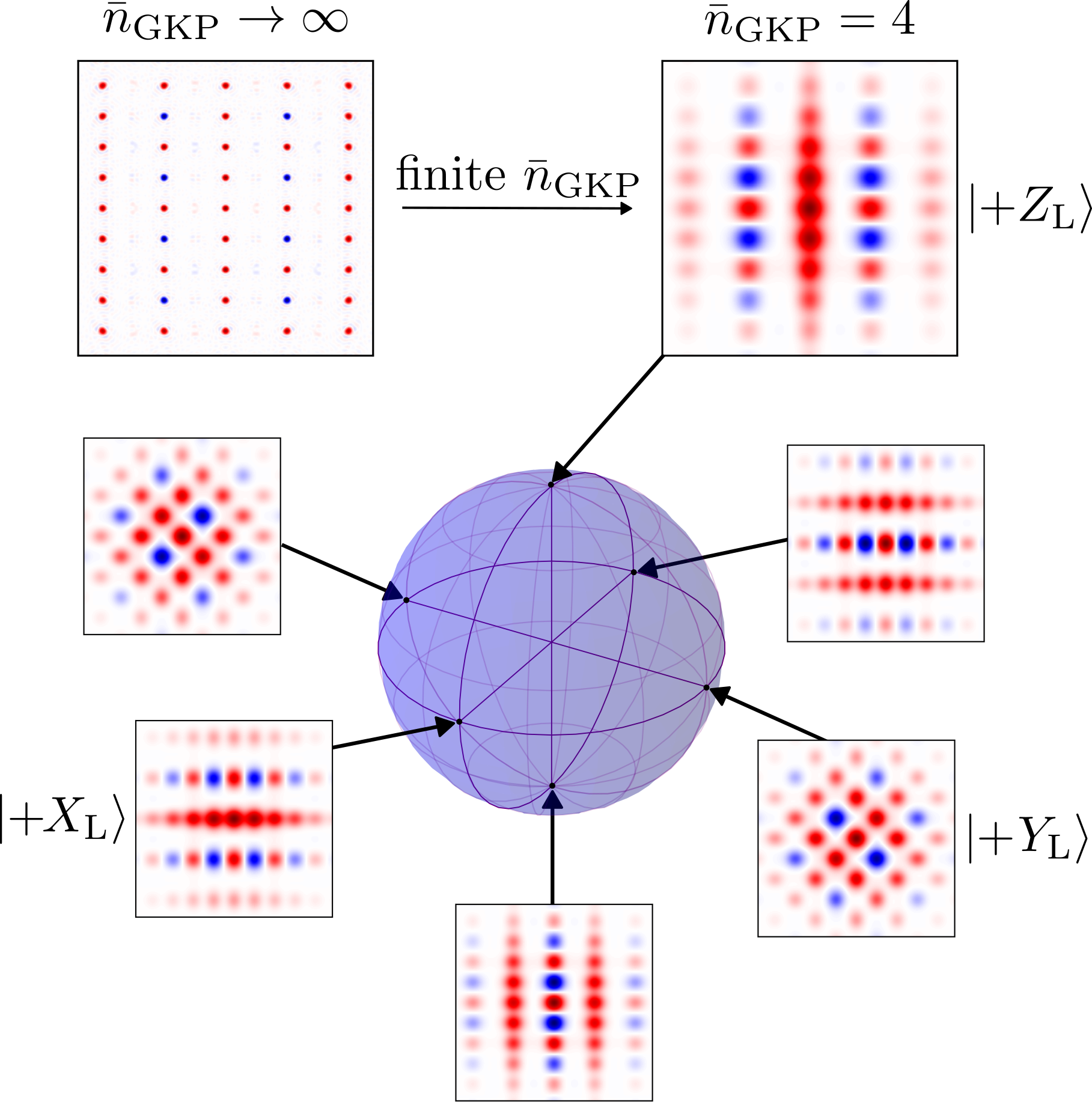}
    \caption{\label{fig:bloch_sphere}     
    \textbf{GKP code states.}
    Pauli eigenstates of a finite-energy GKP code with mean photon number $\bar{n}_\text{GKP} = 4$.
    Also shown is the infinite-energy code state $\ket{+Z_{\rm L}}$.}
\end{figure}

\begin{figure*}[ht]
    \hfill\includegraphics[]{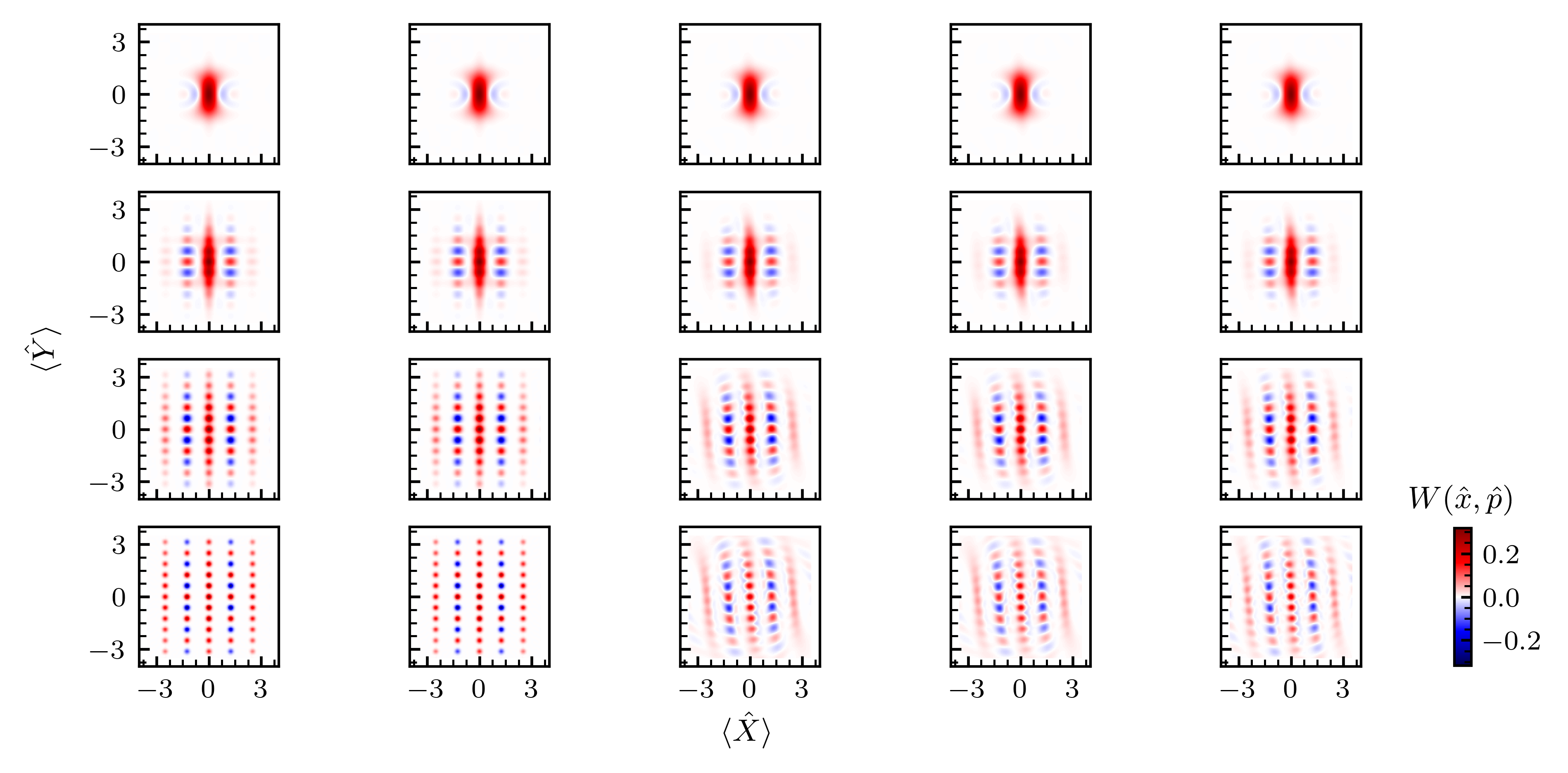}
    \put(-442,242){Initial microwave state}
    \put(-409,224){$\ket{+Z_\mathrm{L}}$}
    \put(-336,242){Optical state recovered at $T_\text{max}$ under different evolution models}
    \put(-329,224){$\ham\eff^{\Pproj,(2)}$}
    \put(-247,224){$\ham\eff^{\Pproj}$}
    \put(-168,224){$\ham\eff$}
    \put(-85,224){$\ham$}
    \put(-500,199){$\Delta_\text{env}= 0.7$}
    \put(-507,188){($\bar{n}_\text{GKP}= 0.52$)}
    \put(-500,150){$\Delta_\text{env}= 0.4$}
    \put(-507,139){($\bar{n}_\text{GKP} = 2.64$)}
    \put(-500,101){$\Delta_\text{env}= 0.28$}
    \put(-505,90){($\bar{n}_\text{GKP} = 5.79$)}
    \put(-500,52){$\Delta_\text{env}= 0.2$}
    \put(-503,41){($\bar{n}_\text{GKP} = 12$)}
    \caption{
    \label{fig:Wigner_gkp_5x4_grid} 
    \textbf{GKP state transduction.}
    Maximum-fidelity transduced states for an input microwave GKP state $\ket{+Z_\mathrm{L}}$.
    The Wigner function for the initial state is shown in the first column, and subsequent columns display the transduced state obtained by evolving under the four models: beam-splitter, ground-state nonlinearities, full nonlinearities, and exact.
    Each row displays an input state with different mean photon number $\bar n_{\rm GKP}$.
    }
\end{figure*}

\begin{figure}
    \includegraphics[]{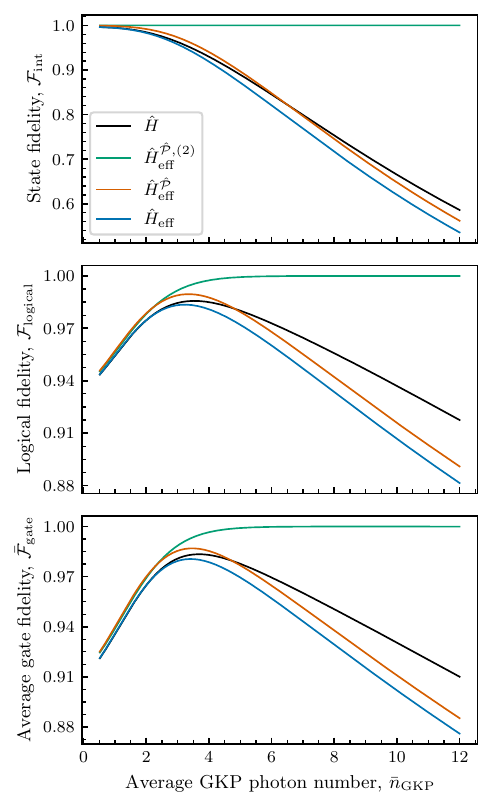}
    \put(-195,369){(a)}
    \put(-195,249){(b)}
    \put(-195,128){(c)}
    \subfloat{\label{fig:gkp_state}}%
    \subfloat{\label{fig:gkp_log}}%
    \subfloat{\label{fig:gkp_gate}}
    \caption{
    \label{fig:optimised_fidelity} 
    \textbf{GKP transduction fidelity.}
    (a) State fidelity, and (b) logical fidelity of a transduced microwave GKP state, as a function of its mean photon number $\bar n_{\rm GKP}$.
    (c) Average gate fidelity, also as a function of $\bar n_{\rm GKP}$.
    Coloured curves show the evolution under the four models: exact (black), beam-splitter (green), ground-state nonlinearities (orange), and full nonlinearities (blue).
    }
    \label{fig:fid_gkp}
\end{figure}

If we consider an input microwave state $\ket{0, 0, \phi}$ evolving under a unitary $\hat U(t)$ for a time $t$, then
\begin{equation}
    \label{eqn:Om-out}
    \langle \hat{O}_\text{m} \rangle_{\rm out} (t)
    = 
    \Tr[\hat\rho_\text{opt}(t)\hat{O}_\text{m}]
    ,
\end{equation}
where $O \in \{X, Y, Z\}$ labels the GKP measurement operators in the full Hilbert space $\mathcal H$, and $\hat\rho_\text{opt}(t)$ is the optical state as defined in~\cref{eqn:opt_trace}.
The logical expectation values of the target optical state $\ket{\phi}:=\ket{\phi}_\text{opt}$ are
\begin{equation}
    \label{eqn:Om-targ}
    \langle \hat{O}_\text{m} \rangle_{\phi}
    = 
    \braket{\phi|
    \hat{O}_\text{m}
    |\phi}
    .
\end{equation}
This allows us to compute the amount of logical information recovered when transducing a logical GKP state.
The logical fidelity is given by
\begin{equation}
    \label{eqn:Flogical}
    \mathcal{F}_\text{logical} (t)
    = 
    \Tr{
    \left[ \hat {\mathcal D}_{\phi} \hat {\mathcal D}_{\rm out} (t) \right]
    }
    ,
\end{equation}
where $\hat{\mathcal D}_{\rm out}(t)$ and $\hat{\mathcal D}_{\phi}$ are obtained by substituting~\cref{eqn:Om-out,eqn:Om-targ} into~\cref{eqn:D}.
An additional metric we can construct from~\cref{eqn:Flogical} is the \textit{average gate fidelity}.
This is obtained by averaging over the six Pauli eigenstates of the GKP code~\cite{bowdreyFidelitySingleQubit2002}:
\begin{equation}\label{eqn:Fgate}
    \bar{\mathcal{F}}_\text{gate} (t) 
    = 
    \frac{1}{6} \sum_{i} 
    \braket{i_{\rm L}|
    \hat{\mathcal D}_{{\rm out},i}(t) 
    |i_{\rm L}}
    ,
\end{equation}
where $i \in \{\pm X_\text{L}, \pm Y_\text{L}, \pm Z_\text{L}\}$ labels the Pauli eigenstates of the GKP code; see~\cref{fig:bloch_sphere}.

We compute both logical and gate fidelities to assess how nonlinearities will disproportionately impact transduction of higher photon number GKP states.
We start with the fidelity of transduction for an input microwave state $\ket{0, 0, +Z_{\rm L}}$.
In~\cref{fig:Wigner_gkp_5x4_grid} we plot the transduced state at the time $T_{\rm max}$ that maximises the state fidelity.
We repeat the process for different mean photon numbers $\bar n_{\rm GKP}$, and for each of the four evolution models.
In~\cref{fig:fid_gkp} we plot the state and logical fidelities for the same input state $\ket{0, 0, +Z_{\rm L}}$ as a function of the mean photon number $\bar n_{\rm GKP}$. 
We also plot the average gate fidelity.
As in the coherent-state case, we optimise over a phase-space rotation to remove the global phase and extract the maximum possible fidelity.

Consider the first row in~\cref{fig:Wigner_gkp_5x4_grid}, which describes an input GKP state with a low mean photon number.
In this case, the logical state $\ket{+Z_\mathrm{L}}$ approaches a vacuum state.
The quality of transduction as measured by the state fidelity shown in~\cref{fig:gkp_state} approaches 1.
On the other hand, the logical fidelity shown in~\cref{fig:gkp_log} decreases rapidly in this region, reflecting the fact that this regime is poor for transmitting encoded information.

As we have already established, higher mean photon input states are more susceptible to nonlinear effects. 
This is reflected in the third and fourth rows of~\cref{fig:Wigner_gkp_5x4_grid}.
For these input states the models containing nonlinearities (third, fourth and fifth columns) produce Kerr-like distortions to the transduced GKP state.
These distortions get more severe further from the phase space origin.
This indicates a reduction in the quality of transduction with increasing photon number.
This degradation is clear from both the state and logical fidelities plotted in~\cref{fig:gkp_state,fig:gkp_log}.

In~\cref{fig:gkp_state} we plot the maximum state fidelity as a function of $\bar{n}_\text{GKP}$.
The beam-splitter model (green) recovers the input perfectly regardless of the mean photon number.
This is expected, as it contains no nonlinearities.
The models that do (orange/blue/black) agree at low photon number but decrease at high photon number as the effects of Kerr nonlinearities set in.
By chance, the ground-space nonlinear model (orange) tracks more closely to the exact model (black) than the full nonlinear model (blue).

In~\cref{fig:gkp_log} we plot the maximum logical fidelity as a function of $\bar{n}_\text{GKP}$.
Since the logical fidelity quantifies the logical information of a state, rather than how well we can recover a state from an initial input, it decreases for low $\bar{n}_\text{GKP}$.
In this regime, the GKP encoding offers little benefit.
For increasing photon number the logical fidelity for the beam-splitter model (green) approaches 1.
The remaining models that contain nonlinear effects (orange/blue/black) decrease as Kerr distortions corrupt the encoded information.
This highlights an important result: having high photon number GKP states is not necessarily better.
Too low a photon number and it is a poor encoding; too high a photon number and it is too exposed to parasitic effects.
For optimal transduction of GKP states one must strike a balance between the two competing effects.
In this case the optimal GKP state has $\bar n_{\rm GKP} \approx 4$, but in practice the precise value will depend on the size of the nonlinear terms.

Going back to~\cref{eqn:Hdiag1}, we see this effect is caused by the negative sign on the nonlinear Kerr terms, opposite to the sign of the detunings which govern the rate and direction of the GKP states rotating in phase space. 
As such, states that extend further from the origin in phase-space are more corrupted by the Kerr terms slowing the rate of rotation around the point of origin. 
This produces a shearing effect in the anti-clockwise direction that can be observed in the high mean photon number states shown in~\cref{fig:Wigner_gkp_5x4_grid}. 

Finally, in~\cref{fig:gkp_gate} we plot the average gate fidelity.
This quantity characterises the transduction channel as a whole.
We observe a similar pattern to~\cref{fig:gkp_log} where the average gate fidelity suffers for both low and high mean photon numbers.
Again, the optimal code size is roughly $\bar n_{\rm GKP} \approx 4$.
This confirms that the parasitic nonlinearities, not merely the choice of GKP state, limit the quality of transduction.

\section{Conclusions}\label{sec:future}

The purpose of this work was to understand the key parasitic effects that are likely to impact rare-earth ion transduction in the near future, and quantify these effects for key states of interest. 

First, we studied extracavity transduction in presence of a competing two-mode squeezing process. 
We considered different initially-prepared input states: number states and coherent states as standard cases, and GKP states representing likely future encodings. 
The metric for assessing successful transduction was an infidelity for how much the output optical state drifts away from the target state. 
We found both number states and GKP states became more vulnerable to this competing quadratic effect as the size of the prepared state increased in mean photon number, whereas the coherent state was unaffected. 
This highlights an additional important concern to the performance of transducers: the device performance is state-dependent.

Then, we studied intracavity tranduction in the presence of nonlinearities that emerge when the ion-cavity coupling rates are enhanced. 
We again found strong state-dependence, and showed that coherent states, although robust against two-mode squeezing, suffered with increasing mean-photon number in the presence of nonlinear effects. 

Interestingly, the effective rates calculated in~\cref{tab:TofValues} suggest previously proposed devices are susceptible to nonlinear effects. 
In Ref.~\cite{fernandez-gonzalvoCavityenhancedRamanHeterodyne2019}, the microwave driving field corresponds to a disproportionally large microwave Kerr effect. 
This dominates the transduction rate. 
On the other hand, Ref.~\cite{rochmanMicrowavetoopticalTransductionErbium2023} achieves a device efficiency of the order $\eta \approx 10^{-7}$ with an enhanced optical ion-cavity coupling rate. 
However, the optical Kerr effect becomes comparable to the transduction rate for mean photon numbers $\bar n \approx 8$. 
Previous designs, although having not yet reached viable device efficiencies, have entered physical regimes where the nonlinear effects are non-negligible.

We concluded this study of the nonlinear effects by performing the same analysis for the case of GKP states and showed the initially-prepared GKP state undergoes shearing that increases with photon number which we attribute to a Kerr effect. This suggests that high mean-photon GKP states, although attractive for their error-correction properties, are susceptible to nonlinearities which tarnish their quality. 

This highlights an important compromise in the size of the GKP states: too low of a photon number and the state is a poor encoding, whereas too high of a photon number and the state becomes vulnerable to nonlinear effects that reduce the logical fidelity. 
Quantum computing with GKP states is expected to require a large number of photons to reduce errors below a fault tolerant threshold. 
We showed that if the GKP states are prepared through transduction then nonlinear effects are an important part of the error budget, which may make it more challenging to operate below threshold.

In summary, we developed a tool for systematically evaluating previously unaccounted for physical effects that will become relevant for high-efficiency atom-based transducers. Our tool uncovered a strong state-dependence of the transduction performance which is essential to understand as these devices become more sophisticated in their ability to convert exotic quantum states between the microwave and optical domains. For a more complete analysis, our future work aims to explore the manifestation of these additional processes as we include inhomogeneous effects.

\begin{acknowledgments}
    We would like to thank Jevon Longdell and Jiahui Li for insightful discussions.
    
    We acknowledge support from the Australian Research Council via the Centre of Excellence in Engineered Quantum Systems (project number CE170100009), the Centre of Excellence for Quantum Computer Performance and Integration (project number CE260100009) and Discovery Early Career Researcher Award (DE220101272). 
    
    This material is based upon work supported by the US Army Research Office (W911NF-23-10092), and the Air Force Office of Scientific Research (FA9550-21-1-0055). 
    Any opinions, findings, and conclusions or recommendations expressed in this material are those of the authors and do not necessarily reflect the views of the United States Army or Air Force. 
    J. G. Bartholomew and A. C. Doherty also acknowledge support from a Google Academic Research Award.
    
    J. C. Bainbridge and G. Tyagi are supported by an Australian Government Research Training Program (RTP) Scholarship. J. C. Bainbridge and G. Tyagi have been supported by the Sydney Quantum Academy. 
    
    We acknowledge the traditional owners of the land on which this work was undertaken. At Macquarie University, the Wallumattagal Clan of the Dharug Nation.
    At the University of Sydney, the Gadigal people of the Eora Nation.
\end{acknowledgments}

\onecolumngrid

\appendix



\section{Model Hamiltonians}\label{app-sec:frame-transformations}

In~\cref{subsec:atomic-transducer-hamiltonian} we discuss a series of approximate Hamiltonians for the transduction device.
In this section, we describe the frame transformations and approximations that are used to obtain these Hamiltonians.
Our starting point is the complete system in the lab frame, including all coupling terms:
\begin{equation}
    \label{app-eqn:Hlab}
    \ham_\mathrm{full} / \hbar 
    =
    \omega_a \adag \aop + \omega_b \bdag \bop 
    + 
    \omsiglev_1 \sig_{11} + \omsiglev_2 \sig_{22}
    + 
    \left[ 
        \big( g_a \sig_{20} + g_c \sig_{21} + \amplas e^{i \omega_\mathrm{L} t} \big) \big( \aop + \aop \dg \big)
        + g_b \sig_{10} \big( \bop + \bop \dg \big)
        + \hc 
    \right]
    .
\end{equation}
Here, $\aop$ and $\bop$ are the annihilation operators for the optical and microwave cavity modes (respectively), and $\sig_{jk} = \ket j \! \bra k$ is the atomic operator.
These operators satisfy the commutation relations
\begin{align}
    &[\aop, \aop\dg] = [\bop, \bop\dg] = 1,
    \\
    &[\sig_{ij}, \sig_{kl}] = \delta_{jk}\sig_{il} - \delta_{li}\sig_{kj}
    ,
\end{align} 
where $\delta_{ij}$ is the Kronecker delta.
\Cref{app-eqn:Hlab} has the following parameters: $\omega_{a,b}$ are the frequencies of the two modes, $\omsiglev_{1,2}$ are the transition frequencies of the first and second excited states of the atom relative to the ground state, $g_{a,b,c}$ are the transition rates between the three atomic states, and $\amplas$ and $\omega_L$ are the strength and frequency of the external laser drive coupled to the optical mode.

We make a rotating-wave approximation and discard fast-rotating terms that are proportional to $g_{a,b,c}$ and $\amplas$:
\begin{equation}
    \label{app-eqn:Hrwa}
    \ham_\mathrm{rw} / \hbar 
    =
    \omega_a \adag \aop 
    + \omega_b \bdag \bop 
    + \omsiglev_1 \sig_{11} + \omsiglev_2 \sig_{22}
    + \left( g_a \sig_{20} \aop 
    + g_b \sig_{10} \bop 
    + g_c \sig_{21} \aop
    + \amplas e^{i \omega_\mathrm{L} t} \aop 
    + \hc \right)
    .
\end{equation}
This is the Hamiltonian in~\cref{eqn:Hskel} and~\cref{eqn:H} from which the remainder of the paper follows.

\subsection{Frame transformations}\label{app-subsec:framechanges}

We next move into a frame more appropriate for the perturbative analysis in~\cref{sec:SW}.
There are two issues with~\cref{app-eqn:Hrwa} due to the optical drive term proportional to $\amplas$.
First, the drive term is time-dependent, making a perturbative treatment more tedious.
Second, the drive term is proportional to the identity in the atomic basis, so it is not an off-diagonal term that can be absorbed into a perturbative correction.
Below we describe a combination of rotating frame and displaced frame transformations that solves both issues.

\subsubsection{Removing time-dependence of the optical drive}\label{app-subsec:rotating-frame}

First, we remove the time-dependence from the drive term via a unitary transformation described by the operator
\begin{equation}
    \U = \exp{\left[ i \omega_\mathrm{L} (\adag \aop + \sig_{22}) t \right]}
    .
\end{equation}
In the rotating frame defined by this unitary, the following operators acquire time-dependent phases:
\begin{align}
    \label{app-eqn:arot}
    \hat U \aop \hat U\dg 
    &= 
    e^{-i \omega_\mathrm{L} t} \aop 
    ,
    \\ 
    \label{app-eqn:sigrot}
    \hat U \sig_{2k} \hat U\dg 
    &= 
    e^{i \omega_\mathrm{L} t} \sig_{2k} 
    ,
\end{align}
for $k \neq 2$. 
The Hamiltonian in the rotating frame is given by $\ham\rot = \U\ham_\mathrm{rw}\U^\dagger -i\hbar\U\dot{\U}^\dagger$.
We obtain
\begin{equation}
    \label{app-eqn:Hrot}
    \ham \rot / \hbar 
    =
    (\omega_a - \omega_\mathrm{L}) \adag \aop 
    + \omega_b \bdag \bop
    + \omsiglev_1 \sig_{11} 
    + \left( \omsiglev_2 - \omega_\mathrm{L} \right) \sig_{22} 
    + \left(
        g_a \sig_{20}\aop 
        + g_b \sig_{10} \bop 
        + g_c \sig_{21}\aop + \amplas\aop
    + \hc 
    \right)
    ,
\end{equation}
which is time-independent, as desired.

\subsubsection{Moving optical drive to the atomic system}\label{app-subsec:displaced-frame}

Next, we move into a displaced frame to move the contribution of the drive from the optical cavity mode to the atomic system.
This is achieved via the optical displacement operator
\begin{equation}
    \hat D_a (\alpha) = \exp{\left( \alpha \adag - \alpha^* \aop \right)}
    .
\end{equation}
In the displaced frame, the optical mode acquires a complex shift:
\begin{equation}\label{app-eqn:D}
    \hat D_a \dg (\alpha) \aop \hat D_a (\alpha)  
    = 
    \aop + \alpha
    .
\end{equation}
Choosing $\alpha = -\amplas/(\omega_a - \omega_\mathrm{L})$ and applying the displacment transformation to $\ham \rot$ gives
\begin{equation}
    \label{app-eqn:H}
    \ham/ \hbar 
    =
    \Delta \adag \aop 
    + \omega_b \bdag \bop
    + (\omega_b + \Delta_b) \sig_{11} 
    + (\Delta + \Delta_a) \sig_{22}
    + \left[
        g_a \sig_{20}(\aop+\alpha) 
        + g_b \sig_{10} \bop 
        + g_c \sig_{21}(\aop+\alpha) + \hc 
    \right]
    ,
\end{equation} 
from which we identify the terms in~\cref{eqn:Hstart}.
We have introduced the frequency detunings
\begin{align}
    &\Delta = \omega_a - \omega_\mathrm{L}
    ,
    \\
    &\Delta_a = \omsiglev_2 - \omega_a
    ,
    \\
    &\Delta_b = \omsiglev_1 - \omega_b
    .
\end{align}
For this choice of $\alpha$, the original drive term exactly cancels, and its effect is moved onto atomic transitions.

\subsection{Rotating-wave approximation to discard squeezing}
\label{sec:app_rwa_transduction}

In~\cref{sec:intracavregime} we make use of an additional rotating-wave approximation to discard the two-mode squeezing effects.
If we set the resonance condition for transduction, $\Delta = \omega_b$, then~\cref{app-eqn:H} becomes
\begin{equation}
    \ham/ \hbar 
    =
    \omega_b \adag \aop 
    + \omega_b \bdag \bop
    + (\omega_b + \Delta_b) \sig_{11} 
    + (\omega_b + \Delta_a) \sig_{22}
    + \left[
        g_a \sig_{20}(\aop+\alpha) 
        + g_b \sig_{10} \bop 
        + g_c \sig_{21}(\aop+\alpha) + \hc 
    \right]
    .
\end{equation} 
We may move into a rotating frame defined by the operator
\begin{equation}
    \U = \exp{\left[ i \omega_b (\adag \aop + \bdag \bop + \sig_{11} + \sig_{22}) t \right]}
    .
\end{equation}
In this rotating frame, the following operators acquire time-dependent phases:
\begin{align}
    \hat U \aop \hat U\dg 
    &= 
    e^{-i \omega_b t} \aop 
    ,
    \\ 
    \hat U \bop \hat U\dg 
    &= 
    e^{-i \omega_b t} \bop 
    ,
    \\ 
    \hat U \sig_{10} \hat U\dg 
    &= 
    e^{i \omega_b t} \sig_{10} 
    ,
    \\ 
    \hat U \sig_{20} \hat U\dg 
    &= 
    e^{i \omega_b t} \sig_{20} 
    ,
    \\ 
    \hat U \sig_{21} \hat U\dg 
    &= 
    \sig_{21} 
    .
\end{align}
Discarding any fast-rotating terms we obtain the following Hamiltonian:
\begin{equation}
    \ham/ \hbar 
    \approx
    \Delta_b \sig_{11} 
    + \Delta_a \sig_{22}
    + \left[
        g_a \sig_{20} \aop
        + g_b \sig_{10} \bop 
        + \alpha g_c \sig_{21} + \hc 
    \right]
    .
\end{equation} 
This is the Hamiltonian expressed by the adjusted terms in~\cref{eqn:Hrwa-again}.

\section{Solving for the Schrieffer-Wolff generator}\label{sec:app_SW_method}
In~\cref{subsubsec:iterative_S}, we outlined our systematic and automatable method for solving the generator $\sop$ to block-diagonalise the two Hamiltonians in~\cref{eqn:H_full_bp,eqn:Hrwa_again1}. This method relied on identifying the block-off-diagonal terms in the expansion of~\cref{eqn:H_transform}, which allowed us to construct a series of conditions to solve for $\sop$ up to a desired order such that block-off-diagonal terms were forced to vanish, leaving behind an effective Hamiltonian that is block-diagonal. In this section, we walk through how the block-off-diagonal conditions were used to develop a series of equations for solving for the constituents of $\sop$. We walk through three examples of increasing difficulty to showcase our systematic approach.

The consistency conditions follow from the vanishing of the block-off-diagonal terms in column~3 of~\cref{tab:SW_conditions}.
Some conditions are trivial, such as the requirement that $[\ham_0, \sop^{\lambda_{c}}] = 0$. This has the solution $\sop^{\lambda_{c}} = 0$ which can in turn be used to simplify higher-order expressions as shown in~\cref{tab:SW_conditions,tab:SW_Heff_terms}. The surviving terms in column~3 of~\cref{tab:SW_conditions} must be solved using the explicit forms of the Hamiltonian operators, whether that is for the case where we consider two-mode squeezing in~\cref{eqn:H_full_bp} or when we suppress this effect in~\cref{eqn:Hrwa_again1}. In general, to solve for the operator $\sop^{{\lambda_{a}}^i{\lambda_{b}}^j{\lambda_{c}}^k}$ we apply the projectors $\Pproj$ and $\Qproj$ to the conditions in column 3 of~\cref{tab:SW_conditions}. For example, at order ${\lambda_{b}}$ we have
\begin{equation}
    \Pproj\left([\ham_0, \sop^{\lambda_{b}}] +\ham^{(b)}\right)\Qproj = 0
    .
\end{equation}
From this, we form the two conditions (one for each of the atomic excited states)
\begin{align}
    \ket{0}\underbrace{\bra{0}\left([\ham_0, \sop^{\lambda_{b}}] +\ham^{(b)}\right)\ket{1}}_\text{matrix element 1}\bra{1} =&~ 0,\\
    \ket{0}\underbrace{\bra{0}\left([\ham_0, \sop^{\lambda_{b}}] +\ham^{(b)}\right)\ket{2}}_\text{matrix element 2}\bra{2} =&~ 0
    .
\end{align}
Setting the matrix elements to 0, we obtain a set of linear coupled equations which can be solved to identify the coefficients $c_{pqrs}$ and $d_{pqrs}$ introduced in \cref{eqn:SW_ansatz}.
In the following, we present three examples of this procedure of increasing complexity applied to~\cref{eqn:H_full_bp}.

\subsection{\texorpdfstring{Example 1: identifying $\sop^{\lambda_{a}}$}{Example 1: identifying S lambda_a}}
To solve for $\sop^{\lambda_{a}}$, we consult~\cref{tab:SW_conditions,tab:SW_Heff_terms} to identify the terms in $ e^{-\sop}\ham e^{\sop}$ that are linear in the smallness parameter ${\lambda_{a}}$. As we have seen, there can be both block-diagonal and block-off-diagonal contributions. For this case we find only one of these is non-trivial:
\begin{align}
\text{block-diagonal} :&~ 0,\label{eqn:SWeqn2Unc_3pert}\\
\text{block-off-diagonal} :&~ \ham^{(a)} + \left[\hbare, \sop^{{\lambda_{a}}}\right] = 0\label{eqn:SWeqn2Coup_3pert}
.
\end{align}
The fact that the uncoupled term vanishes indicates that, at this order, there is no correction to the effective Hamiltonian. The requirement for the block-off-diagonal terms to vanish is imposed by requiring
\begin{align}
    \bra{0}\left(\ham^{(a)} + \left[\hbare, \sop^{{\lambda_{a}}}\right]\right)\ket{1} =&~ 0,\\
    \bra{0}\left(\ham^{(a)} + \left[\hbare, \sop^{{\lambda_{a}}}\right]\right)\ket{2} =&~ 0
    .
\end{align}
We then substitute the specific forms of \cref{eqn:H0,eqn:Hnu,eqn:SW_ansatz} into these conditions.
Our ansatz for $\sop^{{\lambda_{a}}}$ in~\cref{eqn:SW_ansatz} ensures that this generates a closed set of coupled linear equations. In this case, the only non-vanishing equations form the pair of systems
\begin{align}
    \begin{bmatrix}
            \Delta_{b}-\omega_b&0\\
            0&-\Delta-\Delta_{a}
    \end{bmatrix}\begin{bmatrix}
            c_{0000}\\
            d_{0000}
    \end{bmatrix} + \begin{bmatrix}
            0\\
            \alpha g_a
    \end{bmatrix} =&~\begin{bmatrix}
            0\\
            0
    \end{bmatrix},\\
    \begin{bmatrix}
            \Delta-\Delta_{b}-\omega_b&0\\
            0&-\Delta_{a}
    \end{bmatrix}\begin{bmatrix}
            c_{1000}\\
            d_{1000}
    \end{bmatrix} + \begin{bmatrix}
            0\\
            g_a
    \end{bmatrix} =&~\begin{bmatrix}
            0\\
            0
    \end{bmatrix}
    ,
\end{align}
which have solutions ($c_{0000}, d_{0000}) = (0, \alpha g_a/(\Delta+\Delta_{a}))$ and $(c_{1000}, d_{1000}) = (0, g_a/\Delta_{a})$. Substituting back into \cref{eqn:SW_ansatz} we have found
\begin{equation}
    \sop^{\lambda_{a}} =\frac{g_a}{\Delta_{a}}(\adag\sig_{02} - \aop\sig_{20}) + \frac{\alpha g_a}{\Delta+\Delta_{a}}(\sig_{02}-\sig_{20})
    ,
\end{equation}
which matches with the solution in~\cref{tab:SWsols}.

\subsection{\texorpdfstring{Example 2: identifying $\sop^{\lambda_{b}}$}{Example 2: identifying S lambda_b}}
\label{subsubsec:example1}
We next solve for $\sop^{\lambda_{b}}$. From~\cref{tab:SW_conditions,tab:SW_Heff_terms}, we identify the terms in $ e^{-\sop}\ham e^{\sop}$ that are linear in ${\lambda_{b}}$ 
\begin{align}
\text{block-diagonal}:&~ 0,\label{eqn:SWeqn1Unc_3pert}\\
\text{block-off-diagonal}:&~ \ham^{(b)} + \left[\hbare, \sop^{{\lambda_{b}}}\right] = 0\label{eqn:SWeqn1Coup_3pert}
.
\end{align}
Again,  only the block-off-diagonal terms are non-vanishing. Enforcing the vanishing matrix elements, 
we reach the single system
\begin{align}
    \bdag : \begin{bmatrix}
            -\Delta_{b}&0\\
            0&-\Delta-\Delta_{a}+\omega_b
    \end{bmatrix}\begin{bmatrix}
            c_{0010}\\
            d_{0010}
    \end{bmatrix} + \begin{bmatrix}
            g_b\\
            0
    \end{bmatrix} =&~\begin{bmatrix}
            0\\
            0
    \end{bmatrix}
    .
\end{align}
which has the solution $( c_{0010}, d_{0010}) = (g_b/\Delta_{b}, 0)$. Therefore we have identified the solution 
\begin{equation}
    \sop^{\lambda_{b}} = \frac{g_b}{\Delta_{b}}(\bdag\sig_{01} - \bop\sig_{10})
    ,\label{eqn:Sxi_sol}
\end{equation}
which matches with the solution in~\cref{tab:SWsols}.

\subsection{\texorpdfstring{Example 3: identifying $\sop^{{\lambda_{b}}^2}$}{Example 3: identifying S lambda_b squared}}
For the final example we find $\sop^{{\lambda_{b}}^2}$. Consulting with~\cref{tab:SW_conditions,tab:SW_Heff_terms}, we take terms of order ${\lambda_{b}}^2$ in the expansion of $e^{-\sop}\ham e^{\sop}$:
\begin{align}
    \text{block-diagonal}:&~ \frac{1}{2}[[\hbare, \sop^{\lambda_{b}}], \sop^{\lambda_{b}}] + [\ham^{(b)}, \sop^{\lambda_{b}}] \nonumber\\
    =&~ \frac{1}{2}[\ham^{(b)}, \sop^{\lambda_{b}}] 
    \nonumber\\
    =&~ \frac{g_b^2}{\Delta_{b}}\left((\bdag\bop+1)\sig_{11} -\bdag\bop\sig_{00} \right),\label{eqn:SWeqn3Unc_3pert}\\
    \text{block-off-diagonal}:&~ [\hbare, \sop^{{\lambda_{b}}^2}] = 0\label{eqn:SWeqn3Coup_3pert}
    ,
\end{align}
where we used the condition $[\hbare, \sop^{\lambda_{b}}] = -\ham^{(b)}$ from~\cref{eqn:SWeqn1Coup_3pert} to simplify~\cref{eqn:SWeqn3Unc_3pert}. We find the trivial solution $\sop^{{\lambda_{b}}^2} = 0$, however we have identified the first contribution to the corrected Hamiltonian which are microwave-induced shifts to the atomic frequencies. 

\section{Higher-order Schrieffer-Wolff terms}\label{app:SW_full}
In~\cref{tab:SW_conditions,tab:SW_Heff_terms,tab:SWsols} of the main paper, we identified the conditions for finding the generator $\sop$, the corresponding block-diagonal terms, and the solution of $\sop$ each to second-order in the perturbation. However, to reveal the beam-splitter and two-mode squeezing terms in~\cref{eqn:Heff} (starting Hamiltonian is~\cref{eqn:H_full_bp}), we required third-order block-diagonal corrections. Furthermore, to reveal the Kerr nonlinearities in~\cref{eqn:Hdiag1} (starting Hamiltonian is~\cref{eqn:Hrwa_again1}), we required third-order block-off-diagonal conditions, the corresponding third-order solution to $\sop$, and the fourth-order block diagonal corrections. 

In this section, we tabulate the third-order block-off-diagonal conditions in~\cref{tab:SW_conditions_ho}, the third-order block-diagonal conditions in~\cref{tab:SW_Heff_terms_ho}, and the third-order solution to $\sop$ in~\cref{tab:SWsols_high}. Further below, we write down the required fourth-order corrections to find the nonlinear terms in~\cref{eqn:Hdiag1}. 

In summary, we found~\cref{eqn:Heff} by using the solution of $\sop$ in~\cref{tab:SWsols} to extract the block-diagonal terms in~\cref{tab:SW_Heff_terms,tab:SW_Heff_terms_ho}. Next, we found~\cref{eqn:Hdiag1} by using the solution of $\sop$ in~\cref{tab:SWsols,tab:SWsols_high} to extract the block-diagonal terms in~\cref{tab:SW_Heff_terms}, as well as from the written fourth-order block-diagonal terms below. Note, none of the terms in~\cref{eqn:Hdiag1} are extracted from~\cref{tab:SW_Heff_terms_ho} since its corresponding $\sop$ generator is 0 at second-order (see~\cref{tab:SWsols}), which trivially gives 0 block-diagonal contribution in~\cref{tab:SW_Heff_terms_ho}. 

\begin{table*}[ht]
\caption{\label{tab:SW_conditions_ho}
    \textbf{Third-order block-off-diagonal terms in~\cref{eq:heffbch}.}
    Consistency conditions are required to satisfy~\cref{eqn:decouple}.}
     
     ~ \\
     
    $\begin{tblr}{c|X[1.2,c,m]|X[1.2,c,m]|c}
        \hline
        \text{Order} & \text{Block-off-diagonal term} & \text{Consistency condition} & \text{Label} \\
        \hline
        \lambda_a^3 & [\hbare,\sop^{{\lambda_a}^3}]+\frac{1}{2}[[\ham^{(a)},\sop^{\lambda_a}],\sop^{\lambda_a}] + \frac{1}{6}[[[\hbare,\sop^{\lambda_a}],\sop^{\lambda_a}],\sop^{\lambda_a}] & [\hbare, \sop^{{\lambda_a}^3}] + \tfrac13[[\ham^{(a)},\sop^{\lambda_a}],\sop^{\lambda_a}] = 0 ~[\text{using}~\condref1]
        & \condtag{10} \\
        \hline[dotted]
        \lambda_b^3 & [\hbare,\sop^{{\lambda_b}^3}]+\frac{1}{2}[[\ham^{(b)},\sop^{\lambda_b}],\sop^{\lambda_b}] + \frac{1}{6}[[[\hbare,\sop^{\lambda_b}],\sop^{\lambda_b}],\sop^{\lambda_b}] & [\hbare, \sop^{{\lambda_b}^3}] + \tfrac13[[\ham^{(b)},\sop^{\lambda_b}],\sop^{\lambda_b}] = 0~[\text{using}~\condref2] & \condtag{11} \\
        \hline[dotted]
        \lambda_c^3 & [\hbare, \sop^{{\lambda_c}^3}] + [\ham^{(c)},\sop^{{\lambda_c}^2}] + \frac{1}{6}[[[\hbare,\sop^{\lambda_c}],\sop^{\lambda_c}],\sop^{\lambda_c}] 
        & \sop^{{\lambda_c}^3} = 0~[\text{using}~\condref3~\text{and}~\condref6] & \condtag{12} \\
        \hline
        \lambda_a^2\lambda_b & \frac{1}{6}[[[\hbare,\sop^{\lambda_a}],\sop^{\lambda_a}],\sop^{\lambda_b}] + \frac{1}{6}[[[\hbare,\sop^{\lambda_a}],\sop^{\lambda_b}],\sop^{\lambda_a}] + \frac{1}{6}[[[\hbare,\sop^{\lambda_b}],\sop^{\lambda_a}],\sop^{\lambda_a}] \newline +\frac{1}{2}[[\ham^{(a)},\sop^{\lambda_b}],\sop^{\lambda_a}] + \frac{1}{2}[[\ham^{(a)},\sop^{\lambda_a}],\sop^{\lambda_b}] + \frac{1}{2}[[\ham^{(b)},\sop^{\lambda_a}],\sop^{\lambda_a}] + [\hbare,\sop^{{\lambda_a}^2\lambda_b}] & 
        [\hbare,\sop^{{\lambda_a}^2\lambda_b}] + \tfrac13[[\ham^{(b)},\sop^{\lambda_a}],\sop^{\lambda_a}] + \tfrac13[[\ham^{(a)},\sop^{\lambda_a}],\sop^{\lambda_b}] + \tfrac13[[\ham^{(a)},\sop^{\lambda_b}],\sop^{\lambda_a}] = 0~[\text{using}~\condref1~\text{and}~\condref2] & \condtag{13} \\
        \hline[dotted]
        \lambda_a\lambda_b^2 & \frac{1}{6}[[[\hbare,\sop^{\lambda_b}],\sop^{\lambda_b}],\sop^{\lambda_a}] + \frac{1}{6}[[[\hbare,\sop^{\lambda_b}],\sop^{\lambda_a}],\sop^{\lambda_b}] + \frac{1}{6}[[[\hbare,\sop^{\lambda_a}],\sop^{\lambda_b}],\sop^{\lambda_b}] \newline +\frac{1}{2}[[\ham^{(b)},\sop^{\lambda_a}],\sop^{\lambda_b}] + \frac{1}{2}[[\ham^{(b)},\sop^{\lambda_b}],\sop^{\lambda_a}] + \tfrac12[[\ham^{(a)},\sop^{\lambda_b}],\sop^{\lambda_b}] + [\hbare,\sop^{{\lambda_a\lambda_b}^2}] & 
        [\hbare,\sop^{{\lambda_a}{\lambda_b}^2}] + \tfrac13[[\ham^{(a)},\sop^{\lambda_b}],\sop^{\lambda_b}] + \tfrac13[[\ham^{(b)},\sop^{\lambda_b}],\sop^{\lambda_a}] + \tfrac13[[\ham^{(b)},\sop^{\lambda_a}],\sop^{\lambda_b}] = 0 ~[\text{using}~\condref1~\text{and}~\condref2] & \condtag{14}  \\
        \hline[dotted]
        \lambda_a^2\lambda_c & [\ham^{(c)},\sop^{{\lambda_a}^2}] + [\hbare,\sop^{{\lambda_a}^2\lambda_c}] + \tfrac12[[\ham^{(a)},\sop^{\lambda_a}],\sop^{\lambda_c}] + \tfrac12[[\ham^{(a)},\sop^{\lambda_c}],\sop^{\lambda_a}] + \tfrac16[[[\hbare, \sop^{\lambda_a}],\sop^{\lambda_a}],\sop^{\lambda_c}] + \tfrac16[[[\hbare, \sop^{\lambda_a}],\sop^{\lambda_c}],\sop^{\lambda_a}] + \tfrac16[[[\hbare, \sop^{\lambda_c}],\sop^{\lambda_a}],\sop^{\lambda_a}] 
        & \sop^{{\lambda_a}^2\lambda_c} = 0~[\text{using}~\condref3~\text{and}~\condref4]
        & \condtag{15} \\
        \hline[dotted]
        \lambda_a\lambda_c^2 &
        [\ham^{(c)}, \sop^{\lambda_a\lambda_c}] + [\hbare, \sop^{\lambda_a{\lambda_c}^2}] + \tfrac12[[\ham^{(a)},\sop^{\lambda_c}],\sop^{\lambda_c}] + \tfrac16[[[\hbare, \sop^{\lambda_a}],\sop^{\lambda_c}],\sop^{\lambda_c}] + \tfrac16[[[\hbare, \sop^{\lambda_c}],\sop^{\lambda_a}],\sop^{\lambda_c}] + \tfrac16[[[\hbare, \sop^{\lambda_c}],\sop^{\lambda_c}],\sop^{\lambda_a}]
        & [\ham^{(c)}, \sop^{\lambda_a\lambda_c}] + [\hbare, \sop^{\lambda_a{\lambda_c}^2}] = 0~[\text{using}~\condref3] & \condtag{16}
        \\ \hline[dotted]
        \lambda_b^2\lambda_c & 
        [\ham^{(c)},\sop^{{\lambda_b}^2}] + [\hbare,\sop^{{\lambda_b}^2\lambda_c}] + \tfrac12[[\ham^{(b)},\sop^{\lambda_b}],\sop^{\lambda_c}] + \tfrac12[[\ham^{(b)},\sop^{\lambda_c}],\sop^{\lambda_b}] + \tfrac16[[[\hbare, \sop^{\lambda_b}],\sop^{\lambda_b}],\sop^{\lambda_c}] + \tfrac16[[[\hbare, \sop^{\lambda_b}],\sop^{\lambda_c}],\sop^{\lambda_b}] + \tfrac16[[[\hbare, \sop^{\lambda_c}],\sop^{\lambda_b}],\sop^{\lambda_b}]
        & \sop^{{\lambda_b}^2\lambda_c} = 0~[\text{using}~\condref3~\text{and}~\condref5] & \condtag{17} 
        \\ \hline[dotted]
        \lambda_b\lambda_c^2 & 
        [\ham^{(c)}, \sop^{\lambda_b\lambda_c}] + [\hbare, \sop^{\lambda_b{\lambda_c}^2}] + \tfrac12[[\ham^{(b)},\sop^{\lambda_c}],\sop^{\lambda_c}] + \tfrac16[[[\hbare, \sop^{\lambda_b}],\sop^{\lambda_c}],\sop^{\lambda_c}] + \tfrac16[[[\hbare, \sop^{\lambda_c}],\sop^{\lambda_b}],\sop^{\lambda_c}] + \tfrac16[[[\hbare, \sop^{\lambda_c}],\sop^{\lambda_c}],\sop^{\lambda_b}]
        & [\ham^{(c)}, \sop^{\lambda_b\lambda_c}] + [\hbare, \sop^{\lambda_b{\lambda_c}^2}] = 0~[\text{using}~\condref3] & \condtag{18}
        \\
        \hline
        \lambda_a\lambda_b\lambda_c & 
        [\ham^{(c)},\sop^{\lambda_a\lambda_b}] + [\hbare, \sop^{\lambda_a\lambda_b\lambda_c}] + \tfrac12[[\ham^{(b)},\sop^{\lambda_a}],\sop^{\lambda_c}] + \tfrac12[[\ham^{(b)},\sop^{\lambda_c}],\sop^{\lambda_a}] + \tfrac12[[\ham^{(a)},\sop^{\lambda_b}],\sop^{\lambda_c}] + \tfrac12[[\ham^{(a)},\sop^{\lambda_c}],\sop^{\lambda_b}] + \tfrac16[[[\hbare, \sop^{\lambda_a}],\sop^{\lambda_b}],\sop^{\lambda_c}] + \tfrac16[[[\hbare, \sop^{\lambda_a}],\sop^{\lambda_c}],\sop^{\lambda_b}] + \tfrac16[[[\hbare, \sop^{\lambda_b}],\sop^{\lambda_a}],\sop^{\lambda_c}] + \tfrac16[[[\hbare, \sop^{\lambda_b}],\sop^{\lambda_c}],\sop^{\lambda_a}] + \tfrac16[[[\hbare, \sop^{\lambda_c}],\sop^{\lambda_a}],\sop^{\lambda_b}] + \tfrac16[[[\hbare, \sop^{\lambda_c}],\sop^{\lambda_b}],\sop^{\lambda_a}]
        & \sop^{\lambda_a\lambda_b\lambda_c} = 0~[\text{using}~\condref3~\text{and}~\condref7] & \condtag{19} \\
        \hline
    \end{tblr}$
\end{table*}

\begin{table*}[ht]
\caption{\label{tab:SW_Heff_terms_ho}
    \textbf{Third-order block-diagonal terms in~\cref{eq:heffbch}.}
    Simplified after applying consistency conditions from~\cref{tab:SW_conditions}.
    }
     ~ \\
    
    $\begin{tblr}{c|X[1.2,c,m]|c|c}
        \hline
        \text{Order} & \text{Block-diagonal term} & \text{Apply} & \text{Simplified term} \\
        \hline
        \lambda_a^3 & [\ham^{(a)},\sop^{{\lambda_a}^2}] +\tfrac12[[\hbare, \sop^{{\lambda_a}^2}],\sop^{{\lambda_a}}] + \tfrac12[[\hbare, \sop^{{\lambda_a}}],\sop^{{\lambda_a}^2}] 
        & \condref4 & 0 \\
        \hline[dotted]
        \lambda_b^3 & [\ham^{(b)},\sop^{{\lambda_b}^2}] +\tfrac12[[\hbare, \sop^{{\lambda_b}^2}],\sop^{{\lambda_b}}] + \tfrac12[[\hbare, \sop^{{\lambda_b}}],\sop^{{\lambda_b}^2}] 
        & \condref5 & 0\\
        \hline[dotted]
        \lambda_c^3 & \tfrac12[[\ham^{(c)},\sop^{{\lambda_c}}],\sop^{{\lambda_c}}] + \tfrac12[[\hbare,\sop^{{\lambda_c}^2}],\sop^{{\lambda_c}}] + \tfrac12[[\hbare,\sop^{{\lambda_c}}],\sop^{{\lambda_c}^2}] & \condref3,\condref6 & 0 \\
        \hline
        \lambda_a^2\lambda_b & [\ham^{(a)},\sop^{\lambda_a\lambda_b}] + [\ham^{(b)},\sop^{{\lambda_a}^2}] +\tfrac12[[\hbare,\sop^{{\lambda_a}^2}],\sop^{{\lambda_b}}] + \tfrac12[[\hbare,\sop^{{\lambda_a\lambda_b}}],\sop^{{\lambda_a}}] + \tfrac12[[\hbare,\sop^{{\lambda_a}}],\sop^{{\lambda_a\lambda_b}}] + \tfrac12[[\hbare,\sop^{{\lambda_b}}],\sop^{{\lambda_a}^2}]
        & \condref4, \condref7 & 0 \\
        \hline[dotted]
        \lambda_a\lambda_b^2 & [\ham^{(b)},\sop^{\lambda_a\lambda_b}] + [\ham^{(a)},\sop^{{\lambda_b}^2}] +\tfrac12[[\hbare,\sop^{{\lambda_b}^2}],\sop^{{\lambda_a}}] + \tfrac12[[\hbare,\sop^{{\lambda_a\lambda_b}}],\sop^{{\lambda_b}}] + \tfrac12[[\hbare,\sop^{{\lambda_b}}],\sop^{{\lambda_a\lambda_b}}] + \tfrac12[[\hbare,\sop^{{\lambda_a}}],\sop^{{\lambda_b}^2}] 
        & \condref5, \condref7 & 0\\
        \hline[dotted]
        \lambda_a^2\lambda_c & 
        [\ham^{(a)},\sop^{\lambda_a\lambda_c}] + \tfrac12[[\ham^{(c)},\sop^{\lambda_a}],\sop^{\lambda_a}] + \tfrac12[[\hbare, \sop^{{\lambda_a}^2}],\sop^{\lambda_c}] + \tfrac12[[\hbare, \sop^{\lambda_a\lambda_c}],\sop^{\lambda_a}] + \tfrac12[[\hbare,\sop^{\lambda_a}],\sop^{\lambda_a\lambda_c}] + \tfrac12[[\hbare, \sop^{\lambda_c}], \sop^{{\lambda_a}^2}]
        & \condref1, \condref3, \condref8 & \tfrac12[\ham^{(a)},\sop^{\lambda_a\lambda_c}]\\
        \hline[dotted]
        \lambda_a\lambda_c^2 &
        [\ham^{(a)},\sop^{{\lambda_c}^2}] + \tfrac12[[\ham^{(c)},\sop^{\lambda_a}],\sop^{\lambda_c}] + \tfrac12[[\ham^{(c)},\sop^{\lambda_c}],\sop^{\lambda_a}] + \tfrac12[[\hbare, \sop^{\lambda_a\lambda_c}],\sop^{\lambda_c}] + \tfrac12[[\hbare, \sop^{\lambda_a}],\sop^{{\lambda_c}^2}] + \tfrac12[[\hbare, \sop^{{\lambda_c}^2}],\sop^{\lambda_a}] + \tfrac12[[\hbare, \sop^{\lambda_c}],\sop^{\lambda_a\lambda_c}]
        & \condref3, \condref6 & 0\\
        \hline[dotted]
        \lambda_b^2\lambda_c & 
        [\ham^{(b)},\sop^{\lambda_b\lambda_c}] + \tfrac12[[\ham^{(c)},\sop^{\lambda_b}],\sop^{\lambda_b}] + \tfrac12[[\hbare, \sop^{{\lambda_b}^2}],\sop^{\lambda_c}] + \tfrac12[[\hbare, \sop^{\lambda_b\lambda_c}],\sop^{\lambda_b}] + \tfrac12[[\hbare,\sop^{\lambda_b}],\sop^{\lambda_b\lambda_c}] + \tfrac12[[\hbare, \sop^{\lambda_c}], \sop^{{\lambda_b}^2}]
        & \condref2, \condref3, \condref9 & \tfrac12[\ham^{(b)}, \sop^{\lambda_b\lambda_c}]\\
        \hline[dotted]
        \lambda_b\lambda_c^2 &
        [\ham^{(b)},\sop^{{\lambda_c}^2}] + \tfrac12[[\ham^{(c)},\sop^{\lambda_b}],\sop^{\lambda_c}] + \tfrac12[[\ham^{(c)},\sop^{\lambda_c}],\sop^{\lambda_b}] + \tfrac12[[\hbare, \sop^{\lambda_b\lambda_c}],\sop^{\lambda_c}] + \tfrac12[[\hbare, \sop^{\lambda_b}],\sop^{{\lambda_c}^2}] + \tfrac12[[\hbare, \sop^{{\lambda_c}^2}],\sop^{\lambda_b}] + \tfrac12[[\hbare, \sop^{\lambda_c}],\sop^{\lambda_a\lambda_c}]
        & \condref3, \condref6 & 0\\
        \hline
        \lambda_a\lambda_b\lambda_c &
        [\ham^{(a)},\sop^{\lambda_b\lambda_c}] +
        [\ham^{(b)},\sop^{\lambda_a\lambda_c}] + \tfrac12[[\ham^{(c)},\sop^{\lambda_a}],\sop^{\lambda_b}] + \tfrac12[[\ham^{(c)},\sop^{\lambda_b}],\sop^{\lambda_a}] + \tfrac12[[\hbare,\sop^{\lambda_a\lambda_b}],\sop^{\lambda_c}] + \tfrac12[[\hbare,\sop^{\lambda_a\lambda_c}],\sop^{\lambda_b}] + \tfrac12[[\hbare,\sop^{\lambda_a}],\sop^{\lambda_b\lambda_c}] + \tfrac12[[\hbare,\sop^{\lambda_b\lambda_c}],\sop^{\lambda_a}] + \tfrac12[[\hbare,\sop^{\lambda_b}],\sop^{\lambda_a\lambda_c}] + \tfrac12[[\hbare,\sop^{\lambda_c}],\sop^{\lambda_a\lambda_b}]
        & \condref1, \condref2, \condref3, \condref7, \condref8, \condref9 & \tfrac12[\ham^{(a)},\sop^{\lambda_b\lambda_c}] + \tfrac12[\ham^{(b)},\sop^{\lambda_a\lambda_c}]\\
        \hline
    \end{tblr}$
\end{table*}

\begin{table*}[ht]
\caption{\label{tab:SWsols_high}
    \textbf{Nonzero terms of the generator in~\cref{eqn:S-SW}.} 
    Calculation for the third-order terms for~\cref{eqn:H_full_bp,eqn:Hrwa_again1}.}

     ~ \\
     
    $\begin{tblr}{X[0.55,c,m]|X[1.7,c,m]|X[1.5,c,m]}
        \hline
        \text{Generator term(s)} & \text{Transduction with two-mode squeezing} & \text{Transduction with Kerr nonlinearities} \\
        \hline
        \sop^{{\lambda_{a}}^3} & -\frac{\alpha g_a^3(\Delta^2 + 5\Delta\Delta_{a} + 4\alpha^2\Delta_{a}^2 + 4\Delta_{a}^2)}{3\Delta_{a}^2(\Delta+\Delta_{a})^3}\sig_{02} - \frac{2\alpha g_a^3(\Delta + 4\Delta_{a})}{3\Delta_{a}^2(\Delta+\Delta_{a})^2}\adag\aop\sig_{02}$ \newline $+\frac{2\alpha g_a^3(\Delta+2\Delta_{a})}{3\Delta_{a}^2(\Delta-\Delta_{a})(\Delta+\Delta_{a})}\aop^{\dagger 2}\sig_{02} - \frac{4g_a^3}{3\Delta_{a}^3}\aop^{\dagger 2}\aop\sig_{02} \newline +\left(\frac{\alpha^2g_a^3(3\Delta+\Delta_{a})}{3\Delta_{a}^2(\Delta+\Delta_{a})^2} - \frac{3\alpha^2g_a^3}{\Delta_{a}^2(\Delta+\Delta_{a})} -\frac{4g_a^3}{3\Delta_{a}^3}\right)\adag\sig_{02} \newline-\frac{2\alpha^2g_a^3(\Delta + 2\Delta_{a})}{3\Delta_{a}(\Delta+\Delta_{a})^2(2\Delta+\Delta_{a})}\aop\sig_{02} - \hc
        & -\frac{\alpha g_a^3g_c(\alpha^2g_c^2 + 3\Delta_{a}\Delta_{b} + 4\Delta_{b}^2)}{3(\alpha^2g_c^2-\Delta_{a}\Delta_{b})^3} \aop\adag\aop\sig_{01}$ \newline $+\frac{4g_a^3\Delta_{b}(\alpha^2g_c^2 + \Delta_{b}^2)}{3(\alpha^2g_c^2 - \Delta_{a}\Delta_{b})^3}\aop\adag\aop\sig_{02} -\hc
        \\
        \hline[dotted]
        \sop^{{\lambda_{b}}^3} 
        & -\frac{4g_b^3}{3\Delta_{b}^3}\bdag\sig_{01} -\frac{4g_b^3}{3\Delta_{b}^3}\bop^{\dagger 2}\bop\sig_{01} - \hc 
        &
        -\frac{\alpha g_b^3 g_c(\alpha^2g_c^2 + 3\Delta_{a}\Delta_{b} + 4\Delta_{a}^2)}{3(\alpha^2g_c^2-\Delta_{a}\Delta_{b})^3}\bop\bdag\bop\sig_{02} \newline +\frac{4g_b^3\Delta_{a}(\alpha^2g_c^2 + \Delta_{a}^2)}{3(\alpha^2g_c^2 - \Delta_{a}\Delta_{b})^3}\bop\bdag\bop\sig_{01} -\hc
        \\
        \hline[dotted]
        \sop^{{\lambda_{a}}^2{\lambda_{b}}} 
        & 
        -\frac{\alpha g_a^2g_b(3\Delta_{a}+\Delta_{b}+\Delta)}{3\Delta_{a}\Delta_{b}(\Delta+\Delta_{a})(\Delta+\Delta_{b})}\aop\bdag\sig_{01} \newline -\frac{\alpha^2g_a^2g_b(3\Delta+3\Delta_{a}+\Delta_{b})}{3\Delta_{b}^2(\Delta+\Delta_{a})^2}\bdag\sig_{01} \newline + \frac{\alpha g_a^2 g_b(2\Delta+3\Delta_{a}+\Delta_{b})}{3\Delta_{a}\Delta_{b}(\Delta+\Delta_{a})(\Delta-\Delta_{b})}\adag\bdag\sig_{01} \newline - \frac{g_a^2g_b(3\Delta_{a} + \Delta_{b})}{3\Delta_{a}^2\Delta_{b}^2}\adag\aop\bdag\sig_{01} -\hc
        &
        \frac{4\alpha^2g_a^2g_b g_c^2(\Delta_{b} + \Delta_{a})}{3(\alpha^2 g_c^2-\Delta_{a}\Delta_{b})^3}\left(\bop\aop^{\dagger 2}\sig_{01} +\bdag\sig_{01}\right) \newline +\frac{g_a^2g_b(5\Delta_{a}\alpha^2g_c^2 + 7\Delta_{b}\alpha^2g_c^2 + 3\Delta_{a}^2\Delta_{b} + \Delta_{a}\Delta_{b}^2)}{3(\alpha^2g_c^2-\Delta_{a}\Delta_{b})^3}\bdag\adag\aop\sig_{01} \newline -\frac{\alpha g_a^2g_bg_c(3\alpha^2g_c^2+\Delta_{a}\Delta_{b} + 4\Delta_{b}^2)}{3(\alpha^2g_c^2-\Delta_{a}\Delta_{b})^3}\left(\bop\aop^{\dagger 2}\sig_{02}+\bdag\sig_{02}\right) \newline - \frac{4\alpha g_a^2g_bg_c(\alpha^2g_c^2 + \Delta_{a}\Delta_{b} + 2\Delta_{b}^2)}{3(\alpha^2g_c^2-\Delta_{a}\Delta_{b})^3} \bdag\adag\aop\sig_{02} -\hc
        \\
        \hline[dotted]
        \sop^{{\lambda_{a}}{\lambda_{b}}^2}
        &
        -\frac{\alpha g_ag_b^2(\Delta+\Delta_{a} + 3\Delta_{b})}{3\Delta_{b}^2(\Delta+\Delta_{a})^2}\bdag\bop\sig_{02} - \frac{g_a g_b^2(\Delta_{a} + 3\Delta_{b})}{3\Delta_{a}^2\Delta_{b}^2}\adag\bdag\bop\sig_{02} \newline - \hc
        &
        \frac{4\alpha^2 g_a g_b^2 g_c^2(\Delta_{b} + \Delta_{a})}{3(\alpha^2 g_c^2 -\Delta_{a}\Delta_{b})^3}\left(\bop^{\dagger 2}\aop\sig_{02}+\adag\sig_{02}\right) \newline + \frac{g_ag_b^2(5\Delta_{b}\alpha^2g_c^2 + 7\Delta_{a}\alpha^2g_c^2 + 3\Delta_{a}\Delta_{b}^2 + \Delta_{a}^2\Delta_{b})}{3(\alpha^2g_c^2-\Delta_{a}\Delta_{b})^3}\bdag\bop\adag\sig_{02} \newline - \frac{\alpha g_ag_b^2g_c(3\alpha^2g_c^2 + \Delta_{a}\Delta_{b} + 4\Delta_{a}^2)}{3(\alpha^2g_c^2-\Delta_{a}\Delta_{b})^3}\left(\bop^{\dagger 2}\aop\sig_{01}+\adag\sig_{01}\right) \newline - \frac{4\alpha g_ag_b^2 g_c(\alpha^2g_c^2 + \Delta_{a}\Delta_{b} + 2\Delta_{a}^2)}{3(\alpha^2g_c^2-\Delta_{a}\Delta_{b})^3} \bdag\bop\adag\sig_{01}-\hc
        \\
        \hline[dotted]
        \sop^{{\lambda_{a}}{\lambda_{c}}^2}
        &
        +\left(\frac{\alpha^3g_a g_c^2}{(\Delta+\Delta_{a})^2(\Delta_{b}+\omega_b)} + \frac{\alpha g_a g_c^2}{(\Delta+\Delta_{a})^2(\Delta+\Delta_{b}+\omega_b)}\right)\sig_{02} \newline +\left(\frac{\alpha^2 g_ag_c^2}{\Delta_{a}(\Delta+\Delta_{a})(\Delta_{b}+\omega_b)} + \frac{\alpha^2 g_ag_c^2}{\Delta_{a}^2(-\Delta+\Delta_{b}+\omega_b)} \right)\adag\sig_{02} \newline + \left(\frac{\alpha g_ag_c^2}{(\Delta+\Delta_{a})^2(\Delta+\Delta_{b}+\omega_b)} + \frac{\alpha g_a g_c^2}{\Delta_{a}(\Delta+\Delta_{a})(\Delta_{b}+\omega_b)}\right)\adag\aop\sig_{02}  \newline + \frac{\alpha^2 g_a g_c^2}{(\Delta+\Delta_{a})(2\Delta+\Delta_{a})(\Delta+\Delta_{b} + \omega_b)}\aop\sig_{02} \newline + \frac{g_ag_c^2}{\Delta_{a}^2(\Delta_{b}+\omega_b)}\adag\aop\adag\sig_{02} - \frac{\alpha g_ag_c^2}{\Delta_{a}(\Delta-\Delta_{a})(-\Delta+\Delta_{b}+\omega_b)}\aop^{\dagger 2}\sig_{02} \newline - \hc
        &
        0
        \\
        \hline[dotted]
        \sop^{{\lambda_{b}}{\lambda_{c}}^2}
        & 
        \frac{\alpha^2 g_b g_c^2}{\Delta_{b}^2(\Delta+\Delta_{a}-\omega_b)}\bdag\sig_{01} + \frac{\alpha g_b g_c^2}{\Delta_{b}(\Delta+\Delta_{b})(\Delta+\Delta_{a}-\omega_b)}\aop\bdag\sig_{01} \newline - \frac{\alpha g_b g_c^2}{\Delta_{b}(\Delta-\Delta_{b})(\Delta_{a}-\omega_b)}\adag\bdag\sig_{01} + \frac{g_b g_c^2}{\Delta_{b}^2(\Delta_{a}-\omega_b)}\adag\aop\bdag\sig_{01} \newline - \hc
        &
        0
        \\
        \hline
    \end{tblr}$
\end{table*}

\clearpage 
As mentioned above, we require the fourth-order block-diagonal terms to unveil the Kerr physics in~\cref{eqn:Hdiag1}. 
These terms have the following structure
\begin{align}
\Heff^\text{4th-order} =&~ {\lambda_{a}}^4\left( \frac{\left[\ham^{(a)}, \sop^{{\lambda_{a}}^3}\right]}{2} - \frac{\left[\left[\left[\ham^{(a)}, \sop^{{\lambda_{a}}}\right], \sop^{{\lambda_{a}}}\right], \sop^{{\lambda_{a}}}\right]}{24}\right) + {\lambda_{b}}^4\left(\frac{\left[\ham^{(b)}, \sop^{{\lambda_{b}}^3}\right]}{2} - \frac{\left[\left[\left[\ham^{(b)}, \sop^{{\lambda_{b}}}\right], \sop^{{\lambda_{b}}}\right], \sop^{{\lambda_{b}}}\right]}{24}\right)\nonumber\\
&~+{\lambda_{a}}^3{\lambda_{b}}\left(\frac{\left[\ham^{(a)}, \sop^{{\lambda_{a}}^2{\lambda_{b}}}\right]}{2} + \frac{\left[\ham^{(b)}, \sop^{{\lambda_{a}}^3}\right]}{2} - \frac{\left[\left[\left[\ham^{(b)}, \sop^{{\lambda_{a}}}\right], \sop^{{\lambda_{a}}}\right], \sop^{{\lambda_{a}}}\right]}{24}-\frac{\left[\left[\left[\ham^{(a)}, \sop^{{\lambda_{b}}}\right], \sop^{{\lambda_{a}}}\right], \sop^{{\lambda_{a}}}\right]}{24}\right.\nonumber\\
&~\left.- \frac{\left[\left[\left[\ham^{(a)}, \sop^{{\lambda_{a}}}\right], \sop^{{\lambda_{b}}}\right], \sop^{{\lambda_{a}}}\right]}{24} - \frac{\left[\left[\left[\ham^{(a)}, \sop^{{\lambda_{a}}}\right], \sop^{{\lambda_{a}}}\right], \sop^{{\lambda_{b}}}\right]}{24}\right)\nonumber\\
&~+{\lambda_{a}}^2{\lambda_{b}}^2\left(\frac{\left[\ham^{(b)}, \sop^{{\lambda_{a}}^2{\lambda_{b}}}\right]}{2}+\frac{\left[\ham^{(a)}, \sop^{{\lambda_{a}}{\lambda_{b}}^2}\right]}{2} - \frac{\left[\left[\left[\ham^{(b)}, \sop^{{\lambda_{b}}}\right], \sop^{{\lambda_{a}}}\right], \sop^{{\lambda_{a}}}\right]}{24}- \frac{\left[\left[\left[\ham^{(b)}, \sop^{{\lambda_{a}}}\right], \sop^{{\lambda_{b}}}\right], \sop^{{\lambda_{a}}}\right]}{24}\right.\nonumber\\
&~\left.- \frac{\left[\left[\left[\ham^{(b)}, \sop^{{\lambda_{a}}}\right], \sop^{{\lambda_{a}}}\right], \sop^{{\lambda_{b}}}\right]}{24}- \frac{\left[\left[\left[\ham^{(a)}, \sop^{{\lambda_{b}}}\right], \sop^{{\lambda_{b}}}\right], \sop^{{\lambda_{a}}}\right]}{24}\right.\nonumber\\
&~\left.- \frac{\left[\left[\left[\ham^{(a)}, \sop^{{\lambda_{b}}}\right], \sop^{{\lambda_{a}}}\right], \sop^{{\lambda_{b}}}\right]}{24}- \frac{\left[\left[\left[\ham^{(a)}, \sop^{{\lambda_{a}}}\right], \sop^{{\lambda_{b}}}\right], \sop^{{\lambda_{b}}}\right]}{24}\right)\nonumber\\
&~+{\lambda_{a}}{\lambda_{b}}^3\left(\frac{\left[\ham^{(b)}, \sop^{{\lambda_{a}}{\lambda_{b}}^2}\right]}{2} + \frac{\left[\ham^{(a)}, \sop^{{\lambda_{b}}^3}\right]}{2} - \frac{\left[\left[\left[\ham^{(a)}, \sop^{{\lambda_{b}}}\right], \sop^{{\lambda_{b}}}\right], \sop^{{\lambda_{b}}}\right]}{24}-\frac{\left[\left[\left[\ham^{(b)}, \sop^{{\lambda_{a}}}\right], \sop^{{\lambda_{b}}}\right], \sop^{{\lambda_{b}}}\right]}{24}\right.\nonumber\\
&~\left.- \frac{\left[\left[\left[\ham^{(b)}, \sop^{{\lambda_{b}}}\right], \sop^{{\lambda_{a}}}\right], \sop^{{\lambda_{b}}}\right]}{24} - \frac{\left[\left[\left[\ham^{(b)}, \sop^{{\lambda_{b}}}\right], \sop^{{\lambda_{b}}}\right], \sop^{{\lambda_{a}}}\right]}{24}\right)
.
\label{eqn:4th_order}
\end{align}

As the microwave-, optical-, and cross-Kerr effects are proportional to $g_b^4$, $g_a^4$, and $g_a^2g_b^2$ respectively, they will emerge at orders ${\lambda_{b}}^4$, ${\lambda_{a}}^4$, and ${\lambda_{a}}^2{\lambda_{b}}^2$ in~\cref{eqn:4th_order}.

\section{Quadratic effective Hamiltonian}\label{app-sec:linearisation}

In~\cref{sec:extracavity} we use linear input-output theory to analyse the effective Hamiltonian in~\cref{eqn:Heff} [\cref{app-eqn:Heff-undisplaced}]. Here we derive the transformed Hamiltonian \cref{eqn:Heff-approx} which is the basis of this analysis.

We begin by linearising around the driven steady state, using the joint displacement 
\begin{equation}
    \hat D_2 
    =
    \hat D_a (\beta_a)
    \hat D_b (\beta_b)
    =
    \exp{\left( \beta_a \adag - \beta_a^* \aop \right)}
    \exp{\left( \beta_b \bdag - \beta_b^* \bop \right)}
    ,
\end{equation}
that transforms the optical and microwave modes according to
\begin{align}
    &\hat D_2 \aop \hat D_2 \dg 
    = 
    \aop - \beta_a
    ,
    \\
    &\hat D_2 \bop \hat D_2 \dg 
    = 
    \bop - \beta_b
    .
\end{align}
The complex amplitudes $\beta_{a,b}$ are fixed by requiring that all terms linear in the mode operators vanish, so as to cancel the effective optical and microwave drive terms in~\cref{eqn:Heff}.
This requires
\begin{align}
    &\beta_a
    =
    \frac{
        \Omega_a - g\bs \beta_b - g\bp \beta_b^*
        }{
        \Delta + \chi_a - \zeta \beta_b - \zeta \beta_b^*
        }
    ,
    \\
    &\beta_b
    =
    \frac{
        \Omega_b - g\bs \beta_a - g\bp \beta_a^* + \zeta |\beta_a|^2
        }{
        \omega_b + \chi_b
        }
    .
\end{align}
We are left with the following effective Hamiltonian:
\begin{equation}
    \label{app-eqn:Heff-displaced}
    \ham \eff / \hbar
    =
    \Delta' \adag \aop
    + 
    \omega_b' \bdag \bop
    +
    \left(
        g' \bs \adag \bop
        +
        g' \bp \adag \bdag
        +
        \zeta
        \adag \aop \bdag
        +
        \hc
    \right)
    ,
\end{equation}
where the adjusted coefficients in the displaced frame are
\begin{align}
    &\Delta' 
    =
    \Delta + \chi_a - \zeta \beta_b - \zeta \beta_b^*
    ,
    \\
    &\omega_b' 
    =
    \omega_b + \chi_b
    ,
    \\
    &g\bs' 
    =
    g\bs - \zeta \beta_a
    ,
    \\
    &g\bp' 
    =
    g\bp - \zeta \beta_a
    .
\end{align}
From~\cref{app-eqn:Heff-displaced}, it is straightforward to see that the transduction term proportional to $g\bs'$ is resonant when the modes are equal in energy: $\Delta' = \omega_b'$.
At this point the two-mode squeezing term and cubic terms have the relative strengths:
\begin{align}
    \label{app-eqn:gs'-gt'}
    &\frac{g\bp'}{g\bs'}
    \approx
    \frac{g\bp}{g\bs}
    =
    \frac{g_a g_b g_c}{2 g_a g_b g_c}
    \left[
        \frac{1}{1 - \frac{\omega_b}{\Delta_a}}
        +
        \frac{1}{\left(1 + \frac{\omega_b}{\Delta_a} \right) \left(1 + \frac{2\omega_b}{\Delta_b} \right)}
    \right]
    ,
    \\
    \label{app-eqn:zeta-gt'}
    &\frac{\zeta}{g\bs'}
    \approx
    \frac{\zeta}{g\bs}
    =
    \frac{g_a g_b g_c}{2 \alpha g_a g_b g_c}
    \left[
        \frac{1}{1 - \frac{\omega_b}{\Delta_a}}
        +
        \frac{1}{1 + \frac{\omega_b}{\Delta_b}}
    \right]
    .
\end{align}
Notice that the relative strength of the cubic term is roughly $|\zeta/g\bs'| \sim 1/|\alpha|$.
Neglecting it yields the following Hamiltonian, which is quadratic in the mode operators:
\begin{equation}
    \label{app-eqn:Heff}
    \ham \eff / \hbar
    \approx
    \Delta' \adag \aop
    + 
    \omega_b' \bdag \bop
    +
    \left(
        g' \bs \adag \bop
        +
        g' \bp \adag \bdag
        +
        \hc
    \right)
    .
\end{equation}
This is the Hamiltonian in~\cref{eqn:Heff-approx}.
We note that the ratio of transduction to two-mode squeezing in~\cref{app-eqn:gs'-gt'} is primarily set by the quantity $\omega_b/\Delta_a$.
For $|\Delta_b|\ll\omega_b$ the second term is negligible.

\section{Input-output theory}\label{app-sec:input-output}

In~\cref{subsec:extracavity-io} we use input-output theory to characterise the relationship between the fields external to the transduction device.
We define a vector of creation/annihilation operators for the intracavity modes:
\begin{equation}
    \label{app-eqn:x}
    \vect x (t) 
    = 
    \begin{pmatrix}
        \aop (t)
        \\
        \bop (t)
        \\ 
        \adag (t)
        \\ 
        \bdag (t)
    \end{pmatrix} 
    .
\end{equation}
These operators satisfy the commutation relations $[ \vect x (t), \vect x\dg (t) ] = \vect J_4$, where $\vect J_4 = \mathrm{diag}(1, 1, -1, -1)$ and the bracket denotes the matrix with elements $[\vect x_i, \vect x_j\dg]$.

Our starting point is the following equation, which relates the intracavity modes to the vector of input modes $\vect x \inp (t)$:
\begin{equation}\label{app-eqn:EOM}
    \dot {\vect x} (t) 
    = 
    \vect A \vect x (t) 
    + 
    \sqrt{\vect K \extt} \vect x \inp (t)
    +
    \sqrt{\vect K \intt} \vect \xi \inp (t)
    .
\end{equation}
The first term in~\cref{app-eqn:EOM} specifies the deterministic part of the equations of motion, including loss:
\begin{equation}
    \label{app-eqn:Ax}
    \vect A
    \vect x (t)
    =
    \frac{i}{\hbar} \big[ \hat H \eff, \vect x (t) \big]
    -
    \frac{\vect K}{2}
    \vect x (t)
    ,
\end{equation}
where $\vect K = \vect K^\mathrm{ext} + \vect K^\mathrm{int}$.
The second and third terms in~\cref{app-eqn:EOM} describe coupling to input modes.
We adopt the common, if somewhat misleading notation, to distinguish between two types of input modes: (i) \textit{External} input modes $\vect x \inp (t)$ which are accessible for readout, e.g. the modes of an optical waveguide, fibre, or microwave feedline connected to the respective cavity. (ii) \textit{Internal} modes $\vect \xi \inp (t)$ representing absorption or scattering of optical or microwave signals inside the cavities, or radiation from the cavities not collected by the monitored readout channels. 
Both $\vect x \inp (t)$ and $\vect \xi \inp (t)$ may be represented as four-element vectors defined similarly to~\cref{app-eqn:x}, satisfying
\begin{subequations}
    \begin{align}
    \label{app-eqn:CRs}
        &[ \vect x \inp (t), \vect x\dg \inp (t') ]
        =
        [ \vect \xi \inp (t), \vect \xi\dg \inp (t') ]
        =
        \delta (t - t')
        \vect J_4
        , 
        \\
        &[ \vect x \inp (t), \vect \xi \inp (t)] = 0,
    \end{align}
\end{subequations}
These modes couple to the cavity modes $\vect x(t)$ via the matrices
\begin{align}
    \label{app-eqn:Kext}
    \vect K^\mathrm{ext}
    &=
    \mathrm{diag}{\left(
        \kappa_a\extt,
        \kappa_b\extt,
        \kappa_a\extt,
        \kappa_b\extt
        \right)}
        ,
    \\
    \label{app-eqn:Kint}
    \vect K^\mathrm{int}
    &=
    \mathrm{diag}{\left(
        \kappa_a\intt,
        \kappa_b\intt,
        \kappa_a\intt,
        \kappa_b\intt
        \right)}
        .
\end{align}
Here $\kappa_{a,b} \extt$ and $\kappa_{a,b} \intt$ are the external and internal optical/microwave loss rates, respectively, and add up to the total loss rates $\kappa_{a,b} = \kappa_{a,b}\extt + \kappa_{a,b}\intt$.
The cavity modes are related to the external input/output modes via~\cite{gardinerInputOutputDamped1985,Clerk2010}:
\begin{equation}
    \label{app-eqn:BCs}
    \vect x \inp (t) 
    +
    \vect x \outp (t) 
    =
    \sqrt{\vect K \extt} \vect x (t)
    ,
\end{equation}
where $\vect x \outp (t)$ is a vector of external output modes satisfying $[ \vect x \outp (t), \vect x\dg \outp (t') ] = \delta (t - t') \vect J_4$.
To obtain the input-output relations, we take the Fourier transform of~\cref{app-eqn:EOM,app-eqn:BCs}.
Rearranging, we have
\begin{align}
    \label{app-eqn:EOM-FT}
    \vect x (\omega)
    &= 
    -\left( \vect A + i \omega \vect I_{4} \right) \inv
    \left[
        \sqrt{\vect K \extt} \vect x \inp (\omega)
        +
        \sqrt{\vect K \intt} \vect \xi \inp (\omega)
    \right]
    ,
    \\
    \label{app-eqn:BCs-FT}
    \vect x (\omega)
    &=
    \sqrt{\vect K \extt} \inv
    \Big[
        \vect x \inp (\omega) 
        +
        \vect x \outp (\omega)
    \Big]
    .
\end{align}
Here we have adopted the following convention for the Fourier transform:
\begin{equation}
    \label{app-eqn:x-FT}
    \vect x (\omega) 
    =
    \int \! dt \:e^{i \omega t}
    \vect x (t)
    = 
    \begin{pmatrix}
        \aop (\omega)
        \\
        \bop (\omega)
        \\ 
        \adag (\omega)
        \\ 
        \bdag (\omega)
    \end{pmatrix} 
    ,
\end{equation}
where $\aop \dg (\omega) = [\aop (-\omega)] \dg$ and $\bop \dg (\omega) = [\bop (-\omega)] \dg$.
Combining~\cref{app-eqn:EOM-FT,app-eqn:BCs-FT}, we obtain the input-output relations
\begin{equation}
    \label{app-eqn:io}
    \vect x \outp (\omega) 
    =
    \vect S (\omega)
    \vect x \inp (\omega)
    +
    \vect v (\omega)
    ,
\end{equation}
where the scattering matrix that relates the input external modes to the output external modes is
\begin{equation}
    \label{app-eqn:S}
    \vect S (\omega)
    = 
    -
    \vect I_4 
    -
    \sqrt{\vect K \extt} \left( \vect A + i \omega \vect I_{4} \right) \inv \sqrt{\vect K \extt}
    .
\end{equation}
The vector $\vect v (\omega)$ contains the contribution of the input internal modes to the output external modes:
\begin{equation}
    \label{app-eqn:L}
    \vect v (\omega) = \vect L(\omega)\, \vect \xi \inp (\omega),
    \qquad
    \vect L(\omega)
    =
    -\sqrt{\vect K \extt}\left( \vect A + i \omega \vect I_{4} \right)\inv \sqrt{\vect K \intt}.
\end{equation}
This represents the noise introduced from the environment into the cavity, processed by the intracavity processes, and coupled out through the readout channels.
This process is captured by the matrix $\vect L (\omega)$, which is related to the scattering matrix by the following identity:
\begin{equation}
    \label{app-eqn:L-to-S}
    \vect L (\omega)
    =
    \left[
        \vect I_4 + \vect S(\omega)
    \right]
    \sqrt{\vect K \extt} \inv 
    \sqrt{\vect K \intt}
    .\
\end{equation}
It follows from the commutation relations of the modes and the input-output relation in~\cref{app-eqn:io} that
\begin{equation}
    \label{app-eqn:CR-v}
    [ \vect v (\omega), \vect v\dg (\omega') ]
    =
    \delta (\omega - \omega')
    \left[
        \vect J_4
        -
        \vect S (\omega) \vect J_4 \vect S \dg (\omega') 
    \right]
    .
\end{equation}
We stress that each element of the vector $\vect v (\omega)$ represents a linear combination of internal modes; this is not the commutation relation of a single mode.

In~\cref{subsec:extracavity-transduction} we characterise the performance of microwave-to-optical transduction.
For this we are interested in the output optical field, which is given by the first row of~\cref{app-eqn:io}:
\begin{equation}
    \label{app-eqn:aout}
    \aop \outp (\omega)
    =
    \vect S_{11} (\omega) \aop \inp (\omega)
    +
    \vect S_{12} (\omega) \bop \inp (\omega)
    +
    \vect S_{13} (\omega) \aop \inp \dg (\omega)
    +
    \vect S_{14} (\omega) \bop \inp \dg (\omega)
    +
    \vect v_1 (\omega)
    .
\end{equation}
This relation is equivalent to \cref{eqn:aout,eqn:N}.

\section{Scattering matrix elements}\label{app-sec:scattering-coefficients}

In this section we characterise the scattering matrix elements in~\cref{app-eqn:aout} and find the expressions presented in \cref{eqn:S12,eqn:S13,eqn:S14}.
They are: 
the microwave-to-optical transduction $\vect S_{12} (\omega)$, the optical self-squeezing $\vect S_{13} (\omega)$, and the two-mode squeezing $\vect S_{14} (\omega)$.
We will treat the input optical mode as vacuum, so we do not need to find an explicit form for 
the optical reflection $\vect S_{11} (\omega)$; the vacuum noise from the reflected optical input is fixed by~\cref{app-eqn:CR-v}.

\subsection{General expressions}

In order to describe these three effects, we first need to specify the matrix $\vect A$.
We obtain the matrix by substituting the quadratic effective Hamiltonian from~\cref{app-eqn:Heff} into~\cref{app-eqn:Ax}:
\begin{equation}\label{app-eqn:Amat}
    \vect A
    =
    \begin{pmatrix}
        -i\Delta'-\frac{\kappa_a}{2} & -ig\bs' & 0 & -ig\bp' 
        \\
        -ig\bs'^* & -i\omega_b'-\frac{\kappa_b}{2} & -ig\bp' & 0 
        \\
        0 & ig\bp'^* & i\Delta'-\frac{\kappa_a}{2} & ig\bs'^* 
        \\
        ig\bp'^* & 0 & ig\bs' & i\omega_b'-\frac{\kappa_b}{2} 
    \end{pmatrix}
    .
\end{equation}
The scattering coefficients are then obtained from~\cref{app-eqn:S}.
For transduction we have
\begin{align}
    \label{app-eqn:S12}
    \vect S_{12} (\omega)
    =
    \frac{
        -4 i g\bs' \sqrt{\kappa_a \extt \kappa_b \extt}
        }{
        4 |g\bs'|^2
        +
        \left[
            \kappa_{a} - 2 i (\omega - \Delta')
        \right] 
        \left[
            \kappa_{b} - 2 i (\omega - \omega_b')
        \right]
        - 4 |g\bp'|^2
        \mathcal C (\omega)
        }
    ,
\end{align}
and the relative strength of the other processes are
\begin{align}
    &\frac{
        \vect S_{13} (\omega)
        }{
        \vect S_{12} (\omega)
        }
    =
    \frac{g\bp'}{2 \Delta'} \sqrt{\frac{\kappa_a\extt}{\kappa_b\extt}}
    \Big[ 1 - \mathcal C (\omega) \Big]
    ,
    \\
    &\frac{
        \vect S_{14} (\omega)
        }{
        \vect S_{12} (\omega)
        }
    =
    \frac{g\bp'}{g\bs'}
    \left\{
        \frac{ \kappa_{a} - 2 i (\omega - \Delta') }{4i \Delta'}
        +
        \left[
            1-
            \frac{ \kappa_{a} - 2 i (\omega - \Delta') }{4i \Delta'}
        \right]
        \mathcal C (\omega)
    \right\}
    .
\end{align}
We have defined the following frequency-dependent coefficient that is common to all terms:
\begin{equation}
    \mathcal C (\omega)
    =
    1
    +
    \frac{
        16 \omega_b' \Delta'
        }{
        4 |g\bs'|^2 - 4|g\bp'|^2
        +
        [ \kappa_a - 2i (\omega + \Delta') ]
        [ \kappa_b - 2i (\omega + \omega_b') ]
        }
    .
\end{equation}
We note that setting $g\bp' = 0$, $\kappa_a = \kappa_a\extt$ and $\kappa_b = \kappa_b\extt$ in~\cref{app-eqn:S12} recovers the coefficient of microwave-optical transduction from Ref.~\cite{williamsonMagnetoOpticModulatorUnit2014}, and that
unit transduction efficiency is achieved at $\omega' = 0$ if $|g\bs'| = \sqrt{\kappa_a\kappa_b}/2$.

\subsection{Central-frequency expressions for transduction}

In order to gain insight into the transduction process, we tune the laser close to the $\ket{1}\leftrightarrow\ket{2}$ transition by setting $\Delta' = \omega_b'$ and analyse our expressions around the central frequency $\omega' = \omega - \omega_b'$. 
For book-keeping purposes, we also define the frequency-dependent complex decay rates $\tilde{\kappa}_a (\omega') = \kappa_a - 2i \omega'$ and $\tilde{\kappa}_b (\omega') = \kappa_b - 2i \omega'$.
We obtain
\begin{align}
    \label{app-eqn:S12-central}
    &\vect S_{12} (\omega')
    =
    \frac{
        -4 i g\bs' \sqrt{\kappa_a \extt \kappa_b \extt}
        }{
        4 |g\bs'|^2
        +
        \tilde \kappa_a
        \tilde \kappa_b
        - 4 |g\bp'|^2
        \mathcal C (\omega')
        }
    ,
    \\
    \label{app-eqn:S13-central}
    &\frac{
        \vect S_{13} (\omega')
        }{
        \vect S_{12} (\omega')
        }
    =
    \frac{g\bp'}{2\omega_b'} \sqrt{\frac{\kappa_a\extt}{\kappa_b\extt}}
    \Big[ 1 - \mathcal C (\omega') \Big]
    ,
    \\
    \label{app-eqn:S14-central}
    &\frac{
        \vect S_{14} (\omega')
        }{
        \vect S_{12} (\omega')
        }
    =
    \frac{g\bp'}{g\bs'}
    \left[
        \frac{\tilde \kappa_{a}}{4i \omega_b'}
        +
        \left( 1 - \frac{\tilde \kappa_{a}}{4i \omega_b'} \right)
        \mathcal C (\omega')
    \right]
    ,
    \\
    \label{app-eqn:R-central}
    &\mathcal C (\omega')
    =
    1
    +
    \frac{
        16 \omega_b'^2
        }{
        4 |g\bs'|^2 - 4|g\bp'|^2
        +
        ( \tilde \kappa_a - 4i \omega_b' )
        ( \tilde \kappa_b - 4i \omega_b' )
        }
    .
\end{align}
We will analyse transduction assuming that the frequencies $\{g\bs', g\bp', \tilde \kappa_a, \tilde \kappa_b\}$ can all be of the same size but are small compared to $\omega'_b$. This regime is required for good transduction. For any of these rates $r \in \{g\bs', g\bp', \tilde \kappa_a, \tilde \kappa_b\}$ we will say that $r/\omega'_b$ is $O(\lambda)$ and we will carry out calculations to $O(\lambda^2)$.
Taylor expanding~\cref{app-eqn:R-central}, we obtain
\begin{equation}
    \label{app-eqn:C-central}
    \mathcal C (\omega')
    \approx
    \frac{i (\tilde{\kappa}_a+\tilde{\kappa}_b)}{4 \omega'_b}
    - \frac{|g\bs'|^2}{4 \omega'^2_b} 
    + \frac{|g\bp'|^2}{4 \omega'^2_b}
    - \frac{\tilde \kappa_a \tilde \kappa_b}{16 \omega'^2_b}
    + \frac{(\tilde \kappa_a + \tilde \kappa_b)^2}{16 \omega_b'^2}
    .
\end{equation}
This expression is $O(\lambda)$.
Therefore, from~\cref{app-eqn:S13-central,app-eqn:S14-central} we can conclude that both of the off-resonant parasitic processes are $O(\lambda)$ smaller than the transduction, since they are linear in $\mathcal C(\omega')$. 
Taylor expanding~\cref{app-eqn:S12-central}, we obtain
\begin{equation}
    \label{app-eqn:S12-central-linear}
    \vect S_{12} (\omega') 
    \approx
    \mathcal T (\omega')
    \times 
    \left\{
        1 
        +
        \frac{
            4 |g\bp'|^2
            }{
            4 |g\bs'|^2 + \tilde \kappa_a \tilde \kappa_b
            }
        \left[
            \mathcal C^{(1)} (\omega')
            +
            \mathcal C^{(2)} (\omega')
        \right]
        +
        \left(
            \frac{
                4 |g\bp'|^2
                }{
                4 |g\bs'|^2 + \tilde \kappa_a \tilde \kappa_b
                }
        \right)
        ^2
        \left[
            \mathcal C^{(1)} (\omega')
        \right]^2
    \right\}
    .
\end{equation}
The prefactor is the $O(1)$ expression for the transduction coefficient, as obtained in Ref.~\cite{williamsonMagnetoOpticModulatorUnit2014}:
\begin{equation}
    \label{app-eqn:T}
    \mathcal T (\omega')
    =
    \frac{
        -4 i g\bs' \sqrt{\kappa_a\extt \kappa_b \extt}
        }{
        4 |g\bs'|^2 + \tilde \kappa_a \tilde \kappa_b
        }
    .
\end{equation}
Here we have denoted the $O(\lambda)$ and $O(\lambda^2)$ corrections to $\mathcal C(\omega')$:
\begin{align}
    \label{app-eqn:C1}
    &\mathcal C^{(1)} (\omega')
    =
    \frac{i(\tilde \kappa_a + \tilde \kappa_b)}{4 \omega_b'}
    ,
    \\
    \label{app-eqn:C2}
    &\mathcal C^{(2)} (\omega')
    =
    - \frac{|g\bs'|^2}{4 \omega'^2_b} 
    + \frac{|g\bp'|^2}{4 \omega'^2_b}
    - \frac{\tilde \kappa_a \tilde \kappa_b}{16 \omega'^2_b}
    -\left[ \mathcal C^{(1)} (\omega') \right]^2
    .
\end{align}
Substituting~\cref{app-eqn:C-central} into~\cref{app-eqn:S12-central,app-eqn:S13-central,app-eqn:S14-central}, we obtain expressions for the remaining scattering coefficients to $O(\lambda)$:
\begin{align}
    \label{app-eqn:S13-central-linear}
    &\vect S_{13} (\omega')
    \approx
    \mathcal T (\omega')
    \times
    \frac{g\bp'}{2\omega_b'} 
    \sqrt{\frac{\kappa_a\extt}{\kappa_b\extt}}
    ,
    \\
    \label{app-eqn:S14-central-linear}
    &\vect S_{14} (\omega')
    \approx
    -\mathcal T (\omega')
    \times
    \frac{g\bp'}{g\bs'}
    \frac{\tilde \kappa_b}{4i \omega_b'}
    .
\end{align}

In general, all of the scattering coefficients have both real and imaginary components due to the frequency-dependent complex decay rates $\tilde \kappa_{a,b}$.
However, at the central frequency $\omega' = 0$ we have $\tilde \kappa_{a,b} = \kappa_{a,b}$.
In this setting, the $O(1)$ transduction coefficient in~\cref{app-eqn:T} is imaginary, and the $O(\lambda)$ and $O(\lambda^2)$ corrections to $\mathcal C(\omega')$ in~\cref{app-eqn:C1,app-eqn:C2} are imaginary and real, respectively.

\section{Extracavity transduction fidelity}\label{app-sec:extracavity-transduction}

In~\cref{subsec:extracavity-transduction} we analyse the fidelity of microwave-to-optical transduction.
For this we need to determine the noise imparted to an input state during the process of transduction.
The noisy transduction process results in a linear map on the input microwave mode. We will assume that the microwave pulse to be transduced is in a spatiotemporal mode defined by some mode function $f(t)$. 
To simplify the calculation, we assume the microwave pulse for transduction is long enough that the frequency distribution of the pulse is narrow compared to the transduction bandwidth.
In this setting, we can approximate $f(\omega)\propto \delta(\omega)$ and use the scattering matrix elements at the central frequency to describe the noisy transduction. 

Writing the transduced optical mode $\aop\outp$, the input microwave mode $\bop\inp$ and the input vacuum optical mode $\aop\inp$, our starting point is~\cref{app-eqn:aout}, which we rewrite as
\begin{equation}
    \label{app-eqn:aout-final}
    \aop \outp
    =
    \vect S_{12} (0) \bop \inp
    +
    \vect S_{14} (0) \bop \inp \dg
    +
    \vect S_{11} (0) \aop \inp
    +
    \vect S_{13} (0) \aop \inp \dg
    +
    \vect v_1(0)
    ,
\end{equation}
where the first term is the intended transduction process and the second term represents squeezing of the transduced mode due to off-resonant photon pair generation. 
The third term represents added vacuum noise due to imperfect transduction, the fourth term represents background noise photons, and the fifth term represents vacuum noise from internal loss.
Note that these mode operators carry no frequency labels and satisfy the usual commutation relations, e.g. $[\aop\outp, \aop\outp\dg]=1$.
The overall phase of the output optical mode is a free choice of reference; we choose 
\begin{equation}
    \label{app-eqn:phase-compensation}
    \aop\outp \to e^{-i\arg[\vect S_{12}(0)]} \aop\outp ,
\end{equation}
so that $\vect S_{12}(0)$ is real and positive.
In this way, the deterministic phase due to transduction is absorbed rather than counted as an error. 

\subsection{State fidelity}

The transduction fidelity of an arbitrary state is given by the overlap
\begin{equation}
    \mathcal F 
    = 
    \frac{1}{\pi} 
    \int\ \! d^2z \:
    \Phi \inp (z) \Phi \outp (-z) 
    .
\end{equation}
We have written the fidelity as an overlap of two characteristic functions:
\begin{subequations}
    \begin{align}
        \label{app-eqn:Phi-in}
        &\Phi \inp (z) 
        =
        \Big\langle
            \exp{\Big( z \bop \inp \dg - z^* \bop \inp \Big)} 
        \Big\rangle
        ,
        \\
        \label{app-eqn:Phi-out}
        &\Phi \outp (z) 
        =
        \Big\langle
            \exp{\Big( z \aop \outp \dg - z^* \aop \outp \Big)} 
        \Big\rangle
        .
    \end{align}
\end{subequations}
In order to compute the fidelity of transduction, we need to obtain the characteristic function for the transduced state.
To this end, we rewrite~\cref{app-eqn:aout-final} in the following form:
\begin{equation}
    \label{app-eqn:aout-N}
    \aop \outp
    =
    \vect S_{12} (0) \bop \inp
    +
    \vect S_{14} (0) \bop \inp \dg
    +
    \hat N
    ,
\end{equation}
where the first and second term are the transduced signal, and the final term contains contribution from other input modes.
It follows from the commutation relations of the input and output modes that
\begin{equation}
    \label{app-eqn:N-comm}
    [\hat N, \hat N\dg] = 1 - |\vect S_{12} (0)|^2 + |\vect S_{14} (0)|^2 .
\end{equation}
We proceed by substituting~\cref{app-eqn:aout-N} into~\cref{app-eqn:Phi-out}.
Since all the operators in the final term commute with the first two we may factorise the characteristic function of the output state:
\begin{equation}
    \label{app-eqn:Phi-out-expanded}
    \Phi \outp (z)
    =
    \left\langle 
        \exp{\left(
        \tilde z
        \bop \inp \dg
            -
        \tilde
        z^*
        \bop \inp
        \right)}
    \right\rangle
    \times
    \left\langle 
        \exp{\left(
        z
        \hat N\dg
        - 
        z^*
        \hat N
        \right)}
    \right\rangle
    ,
\end{equation}
where we have defined 
$
\tilde z 
=
z
\vect S_{12}^* (0) 
-
z^*
\vect S_{14} (0) 
$.
The first term is simply the characteristic function of the microwave input state $\Phi \inp (\tilde z)$ with a rescaled argument $\tilde z$.

Now we make the assumption that all input modes are in vacuum, except for the external microwave input that contains the state to be transduced.
In this case, for the second term we may use the identity
$\langle \exp({\hat X}) \rangle
=
\exp({\frac{1}{2} \langle \hat X^2 \rangle})$.
This is valid since the exponent is a linear combination of input modes that are in vacuum, and possess zero-mean Gaussian statistics.
The transduced characteristic function is then
\begin{equation}
    \label{app-eqn:Phi-out-final}
    \Phi \outp (z)
    =
    \Phi \inp (\tilde z) \,
    \exp{\left\{
        \frac{1}{2} \left[
            z^2 \langle \hat N \dg{}^2 \rangle
            +
            z^{*2} \langle \hat N^2 \rangle
            -
            |z|^2 \left( 2 \langle \hat N \dg \hat N \rangle + [\hat N, \hat N \dg] \right)
        \right]
    \right\}}
    .
\end{equation}
We obtain the required expectation values from~\cref{app-eqn:io}:
\begin{subequations}
    \begin{align}
        &\langle \hat N \dg \hat N \rangle
        =
        |\vect S_{13}(0)|^2 + |\vect L_{13}(0)|^2 + |\vect L_{14}(0)|^2
        ,
        \\
        &\langle \hat N^2 \rangle
        =
        \langle \hat N \dg{}^2 \rangle^*
        =
        \vect S_{11}(0)\vect S_{13}(0)
        + \vect L_{11}(0)\vect L_{13}(0)
        + \vect L_{12}(0)\vect L_{14}(0)
        .
    \end{align}
\end{subequations}
Notice that the elements of the internal-loss matrix $\vect L (\omega)$ from~\cref{app-eqn:L} have entered.
Using~\cref{app-eqn:L-to-S} we can relate matrix elements of $\vect L (\omega)$ to matrix elements of the scattering matrix $\vect S(\omega)$.
We obtain a formula for the expectation values that depends entirely on the scattering coefficients:
\begin{subequations}
    \label{app-eqn:N-expvals}
    \begin{align}
        &\langle \hat N \dg \hat N \rangle
        =
        |\vect S_{13}(0)|^2 \left( 1 + \frac{\kappa_a\intt}{\kappa_a\extt} \right)
        + |\vect S_{14}(0)|^2 \frac{\kappa_b\intt}{\kappa_b\extt}
        ,
        \\
        &\langle \hat N^2 \rangle
        =
        \langle \hat N \dg{}^2 \rangle^*
        =
        \vect S_{11}(0)\vect S_{13}(0)
        + [\vect S_{11}(0)+1]\,\vect S_{13}(0)\frac{\kappa_a\intt}{\kappa_a\extt}
        + \vect S_{12}(0)\vect S_{14}(0)\frac{\kappa_b\intt}{\kappa_b\extt}
        .
    \end{align} 
\end{subequations}
Putting everything together, we obtain the following formula for the fidelity of microwave-to-optical transduction:
\begin{equation}
    \label{app-eqn:fidelity}
    \mathcal F 
    = 
    \frac{1}{\pi} 
    \int\ \! d^2z \:
    \Phi \inp (z) 
    \Phi \inp (-\tilde z)
    \exp{\left\{
        \frac{1}{2} \left[
            z^2 \langle \hat N \dg{}^2 \rangle
            +
            z^{*2} \langle \hat N^2 \rangle
            -
            |z|^2 \left( 2 \langle \hat N \dg \hat N \rangle + [\hat N, \hat N \dg] \right)
        \right]
    \right\}}
    ,
\end{equation}
where the terms in the exponential relate to the scattering matrix elements according to~\cref{app-eqn:N-expvals,app-eqn:N-comm}.

We compute the fidelity according to~\cref{app-eqn:fidelity} for two states of interest: number states $\ket n$ and coherent states $\ket \beta$.
These correspond to characteristic functions
\begin{equation}
    \label{eqn:Phiin-cases}
    \Phi \inp (z)
    =
    e^{-\frac12 |z|^2}
    \times
    \begin{cases}
        L_n (|z|^2)
        , &\ket{n}
        , 
        \\
        \exp{\left(z\beta^*-z^*\beta \right)}
        , &\ket{\beta}
        .
    \end{cases}
\end{equation}
where $L_n$ is the $n$-th order Laguerre polynomial.
We compute the fidelity for both cases numerically, though the case of the coherent state may be solved analytically, as it reduces to a Gaussian integral.
We compensate for transduction induced phase shift by multiplying the elements of the first row of $\vect S(\omega)$ according to~\cref{app-eqn:phase-compensation}.

\subsection{Logical fidelity (GKP)}

\subsubsection{Transduction noise map}

To determine the linear map resulting from this transformation we can just calculate the effect on mean values and covariances of the input microwave field. Considering mean values first we have 
\begin{equation}
\langle \aop\outp\rangle = \vect S_{12} (0) \langle \bop \inp\rangle
    +
    \vect S_{14} (0) \langle \bop \inp \dg\rangle.
\end{equation} Consulting equation \cref{app-eqn:S14-central} we find that $\vect S_{14} (0)/\vect S_{12} (0)$ is $O(\lambda)$ and pure imaginary, up to a correction of $O(\lambda^2)$. We can write $\vect S_{12} (0)=|\vect S_{12} (0)|e^{-i\chi}$ where $\chi$ is an overall phaseshift due to the transduction. This phase shift can be compensated using an optical phase shift to find $\aop'\outp =\exp(i\chi)\aop\outp$ which satisfies \begin{equation}
\langle \aop'\outp\rangle = |\vect S_{12} (0)| \langle \bop \inp\rangle
    +i
    |\vect S_{14} (0)| \langle \bop \inp \dg\rangle+O(\lambda^2).
\end{equation} The first term of this equation corresponds to transduction and the second term to squeezing. Note that $\exp(-i\chi)=-i+O(\lambda)$ for real positive $g\bs'$, and in most expressions this first leading term will be sufficient.

It is favourable to analyse squeezing in terms of squeezed and anti-squeezed quadratures of the field. We define the input quadratures $q\inp=(e^{-i\theta}\bop\inp +e^{i\theta}\bop \inp \dg)/\sqrt{2}$ and $p\inp=-i(e^{-i\theta}\bop\inp-e^{i\theta}\bop\inp\dg)/\sqrt{2}$ and the output quadratures $q\outp=(e^{-i\theta}\aop'\outp +e^{i\theta}\aop \outp ^{'\dagger})/\sqrt{2}$ and $p\outp=-i(e^{-i\theta}\aop'\outp-e^{i\theta}\aop\outp^{'\dagger})/\sqrt{2}$. With the choice $\exp(-i\theta)=(1-i)/\sqrt{2}$ we find  \begin{align}
\label{app-eqn:inout2}
\langle q\outp\rangle &= \left( |\vect S_{12} (0)| +|\vect S_{14} (0)|\right)\langle q\inp\rangle \equiv \sqrt{\eta_+} \langle q\inp\rangle\\
\langle p\outp\rangle&=\left(|\vect S_{12} (0)|-|\vect S_{14} (0)| \right)\langle p\inp\rangle\equiv \sqrt{\eta_-}\langle p\inp\rangle.
\end{align} This choice has identified $p\outp$ as the quadrature with the minimum gain $\eta_-$ (squeezed quadrature) and $q\outp$ as the quadrature with maximum gain $\eta_+$ (anti-squeezed quadrature) up to corrections of $O(\lambda^2)$. We have defined $\eta_\pm$ as a ratio of energies, rather than amplitudes, which is why they appear with a square root in these equations. The squeezing phase $\theta$ does not depend on the parameters up to the order in $\lambda$ we are working. Note that while we are using the language of squeezing, in the regime of good transduction we will have $|\vect S_{14} (0)|\ll |\vect S_{12} (0)|$ and thus the gain of each quadrature will be comparable and neither quadrature will be squeezed in the sense of having noise below the vacuum level. 

To complete the characterization of the linear noise map we additionally need to compute the quadrature variances for the output mode. We obtain the following expressions 
\begin{align}
    \left\langle
       \Delta q^2\outp
    \right\rangle
    &=
    \eta_+ \left\langle
       \Delta q^2\inp
    \right\rangle
    +\frac{1}{2}\left(1-\sqrt{\eta_+\eta_-}\right)+\sigma^2_{G,+}\\
    \left\langle
       \Delta p^2\outp
    \right\rangle
    &=
    \eta_- \left\langle
       \Delta p^2\inp
    \right\rangle
    +\frac{1}{2}\left(1-\sqrt{\eta_+\eta_-}\right)+\sigma^2_{G,-}\\
  \frac{1}{2}\left\langle
       \Delta q\outp\Delta p\outp+\Delta p\outp\Delta q\outp
    \right\rangle
   & =\sqrt{\eta_+\eta_-}\frac{1}{2}
    \left\langle
       \Delta q\outp\Delta p\outp+\Delta p\outp\Delta q\outp
    \right\rangle +\sigma^2_{G,0} \label{eqn:DelqDelp},
\end{align} 
where
\begin{align}
\sigma^2_{G,\pm}&\equiv  \frac{1}{2}\left(2|\vect S_{13}(0)|^2+|\vect S_{14}(0)|^2 \right)\mp \operatorname{Im}[\vect S_{11}(0)\vect S_{13}(0)]\\
\sigma^2_{G,0}&\equiv \operatorname{Re}[\vect S_{11}(0)\vect S_{13}(0)]
\end{align}
We show this using the fact that the modes $\aop\inp(\omega)$ and $\vect v(\omega)$ are in vacuum and the commutation relations of the fields.
From the first row of~\cref{app-eqn:CR-v}, we have
\begin{equation}
    [ \vect v_1 (\omega) , \vect v_1\dg (\omega')]
    =
    \delta (\omega - \omega')
    \Big(
    1 
    -
    |\vect S_{11}(\omega)|^2
    -
    |\vect S_{12}(\omega)|^2
    +
    |\vect S_{13}(\omega)|^2
    +
    |\vect S_{14}(\omega)|^2
    \Big)
    .
\end{equation}
Using this, along with the commutation relations for the input modes in~\cref{app-eqn:CRs}, and the identities $\exp(-2i\chi)\simeq -1$ and $\exp(-2i\theta)=-i$ gives the result. 

The interpretation of these equations is that each quadrature experiences some gain $\eta_{\pm}$ and additive Gaussian noise that depends on the quadrature. The covariance is updated consistently with this linear gain and an additive contribution $\sigma^2_{G,0}$ that results from photon pair creation processes described by $\vect S_{13}$. In the regime of good transduction we will have $\eta_+\simeq \eta_-\simeq 1$ and $\sigma^2_{G,\pm}\simeq 0\simeq \sigma^2_{G,0}$. 

We will use this explicit noise mapping in the following to find an expression for the logical fidelity of encoding a qubit in the microwave mode using the GKP code, transducing to the optical mode, and then decoding. Considering only the $\omega=0$ in these expressions implies that we are considering the case of long microwave and optical pulses that have very narrow frequency widths compared to the transduction bandwidth and therefore have the highest possible transduction efficiency.

\subsubsection{Average gate infidelity}

We can use the formula of~\cite{shawLogicalGatesReadOut2024}  to calculate an accurate approximation for the logical gate fidelity for encoding a qubit into an approximate GKP state with envelope parameter $\Delta_\mathrm{env}$ subjecting it to a channel with both loss and Gaussian random displacement noise and then decoding. The formula assumes the general purpose shortest displacement decoding after syndrome measurement. As such the decoder has no information about the parameters of the noise channel. Tuning the decoder using information about the noise channel would lead to improved performance, but analysing this is beyond the scope of this paper. 

For the case where $\sigma^2_{G,0}\ll |\sigma^2_{G,+}-\sigma^2_{G,-}|$ the formula of~\cite{shawLogicalGatesReadOut2024} gives \begin{equation}
    1 - \bar {\mathcal F}
    \approx
    \frac23
    \operatorname{erfc} {\left( \sqrt\frac{\pi}{8 \sigma_-^2} \right)}+\frac23
    \operatorname{erfc} {\left( \sqrt\frac{\pi}{8 \sigma_+^2} \right)} \label{eq:gate_fidelity_estimate}
\end{equation}
for a square-lattice GKP qubit code, where 
\begin{align}
    \sigma^2_\pm
    &\equiv 
    \sqrt{\eta_\pm} \tanh {\left( \frac{\Delta_\mathrm{env}^2}{2} \right)}
    +
    \frac{(1 - \sqrt{\eta_\pm})^2}{2 \tanh {\left( \Delta_\mathrm{env}^2 \right)}}
    +
    \frac{1-\sqrt{\eta_+\eta_-}}{2}
    +
    \sigma_{G\pm}^2 \label{eq:final_sigma}
    .
\end{align}
For our transduction model we find below that the condition $\sigma^2_{G,0}\ll |\sigma^2_{G,+}-\sigma^2_{G,-}|$ is well satisfied in the regime of good transduction and we find that this approximate expression is very accurate. The methods of~\cite{shawLogicalGatesReadOut2024} explain how to calculate the gate fidelity for non-zero $\sigma^2_{G,0}$ but the expressions are significantly more complex and we do not consider this here. If the squeezing associated with transduction is large enough one of the two terms in~\cref{eq:gate_fidelity_estimate} will dominate the error. In this case one of the two possible minimum length translations that can cause a logical error will dominate. Due to the sensitive dependence on $\sigma_\pm$ through the error function even quite small amounts of squeezing might lead to this difference from the phase insensitive formulae discussed explicitly in~\cite{shawLogicalGatesReadOut2024}. In writing this formula we have chosen to use the square lattice GKP encoding that aligns with the squeezed and anti-squeezed quadratures $\tilde{q},\tilde{p}$. This is likely to be the optimal choice.

The dependence of $\sigma^2_\pm$ on $\Delta_\mathrm{env}$ in~\cref{eq:final_sigma} can be understood as follows. For large $\Delta_\mathrm{env}$ we do not have good approximate GKP states which causes errors in decoding and reduces the gate fidelity. For small values of $\Delta_\mathrm{env}$ we have a large photon number. A fixed loss rate has a larger effect on the input state as photon number grows, leading to more errors and reducing the fidelity also in the limit $\Delta_\mathrm{env}\rightarrow 0$. Thus, for any given noise map,~\cref{eq:final_sigma} predicts that there will be an optimal choice of $\Delta_\mathrm{env}$. 

\subsubsection{Explicit expressions for the transduction noise parameters}

We can use our earlier results to find explicit approximate expressions for the transduction noise parameters $\eta_\pm$, $\sigma^2_{G,\pm}$ and $\sigma^2_{G,0}$. The approximate expression for the $\vect S$-matrix elements near the central frequency of transduction is obtained by substituting in~\cref{app-eqn:S12-central-linear,app-eqn:S13-central-linear,app-eqn:S14-central-linear}.
For simplicity, we are considering only the central frequency and so we can set $\omega' = 0$.
The transduction piece is
\begin{equation}
    |\vect S_{12} (0)|^2 
    \approx
    |\mathcal T (0)|^2
    \times
    \left\{
        1
        +
        2
        \left(
        \frac{
            4 |g\bp'|^2
            }{
            4 |g\bs'|^2 + \kappa_a \kappa_b
            }
        \right)
        \mathcal C^{(2)} (0) 
        +
        \left(
        \frac{
            4 |g\bp'|^2
            }{
            4 |g\bs'|^2 + \kappa_a \kappa_b
            }
        \right)^2
        \left[
        \mathcal C^{(1)} (0)
        \right]^2
    \right\}
    .
\end{equation}
Here we compute expressions to $O(\lambda^2)$; see~\cref{app-sec:scattering-coefficients}.
For the off-resonant processes, we have
\begin{align}
    &|\vect S_{13} (0)|^2
    \approx
    |\mathcal T (0)|^2
    \times
    \frac{|g\bp'|^2}{4 \omega_b'^2} 
    \frac{\kappa_a\extt}{\kappa_b\extt}
    ,
    \\
    &|\vect S_{14} (0)|^2
    \approx
    |\mathcal T (0)|^2
    \times
    \frac{|g\bp'|^2}{|g\bs'|^2}
    \frac{\kappa_b^2}{16 \omega_b'^2}
    ,
    \\
    &\vect S_{11}\approx 
    -1+\frac{2\kappa_a\extt\kappa_b}{4 |g\bs'|^2
        +
            \kappa_{a} 
         \kappa_{b} 
       }\left[1+\frac{4|g'_s|^2\mathcal{C}(0)}{4 |g\bs'|^2
        +
            \kappa_{a} 
         \kappa_{b} }-\frac{i
        \left|{g'_{s}}\right|^{2} }{\kappa_b \omega'_{b}}\right]
    ,
    \\
    & \vect S_{11}\vect S_{13}\approx  -i
    \frac{g\bp'}{2\omega_b'} 
    \sqrt{\frac{\kappa_a\extt}{\kappa_b\extt}}\frac{
        4  g\bs' \sqrt{\kappa_a\extt \kappa_b \extt}
        }{
        4 |g\bs'|^2 +  \kappa_a  \kappa_b
        }\left\{-1+\frac{2\kappa_a\extt\kappa_b}{4 |g\bs'|^2
        +
            \kappa_{a} 
         \kappa_{b} 
       }\left[1+\frac{4i|g'_s|^2(\kappa_a+\kappa_b)}{\omega'_b
    \left(4 |g\bs'|^2
        +
            \kappa_{a} 
         \kappa_{b}\right)}-\frac{i
        \left|{g'_{s}}\right|^{2} }{\kappa_b \omega'_{b}}\right]\right\}
    .
\end{align} Notice that when $g'_sg'_t$ is real then the real part of $\vect S_{11}\vect S_{13}$ is $O(\lambda^2)$ while the imaginary part is $O(\lambda)$. This implies that $\sigma^2_{G,+}-\sigma^2_{G,-}$ is $O(\lambda)$ while $\sigma^2_{G,0}$ is $O(\lambda^2)$. This justifies the approximation we used above to calculate the gate fidelity. To simplify our analysis we will restrict our attention to this case and will also neglect the effect of the real part in what follows. As mentioned above, we find that the resulting expression for the gate fidelity is very accurate in the regime of interest.

\section{Extracavity entanglement}\label{app-sec:extracavity-entanglement}

In~\cref{subsec:extracavity-hybrid-entanglement} we analyse the case of microwave-optical entanglement generation.
In this scenario, the optical drive is tuned such that the two-mode squeezing effect is dominant. 
We work with the linearised effective Hamiltonian in~\cref{eqn:Heff-approx} [\cref{app-eqn:Heff}] at the resonance condition for two-mode squeezing: $\Delta' = -\omega_b'$.

\subsection{Covariance matrix}

For this calculation we assume that all input modes are in vacuum.
Since the map in~\cref{eqn:io} [\cref{app-eqn:io}] is linear, the output is a zero-mean Gaussian state fully described by its covariance matrix.
The elements of this matrix are
\begin{equation}
    \label{app-eqn:Vij}
    \vect V_{ij}
    =
    \frac12
    \big\langle
        \big\{
            \Delta \vect u_i,
            \Delta \vect u_j
        \big\}
    \big\rangle
    ,
\end{equation}
where $\Delta \vect u = \vect u - \langle \vect u \rangle$.
We have defined a vector containing discrete quadratures of the two modes,
\begin{equation}
    \label{app-eqn:u}
    \vect u
    = 
    \begin{pmatrix}
        \hat q_a
        \\
        \hat q_b
        \\ 
        \hat p_a
        \\ 
        \hat p_b
    \end{pmatrix} 
    .
\end{equation}
Note that for this choice of $\vect u$, microwave-optical correlations are carried in the diagonal blocks of the covariance matrix. 
The continuous output field modes may be converted into discrete temporal modes in the following way:
\begin{equation}
    \label{app-eqn:Xout}
    \vect u
    = 
    \int_{-\infty}^{\infty}
    d \omega
    \:
    \vect M
    \vect F (\omega)
    \vect x\outp (\omega)
    ,
\end{equation}
where we have defined the frequency-dependent filter
\begin{equation}
    \vect F (\omega)
    =
    \begin{pmatrix}
    f_a (\omega + \omega_b') & 0 & 0 & 0
    \\
    0 & f_b (\omega - \omega_b') & 0 & 0
    \\
    0 & 0 & f_a (\omega - \omega_b') & 0
    \\
    0 & 0 & 0 & f_b (\omega + \omega_b')
    \end{pmatrix}
    ,
\end{equation}
that satisfies the normalisation condition $\int_{-\infty}^{\infty} |\vect F(\omega)|^2 d\omega = \vect I_4$, and
\begin{equation}
    \vect M 
    =     
    \frac{1}{\sqrt2}
    \begin{pmatrix}
     1 & 0 & 1 & 0
     \\
     0 & 1 & 0 & 1
     \\
    -i & 0 & i & 0
    \\
     0 & -i & 0 & i
    \end{pmatrix}
\end{equation}
is the matrix that converts annihilation/creation operators into quadrature operators.
Notice that we define our filter functions $f_{a,b} (\omega)$ around the central response frequency of each mode; the microwave sideband is located at $\omega = \omega_b'$, and the optical sideband is located at $\omega = -\omega_b'$.
In this work we use a Gaussian filter that has temporal width $\tau$:
\begin{equation}
f_{a,b}(\omega)
=
\left(\frac{\tau^2}{\pi}\right)^{1/4}
\exp{\left[-\frac{(\tau\omega)^2}{2}\right]}
.
\end{equation}
The filter selects a normalised temporal mode of bandwidth $\sim1/\tau$.

The elements of the covariance matrix follow from the input--output relation in~\cref{app-eqn:io}:
\begin{equation}
    \label{app-eqn:covV}
    \vect V
    =
    \int_{-\infty}^{\infty} \! d\omega \,
    \vect M
    \vect F (\omega)
    \vect \Sigma (\omega)
    \vect F (\omega)
    \vect M\dg ,
\end{equation}
where the spectral covariance of the output field
\begin{equation}\label{eq:Sigma-from-S}
    \vect\Sigma(\omega)
    =
    \frac12
    \left[
        \vect S(\omega)\vect S\dg(\omega)
        + \vect L(\omega)\vect L\dg(\omega)
    \right]
    ,
\end{equation}
depends on the scattering matrix $\vect S(\omega)$ from~\cref{app-eqn:S} and the internal-loss matrix $\vect L(\omega)$ from~\cref{app-eqn:L}.
We have used the condition that all input modes are in vacuum to collapse the double integral into a single integral.
The first term propagates the vacuum input through the device, and the second term is the internal-loss noise.

\subsection{Logarithmic negativity}
\label{sec:app-logneg}

The entanglement of a two-mode Gaussian state can be determined from the symplectic eigenvalues of the partial transpose of the covariance matrix.
The symplectic eigenvalues are obtained by diagonalising the matrix
\begin{equation}
    \label{app-eqn:Lambda}
    \vect \Lambda 
    = 
    i \vect \Omega \vect P \vect V \vect P
    ,
\end{equation}
where the symplectic matrix is 
\begin{equation}
    \vect \Omega 
    = 
    \begin{pmatrix}
        0 & \vect I_2 
        \\
        -\vect I_2 & 0
    \end{pmatrix}
    ,
\end{equation}
and $\vect P = \mathrm{diag}(1, 1, 1, -1)$ is used to compute the partial transpose.
The symplectic eigenvalues are the moduli of the eigenvalues of~\cref{app-eqn:Lambda}.
The modes are entangled if and only if the smallest symplectic eigenvalue $\nu_{\min{}} < \tfrac12$.
The logarithmic negativity quantifies the degree of entanglement:
\begin{equation}
    E_N
    =
    \max{
        [0,~-\!\log_2{(2 {\nu_{\min}})}]
    }
    .
\end{equation}
Since this quantity contains the entanglement carried by a temporal mode of duration $\tau$, the entanglement generation rate is given by $E_N/\tau$.

\section{Intracavity transfer time and phase}
This section discusses several results needed for the intracavity analysis: derivation of the time of transfer defined in~\cref{eqn:time.bs}, justification for the phase cancellation between the microwave and optical AC Stark shifts, and the phase-space correction required to optimally recover coherent and GKP states in the state vector description in~\cref{subsec:coherent.states,subsec:gkp.states}.

\subsection{Transfer time}\label{subsec:Ttransfer}
The ground-state Hamiltonian to second-order is
\begin{align}
    \Heff^{\Pproj, (2)}/\hbar =&~ \tilde{\Lambda}_b \bdag\bop + \tilde{\Lambda}_a \adag\aop + \widetilde{g}\bs(\adag\bop + \aop\bdag)\,.
    \label{eqn:bs_ham}
\end{align}
For an arbitrary state with $n$ ($m$) photons occupying a microwave (optical) cavity mode, and the atom in the ground state, the time-evolution is
\begin{align}
    \ket{\psi(t)} =&~ e^{-i\Heff^{\Pproj, (2)}t/\hbar}\ket{0, n_b,\,m_a}\nonumber\\
    =&~\bdag(t)^n\adag(t)^m\ket{0, 0_b, 0_a}/\sqrt{n!m!}\,,
    \label{eqn:nm_tevolve}
\end{align}
where $\hat{o}(t) = e^{-i\Heff^{\Pproj, (2)}t/\hbar}\hat{o} e^{i\Heff^{\Pproj, (2)}t/\hbar}$. This generates the coupled mode equations
\begin{align}
    \frac{d}{dt}\bdag(t) =&~ -i\tilde{\Lambda}_b\bdag(t) - i \widetilde{g}\bs\adag(t),\\
    \frac{d}{dt}\adag(t) =&~ -i\tilde{\Lambda}_a\adag(t) - i \widetilde{g}\bs\bdag(t)\,,
\end{align}
with solutions
\begin{align}
    \bdag(t) =&~ \frac{e^{-i(\theta+\tilde{\Lambda}_b+\tilde{\Lambda}_a)t/2}}{2\theta}\left\{2 \widetilde{g}\bs(1-e^{i\theta t})\adag(0) + \left[\theta+\tilde{\Lambda}_b-\tilde{\Lambda}_a + e^{i\theta t}(\theta-\tilde{\Lambda}_b+\tilde{\Lambda}_a)\right]\bdag(0)\right\},\label{eqn:bsol}\\
    \adag(t) =&~ \frac{e^{-i(\theta+\tilde{\Lambda}_b+\tilde{\Lambda}_a)t/2}}{2\theta}\left\{2 \widetilde{g}\bs(1-e^{i\theta t})\bdag(0) + \left[\theta-\tilde{\Lambda}_b+\tilde{\Lambda}_a + e^{i\theta t}(\theta+\tilde{\Lambda}_b-\tilde{\Lambda}_a)\right]\adag(0)\right\},
    \label{eqn:asol}
\end{align}
where $\theta = \sqrt{4\widetilde{g}\bs^2 + (\tilde{\Lambda}_b-  \tilde{\Lambda}_a)^2}$. In~\cref{eqn:bsol,eqn:asol}, the mode solutions are expressed in terms of the initial optical $\adag(0)$ and microwave $\bdag(0)$ creation operators. Therefore, the time of transfer is found by maximising the amplitude of $\adag(0)$ in~\cref{eqn:bsol}, and $\bdag(0)$ in~\cref{eqn:asol}. This happens at every time $t = (2k+1)\pi/\theta$ for $k = 0,\,1,\,2,\,\dots$. Explicitly, we define the optimal time of transfer
\begin{equation}
    T_\text{max} = \frac{\pi}{\sqrt{4 \widetilde{g}\bs^2 + (\tilde{\Lambda}_b - \tilde{\Lambda}_a)^2}}.
\end{equation}
In addition, we find the maximum amplitude by operating on resonance, requiring the cancellation of the AC Stark shifts $\tilde{\Lambda}_a = \tilde{\Lambda}_b = \Lambda$. This simplifies the solutions
\begin{align}
    \bdag(t) = \exp(-i\Lambda t)\left(\bdag(0)\cos(\widetilde{g}\bs t)-i\adag(0)\sin(\widetilde{g}\bs t)\right),\\
    \adag(t) = \exp(-i\Lambda t)\left(\adag(0)\cos(\widetilde{g}\bs t)-i\bdag(0)\sin(\widetilde{g}\bs t)\right).
\end{align}
Taking the time at $T_\text{max}$, we are guaranteed to recover a state fidelity $\mathcal{F}_\text{int} = 1$ for a system evolving with $\Heff^{\Pproj, (2)}$ dynamics.
\subsection{Extracting the phase correction}\label{subsec:phase_correction}
If we choose $\beta$ to be real-valued, which has phase $\phi_\beta = 0$, the internal fidelity reads
\begin{align}
    \fid_{\rm int}(t) = 
    {\bra{\beta}}e^{i\hat{n}_a\phi(t)} 
        \hat \rho_\text{opt} (t) e^{-i\hat{n}_a\phi(t)}
        \ket{\beta}
    \label{eqn:fid_coh},
\end{align}
where $\hat \rho_\text{opt}(t)$ is the optical evolution of the state of interest, $\hat{n}_a$ is the optical photon number operator, $\phi(t)$ corrects for the phase acquired by the optical state during its evolution, and $\ket{\beta}:=\ket{\beta}_\text{opt}$. To find this phase correction, we calculate the first quadrature moments of the optical state over time
\begin{align}
    \langle\hat{X}(t)\rangle =&~ \frac{1}{\sqrt{2}}(\adag(t)+\aop(t)),
    \\
    \langle \hat{Y}(t) \rangle =&~ \frac{i}{\sqrt{2}}(\adag(t) - \aop(t))
    .
\end{align}
Using these moments, we extract the optical phase
\begin{equation}
    \phi(t) = \tan^{-1}\frac{\langle Y(t)\rangle}{\langle X(t)\rangle}
    ,
\end{equation}
which brings the evolving optical state in phase with the target state in~\cref{eqn:fid_coh}.

\section{Quasi-degenerate perturbation theory}\label{app:perturbation-theory}

In this section we obtain an effective Hamiltonian for~\cref{eqn:Hstart} [\cref{app-eqn:H}] using quasi-degenerate perturbation theory. 
First, we rewrite the Hamiltonian in the form $\hat H = \hat H_0 + \hat V$, where
\begin{align}
    &\label{app-eqn:H0}
    \ham_0 / \hbar =
    \Delta \adag \aop 
    + \omega_b \bdag \bop
    + (\omega_b+\Delta_b) \sig_{11} 
    + (\Delta+\Delta_a) \sig_{22} 
    ,
    \\
    &\label{app-eqn:V}
    \hat V /\hbar = 
    g_a \sig_{20}(\aop+\alpha) 
    + g_b \sig_{10} \bop 
    + g_c \sig_{21}(\aop+\alpha) + \hc
\end{align} 
\Cref{app-eqn:H0} has energy eigenstates $\ket{k, \vect n}$, where $k$ labels the atomic state, and $\vect n = (n_a, n_b)$ labels the number of photons in the optical and microwave modes. 
\Cref{app-eqn:V} generates two types of transitions: $\ket{k, \vect n} \leftrightarrow \ket{k', \vect n'}$ and $\ket{k, \vect n} \leftrightarrow \ket{k', \vect n}$.
The former involves atomic transitions accompanied by the emission or absorption of an optical/microwave photon, while the latter is a direct transition between atomic energy level.
This gives the system Hamiltonian a block structure in the atomic basis;~\cref{app-eqn:V} only connects \textit{different} atomic states.
That is, we have transitions $\ket{0, \vect n} \leftrightarrow \ket{1, \vect n'}$, $\ket{1, \vect n} \leftrightarrow \ket{2, \vect n'}$ and $\ket{0, \vect n} \leftrightarrow \ket{2, \vect n'}$ but there are no transitions of the kind $\ket{k, \vect n} \leftrightarrow \ket{k, \vect n'}$.

\subsection{General framework}

To obtain an effective Hamiltonian for the atom in its ground state, we treat all transitions out of the ground subspace $\ket{\vect m} = \ket{0, \vect n}$ and into the excited subspace $\ket{\vect l} \in \{ \ket{1, \vect n}, \ket{2, \vect n}\}$ as virtual processes. 
This means that we assume $|\alpha g_a| \ll |\Delta + \Delta_a|$, $|g_a| \ll |\Delta_a|$, and $|g_b| \ll |\Delta_b|$.
We seek an effective Hamiltonian of the form
\begin{equation}\label{app-eqn:Heff-series}
    \hat H_\mathrm{eff} 
    = 
    \hat H^{(0)} 
    + \hat H^{(1)} 
    + \hat H^{(2)} 
    + \hat H^{(3)} 
    + \cdots 
\end{equation}
The matrix elements of these corrections are given by quasi-degenerate perturbation theory~\cite{winklerQuasiDegeneratePerturbationTheory2003}:
\begin{align}
    \label{app-eqn:H0-mm'}
    \hat H_{\vect m \vect m'}^{(0)} 
    &= 
    \delta_{\vect m \vect m'} E_{\vect m}
    ,
    \\
    \label{app-eqn:H1-mm'} 
    \hat H_{\vect m \vect m'}^{(1)} 
    &= 
    \hat V_{\vect m \vect m'}
    =
    0
    ,
    \\ 
    \label{app-eqn:H2-mm'}
    \hat H_{\vect m \vect m'}^{(2)} 
    &= 
    \frac12 \sum_{\vect l} 
    \hat V_{\vect m \vect l} \hat V_{\vect l \vect m'}
    \left(
        \frac{1}{E_{\vect m} - E_{\vect l}}
        +
        \frac{1}{E_{\vect m'} - E_{\vect l}}
    \right)
    ,
    \\ 
    \label{app-eqn:H3-mm'}
    \hat H_{\vect m \vect m'}^{(3)} 
    &= 
    \frac12 \sum_{\vect l, \vect l'} 
    \hat V_{\vect m \vect l} V_{\vect l \vect l'} \hat V_{\vect l' \vect m'}
    \left[
        \frac{1}{\left( E_{\vect m} - E_{\vect l} \right) \left( E_{\vect m} - E_{\vect l'} \right)}
        +
        \frac{1}{\left( E_{\vect m'} - E_{\vect l} \right) \left( E_{\vect m'} - E_{\vect l'} \right)}
    \right]
    ,
\end{align}
where the matrix element of an operator $\hat {\mathcal O}$ is indicated by 
\begin{equation}
    \label{app-eqn:O-mm'}
    \hat {\mathcal O}_{\vect m \vect m'} 
    = 
    \braket{\vect m | \hat {\mathcal O} | \vect m'}
    ,
\end{equation}
and the energy eigenvalue of a state in the unperturbed basis is given by
\begin{equation}
    \label{app-eqn:Em}
    E_{\vect m}
    = 
    \braket{\vect m | \hat H_0 | \vect m}
    .
\end{equation}
Note that in~\cref{app-eqn:H1-mm'} the first order corrections are zero.
In the displaced frame there is no bare drive on the optical mode and thus there are no transitions that change the photon number alone. 
This is important for corrections third-order and higher that, in general, have additional contributions due to virtual transitions \textit{within} the ground subspace. 
The $j$-order Hamiltonian is obtained by summing over nonzero matrix elements:
\begin{equation}
    \label{app-eqn:H(j)}
    \hat H^{(j)}
    = 
    \sum_{\vect m'}
    \hat H_{\vect m \vect m'}^{(j)}
    \ket{\vect m} \! \bra{\vect m'}
    .
\end{equation}

\subsection{Constructing the effective Hamiltonian}

We now calculate an effective Hamiltonian up to third-order using~\cref{app-eqn:H(j),app-eqn:H0-mm',app-eqn:H1-mm',app-eqn:H2-mm',app-eqn:H3-mm'}. 
The zeroth-order corrections given by~\cref{app-eqn:H0-mm',app-eqn:Em} are diagonal in the photon number basis (i.e. $\vect n' = \vect n$):
\begin{equation}
    \hat H_{\vect m \vect m}^{(0)} 
    = 
    \braket{0, \vect n | \hat H_0 | 0, \vect n} = n_a \Delta 
    + n_b \omega_b
    .
\end{equation}
From~\cref{app-eqn:H(j)}, we obtain the zeroth-order Hamiltonian:
\begin{equation}\label{app-eqn:H(0)}
    \hat H^{(0)} / \hbar
    =
    n_a \Delta 
     \ket{\vect n_0} \! \bra{\vect n_0}
    + n_b\omega_b
     \ket{\vect n_0} \! \bra{\vect n_0}
    ,
\end{equation}
where we denote the photon number basis in the ground state as $\ket{\vect n_0} = |0, \vect n\rangle$.

\begin{figure*}
    \centering
    \includegraphics[page=5, scale=0.9]{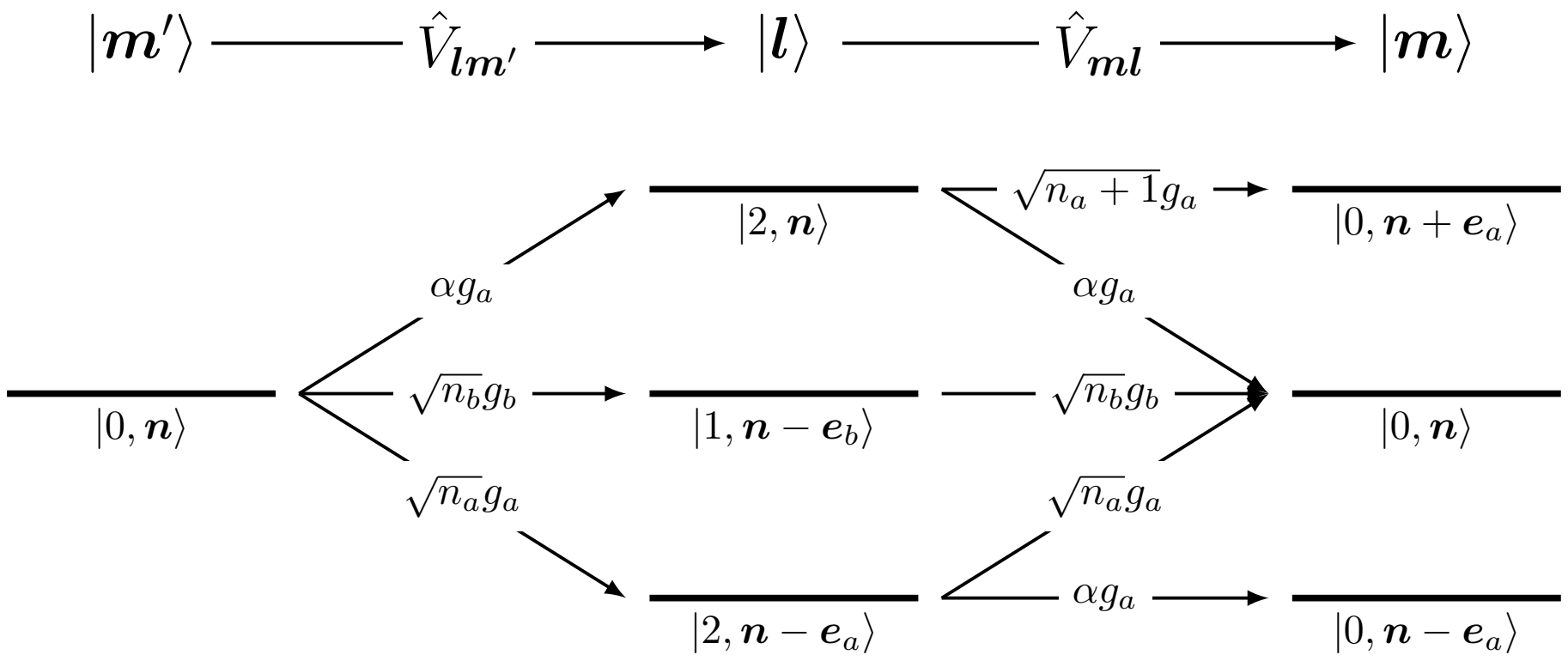}
    \caption{Second-order virtual transitions.}
    \label{app-fig:second-order}
\end{figure*}

Next we consider the second-order corrections, since the first-order corrections are all zero.
These corrections arise due to virtual transitions to the atomic excited states that are illustrated in~\cref{app-fig:second-order}.
Here we have used the Fock space unit vectors $\vect e_a = (1, 0)$ and $\vect e_b = (0, 1)$ to label states with added/subtracted photons in the optical and microwave modes.
Each path through the diagram indicates a different virtual transition that contributes a term to the second-order Hamiltonian.
As an example, consider the top path.
This is a virtual transition from the ground state $\ket{\vect m'} = \ket{0, \vect n}$ to another ground state $\ket{\vect m} = \ket{0, \vect n+ \vect e_a}$ via the excited state $\ket{\vect l} = \ket{2, \vect n}$.
The second-order correction due to this virtual transition depends on the matrix elements obtained from~\cref{app-eqn:V,app-eqn:O-mm'}:
\begin{align}
    &\hat V_{\vect m \vect l} 
    =
    \braket{ 0, \vect n + \vect e_a | 
    \big( g_a \sig_{02} \adag \big) 
    | 2, \vect n}
    = 
    \sqrt{n_a+1}g_a
    ,
    \\
    &\hat V_{\vect l \vect m'} 
    = 
    \braket{2, \vect n | \big( g_a \sig_{20} \alpha \big) | 0, \vect n}
    = \alpha g_a
    .
\end{align}
and the unperturbed energies are given by~\cref{app-eqn:H0,app-eqn:Em}:
\begin{align}
    &E_{\vect m} 
    = 
    n_b \omega_b + n_a \Delta + \Delta
    ,
    \\
    &E_{\vect m'} 
    = 
    n_b \omega_b + n_a \Delta
    ,
    \\
    &E_{\vect l} 
    = 
    n_b \omega_b + n_a \Delta + \Delta + \Delta_a
    .
\end{align}
Substituting these expressions into~\cref{app-eqn:H2-mm'} gives us
\begin{equation}
    \hat H_{\vect m \vect m'}^{(2)} 
    =
    -\frac{\alpha}{2}\sqrt{n_a+1} g_a^2  
    \left(
        \frac{1}{\Delta_a}
        +
        \frac{1}{\Delta+\Delta_a}
    \right)
    .
\end{equation}
Then, using~\cref{app-eqn:H(j)} we obtain one of the five terms in the second-order effective Hamiltonian $\hat H^{(2)}$:
\begin{align}
    -\frac{\alpha}{2}\sqrt{n_a+1}g_a^2
    \left(
        \frac{1}{\Delta_a}
        +
        \frac{1}{\Delta_a+\Delta}
    \right)
    \ket{\vect n_0 + e_a}\bra{\vect n_0}
    .
\end{align}
Repeating this process for the five virtual transitions shown in~\cref{app-fig:second-order} yields
\begin{equation}\label{app-eqn:H(2)}
    \begin{aligned}
        H^{(2)} / \hbar 
        &=
        \chi_\alpha \alpha^2
        \ket{\vect n_0} \! \bra{\vect n_0}
        +
        n_a \chi_a
         \ket{\vect n_0} \! \bra{\vect n_0}
        +
        n_b \chi_b
         \ket{\vect n_0} \! \bra{\vect n_0}
        +
        \Big(
            \sqrt{n_a+1} \Omega_a
             \ket{\vect n_0 + \vect e_a} \! \bra{\vect n_0}
            +
            \hc
        \Big)
        ,
    \end{aligned}
\end{equation}
where we have defined the following coefficients of each term:
\begin{align}
    \label{app-eqn:chi-alpha}
    &\chi_\alpha = -\frac{g_a^2}{\Delta+\Delta_a},
    \\
    \label{app-eqn:chi-a}
    &\chi_a = -\frac{g_a^2}{\Delta_a},
    \\
    \label{app-eqn:chi-b}
    &\chi_b = -\frac{g_b^2}{\Delta_b},
    \\
    \label{app-eqn:Omega-a}
    &\Omega_a = \frac{\alpha}{2}(\chi_\alpha + \chi_a).
\end{align}
\Cref{app-eqn:chi-alpha,app-eqn:chi-a,app-eqn:chi-b} are photon-number-dependent frequency shifts to the atomic ground state energy that arise due to the optical drive, the optical mode, and the microwave mode, respectively.
\Cref{app-eqn:Omega-a} is the strength of an effective drive on the optical mode.

\begin{figure*}
    \centering
    \includegraphics[page=6, scale=0.9]{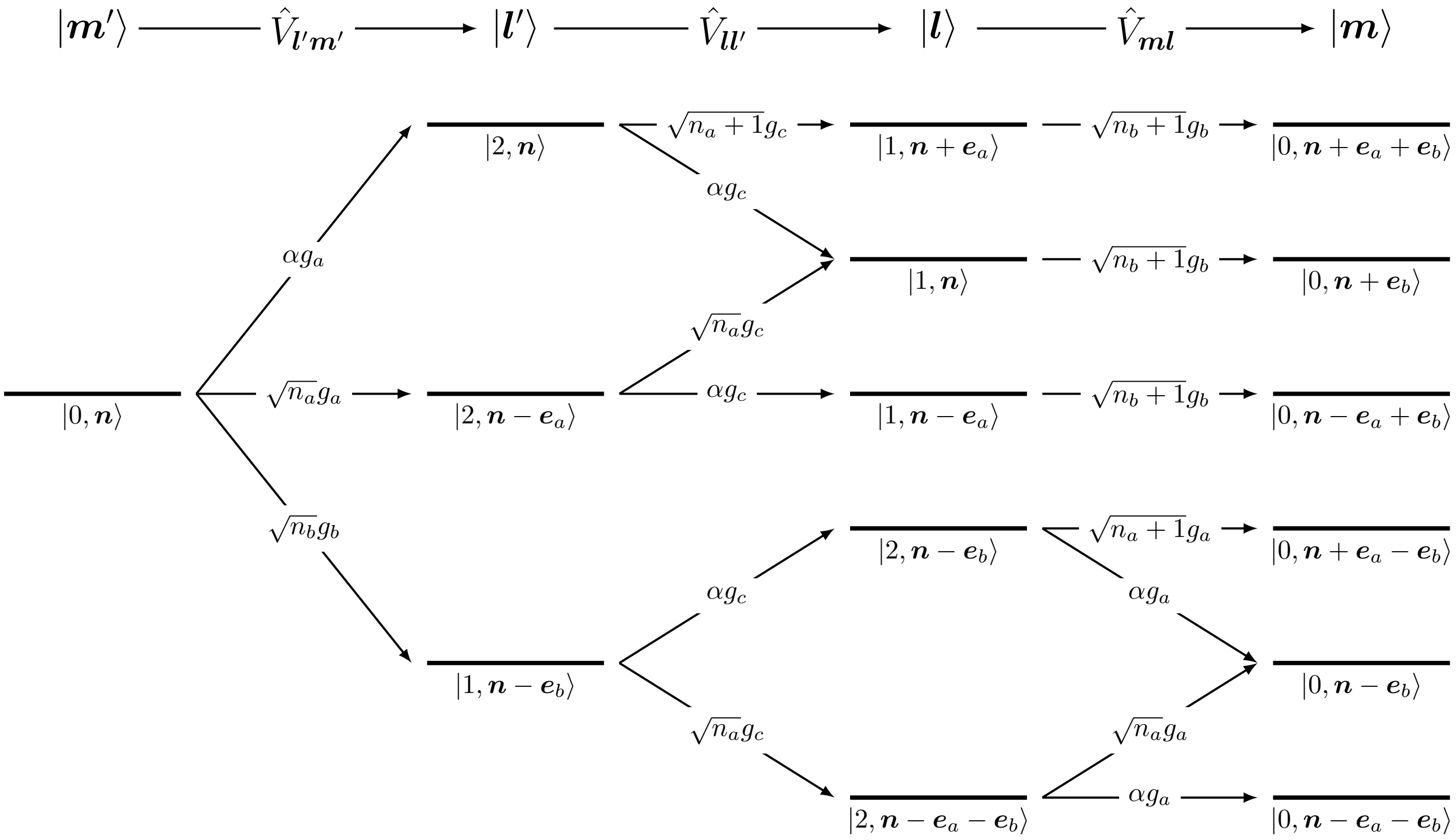}
    \caption{Third-order virtual transitions.}
    \label{app-fig:third-order}
\end{figure*}

The virtual transitions that give rise to third-order corrections are shown in~\cref{app-fig:third-order}.
From these we obtain
\begin{equation}\label{app-eqn:H(3)}
    \begin{aligned}
        H^{(3)} / \hbar 
        ={}&
        \sqrt{n_b + 1}\Omega_b 
        \ket{\vect n_0 + \vect e_b} \! \bra{\vect n_0}
        +
        \sqrt{n_a} \sqrt{n_b + 1} g \bs 
        \ket{\vect n_0 - \vect e_a + \vect e_b} \! \bra{\vect n_0}
        \\
        &+
        \sqrt{n_a + 1} \sqrt{n_b + 1} g \bp 
        \ket{\vect n_0 + \vect e_a + \vect e_b} \! \bra{\vect n_0}
        +
        n_a \sqrt{n_b + 1} \zeta 
        \ket{\vect n_0 + \vect e_b} \! \bra{\vect n_0}
        + \hc
        ,
    \end{aligned}
\end{equation} 
where we have defined the following coefficients:
\begin{align}
    \label{app-eqn:Omega-b}
    &\Omega_b 
    = 
    \frac{\alpha^2 g_a g_b g_c}{2 (\Delta + \Delta_a) \Delta_b}
    \left(
        \frac{1}{1 + \frac{\omega_b}{\Delta_b}}
        + 
        \frac{1}{1 - \frac{\omega_b}{\Delta + \Delta_a}}
    \right)
    ,
    \\
    \label{app-eqn:g-t}
    &g\bs 
    =
    \frac{\alpha g_a g_b g_c}{2 \Delta_a \Delta_b} 
    \left(
        \frac{1}{1 + \frac{\omega_b - \Delta}{\Delta_b}}
        +
        \frac{1}{1 - \frac{\omega_b - \Delta}{\Delta_a}}
    \right)
    ,
    \\ 
    \label{app-eqn:g-s}
    &g\bp 
    =
    \frac{\alpha g_a g_b g_c}{2 (\Delta + \Delta_a) \Delta_b} 
    \left(
        \frac{1}{1 + \frac{\omega_b + \Delta}{\Delta_b}}
        +
        \frac{1}{1 - \frac{\omega_b + \Delta}{\Delta + \Delta_a}}
    \right)
    ,
    \\ 
    \label{app-eqn:zeta}
    &\zeta 
    =
    \frac{g_a g_b g_c}{2 \Delta_a \Delta_b}
    \left(
        \frac{1}{1 + \frac{\omega_b}{\Delta_b}}
        + 
        \frac{1}{1 - \frac{\omega_b}{\Delta_a}}
    \right)
    .
\end{align}
\Cref{app-eqn:Omega-b} is the strength of an effective drive on the microwave mode.
\Cref{app-eqn:g-t,app-eqn:g-s} are the microwave-optical transduction and two-mode squeezing rates, respectively. 
\Cref{app-eqn:zeta} is the strength of a cubic interaction between the optical and microwave modes.
The relative strength of transduction and two-mode squeezing depends on the optical frequency detuning $\Delta$.

We construct an effective Hamiltonian by substituting~\cref{app-eqn:H(0),app-eqn:H(2),app-eqn:H(3)} into~\cref{app-eqn:Heff-series}.
We convert the Dirac notation in the $\ket{\vect n_0}$ basis into annihilation/creation operators as follows:
\begin{align}
    \label{app-eqn:a}
    &\aop 
    = 
    \sqrt{n_a} 
    \ket{\vect n_0 - \vect e_a} \! \bra{\vect n_0}
    ,
    \\
    &
    \adag 
    = 
    \sqrt{n_a+1} 
    \ket{\vect n_0 + \vect e_a} \! \bra{\vect n_0}
    ,
    \\ 
    \label{app-eqn:b}
    &\bop
    = 
    \sqrt{n_b} 
    \ket{\vect n_0 - \vect e_b} \! \bra{\vect n_0}
    ,
    \\
    &\bdag 
    = 
    \sqrt{n_b+1} 
    \ket{\vect n_0 + \vect e_b} \! \bra{\vect n_0} 
    .
\end{align}
This gives us the following Hamiltonian:
\begin{equation}
    \label{app-eqn:Heff-undisplaced}
    \ham \eff / \hbar
    =
    \chi_\alpha \alpha^2 
    +
    \big( \Delta + \chi_a \big) \adag \aop
    + 
    \big( \omega_b + \chi_b \big) \bdag \bop
    +
    \left(
        \Omega_a \adag
        + 
        \Omega_b \bdag
        +
        g \bs \adag \bop
        + 
        g \bp \adag \bdag
        + 
        \zeta
        \adag \aop \bdag
        +
        \hc
    \right)
    .
\end{equation}
This is the Hamiltonian in~\cref{eqn:Heff}.
Using quasi-degenerate perturbation theory~\cite{winklerQuasiDegeneratePerturbationTheory2003}, we arrive at the same effective Hamiltonian found using the Schrieffer-Wolff method described in~\cref{sec:SW}.

\twocolumngrid

\bibliographystyle{apsrev4-2}
\bibliography{JCBrefs,GT,refs} 

\end{document}